\documentclass[a4paper,11pt]{article}
\usepackage{jheppub} % for details on the use of the package, please see the JINST-author-manual
\usepackage{mathtools,bm,booktabs,array}
\allowdisplaybreaks
\makeatletter\gdef\@fpheader{}\makeatother

\title{Defect entropy of derivative-coupled free-scalar interfaces I: Single interface, lattice regularization, and modular duality}

\author[a,b]{Feiyu Deng,}
\author[a,b]{Zhe Feng,}
\author[a,b]{Zi-qian Hu,}
\author[a,b]{and Jie-qiang Wu}
\affiliation[a]{Institute of Theoretical Physics, Chinese Academy of Sciences, Beijing 100190, China}
\affiliation[b]{School of Physical Sciences, University of Chinese Academy of Sciences, Beijing 100049, China}

\emailAdd{dengfy@itp.ac.cn}
\emailAdd{fengzhe@itp.ac.cn}
\emailAdd{jieqiangwu@itp.ac.cn}

\abstract{Finite terms in thermal partition functions distinguish conformal interfaces, but at finite cutoff they are entangled with bulk, boundary, and interface-local contributions. We study a free scalar on a finite Dirichlet interval whose two one-sided bulk fields interact at a single point through a dimensionless first-order derivative coupling, with no independent defect degrees of freedom. Starting from a Hamiltonian lattice and a Euclidean time-sliced determinant, we subtract the cutoff-dependent local terms before taking the continuum limit, and obtain the defect entropy $S_{\mathrm{defect}}(C)=\frac{1}{2}\log(1+C^2)$ relative to the decoupled, fully reflecting interface. Taking the continuum limits in the opposite order yields the modular transform of the same finite part. A closed-channel Gaussian path integral and a folded boundary state reproduce this result, and the matching fixes the zero-mode normalization of the boundary state. In the lattice ground state, the mutual information between regions on opposite sides of the interface is accounted for by the position--momentum correlations between them. For an interval containing the interface, the entanglement entropy has a logarithmic coefficient close to one third and decreases with the coupling magnitude on all tested grids, whereas the defect entropy increases.}

\begin{document}
\maketitle
\flushbottom

\section{Introduction}\label{sec:Intro}

In two-dimensional critical systems, boundaries and conformal interfaces leave finite, scale-invariant imprints on the thermal partition function, with the Affleck--Ludwig boundary entropy providing the canonical example~\cite{Affleck:1991tk}. Unlike an ordinary boundary, a conformal interface carries reflection and transmission data together with a spectrum of defect operators~\cite{Petkova:2000ip,Bachas:2001vj,Quella:2006de,Billo:2016cpy}. Under folding, the interface becomes a boundary condition for the doubled theory, and open--closed duality relates its finite-interval spectrum to a closed-channel boundary-state overlap~\cite{Cardy:1990jg,Cardy:2004hm}. Free-boson interfaces offer an analytically tractable setting in which topological sectors, fusion rules, and interface entanglement have been worked out~\cite{Fuchs:2007tx,Bachas:2007td,Becker:2017zai,Sakai:2008tt,Capizzi:2022uni}, complementing field-theoretic and holographic analyses of defect free energies, localized entropies, and end-of-the-world branes~\cite{Nishioka:2021uef,Yuan:2022oeo,Afxonidis:2024gne,Takayanagi:2011zk}.

While conformal gluing matrices, frequency-independent scattering phases, and continuum defect free energies for permeable free-boson interfaces are well established~\cite{Bachas:2001vj,Kim:2025tvu}, continuum treatments discard ultraviolet divergences via formal $\zeta$-function or heat-kernel prescriptions~\cite{Elizalde:1994gf,Kirsten:2003py,Vassilevich:2003xt} and fix closed-channel boundary-state prefactors through Cardy matching. Isolating the finite interface datum directly from an explicitly regulated microscopic theory raises two concrete questions. First, at finite ultraviolet cutoff, both the Hamiltonian trace and the Euclidean functional determinant mix the spectral shift with bulk, boundary, and coupling-dependent interface-local divergences; extracting the finite interface term on a lattice requires explicit local subtraction, a choice of reference family, and control over the order of spatial and temporal continuum limits (as well as any static zero-frequency sector). Second, the same regulated Hamiltonian defines a Gaussian ground state whose spatial correlations can be probed with regional entanglement measures~\cite{Eisler:2009vye,Weedbrook:2011wxo}. Whether these finite-lattice regional observables track the interface coupling in the same way as the defect entropy must be settled by direct calculation.

In this paper, we address both questions in a solvable microscopic model: a free scalar on a Dirichlet interval of length $L$, whose one-sided bulk fields $\phi_L$ and $\phi_R$ interact at the origin through the first-order derivative coupling
\begin{equation}
    S_{\mathrm{int}}=\int \mathrm{d}t\, C\phi_L\left(t,0^-\right)\partial_t\phi_R\left(t,0^+\right)\,.
\end{equation}
Here $C$ is a dimensionless coupling that introduces no intrinsic length scale. Independent variations of the two interface values relate the normal derivative of each field to the time derivative of the other, realizing the off-diagonal gluing conditions of free-scalar and integrable defect actions~\cite{Bachas:2001vj,Bowcock:2003dr}. Our primary contribution is to track the exact coupling-dependent local counterterms---including the analytic linear vacuum-energy coefficient $\mathcal{B}(C)$ and the above-band localized lattice mode---within a single finite-dimensional lattice Hamiltonian and time-sliced Euclidean determinant, demonstrating how reversing the spatial and temporal continuum limits directly generates the real-characteristic Siegel modular transform, with microscopic measure bookkeeping fixing the finite prefactor of the closed-channel Gaussian integral and matching to that finite part fixing the overall zero-mode normalization of the folded boundary state, while also isolating the exact mixed position--momentum covariance kernel $R_{LR}(x,y)$ in the Gaussian ground state. Together with the outer Dirichlet conditions, these matching equations eliminate any static zero mode, and the strictly positive frequencies form two towers shifted by the phase $\delta$,
\begin{equation}
    \tan\delta=\frac{1}{|C|}\,, \qquad 0<\delta<\frac{\pi}{2}\,.
\end{equation}
At inverse temperature $\beta$ (keeping $\hbar$ explicit), the renormalized open-channel partition function admits the high-temperature expansion
\begin{equation}
    \log Z=\frac{\pi L}{6\beta\hbar}-\log\left(2\sin\delta\right)+\mathcal{O}(\beta)\,.
\end{equation}
The decoupled point $C=0$ corresponds to $\delta=\pi/2$ and describes a fully reflecting interface that still separates the two half-intervals. We define the defect entropy as the high-temperature limit of the difference between the continuum thermal entropies at coupling $C$ and at $C=0$ within this same interface family, after subtracting the regulator-local terms. Because the regulated theory contains only the two bulk sectors and no separate defect Hilbert-space factor, this defect entropy is a relative spectral quantity rather than a von Neumann entropy of an independent defect subsystem. In conformal field theory, this high-temperature constant corresponds to the logarithm of the Affleck--Ludwig $g$-function~\cite{Affleck:1991tk}, with our relative normalization measuring $\log[g(C)/g(0)]$. Permeable free-boson conformal interfaces have been studied in the continuum via folded boundary states, gluing matrices, and replica entanglement calculations~\cite{Bachas:2001vj,Bachas:2007td,Sakai:2008tt}; here we work in a noncompact lattice-regulated formulation without assuming a compactification radius or an explicit map to the continuum gluing parameters of those analyses.

Evaluating both the regulated thermal partition function and the ground-state Gaussian covariance leads to five main results.
\begin{enumerate}
    \item Taking the continuum limit before the high-temperature limit, we obtain the defect entropy in eq.~\eqref{eq:DefectEntropy},
    \begin{equation}
        S_{\mathrm{defect}}(C)=\frac12\log\left(1+C^2\right)\,.
    \end{equation}
    The scattering eigenphase fixes the shifts of the two towers, so interfaces with the same transmission probability can have different defect entropies. We normalize the defect entropy to vanish at the fully reflecting interface $C=0$, while perfect transmission occurs at $|C|=1$ (section~\ref{subsec:ScatteringPerspectiveExplanation}).
    \item For the full-cell lattice, we derive the analytic coefficient $\mathcal{B}(C)$ of the linear cutoff term in the vacuum energy, eq.~\eqref{eq:SingleLatticeLinearCoefficient}. After local subtraction, both the lattice Hamiltonian trace and the Euclidean time-sliced determinant reproduce the continuum open-channel partition function in eq.~\eqref{eq:OpenChannelZ}.
    \item Taking the spatial continuum limit before the temporal one yields the modular transform of the renormalized partition function (section~\ref{subsec:ReversedLimitsFinitePart}). Both the closed-channel Gaussian integral and the folded boundary state reproduce this amplitude~\cite{Bachas:2001vj,Becker:2017zai}, with matching to its finite part fixing the zero-mode normalization of the boundary state.
    \item For interior points on opposite sides of the interface, the equal-time position--position and momentum--momentum kernels vanish identically, while the mixed position--momentum kernel takes the closed form in eq.~\eqref{eq:CrossCanonicalRClosed}. Setting the two mixed cross-interface blocks to zero in the lattice covariance reduces the mutual information to numerical noise across the sampled coupling scan (section~\ref{subsec:SpatialMixedBlockOrigin}).
    \item For an interval containing the interface, the raw entanglement entropy exhibits a logarithmic ultraviolet divergence with fitted coefficient $0.331258\le a\le 0.336575$ (eq.~\eqref{eq:CrossingRawLogCoefficientRange}). Across all sampled couplings, interval fractions, and lattice resolutions, it is even in $C$ and decreases monotonically with $|C|$, in sharp contrast to the monotonically increasing defect entropy $S_{\mathrm{defect}}(C)$ (section~\ref{subsec:CrossingEntropyVersusSpectral}).
\end{enumerate}

The remainder of the paper is organized as follows. In section~\ref{sec:DerivativeCoupledInterface}, we formulate the variational problem and matching conditions on the finite Dirichlet interval. Sections~\ref{sec:OpenChannelPartitionFunction} and \ref{sec:OpenChannelDefectEntropy} compute the continuum spectrum, the full-cell lattice trace, the Euclidean time-sliced determinant, and the resulting defect entropy. In section~\ref{sec:ClosedChannelInterpretation}, we reverse the order of continuum limits and match the modular-transformed amplitude to both a closed-channel Gaussian integral and a folded boundary state. Section~\ref{sec:RegionalEntanglementDiagnostics} turns to the ground-state Gaussian covariance, analyzing the equal-time mutual information between separated windows and contrasting the raw entanglement entropy of an interface-crossing interval with $S_{\mathrm{defect}}(C)$. Finally, section~\ref{sec:Discussion} summarizes our conclusions and discusses the Hilbert-space structure, scattering perspective, and holographic comparison, with technical derivations and numerical protocols collected in appendices~\ref{app:SymplecticStructure}--\ref{app:ScatteringControl}.

\section{The derivative-coupled interface}\label{sec:DerivativeCoupledInterface}

We impose Dirichlet conditions at the ends of a finite interval with an interface at the origin. The background spacetime is
\begin{equation}
    \mathrm{d}s^2=-\mathrm{d}t^2+\mathrm{d}x^2\,, \quad t\in\left[t_i,t_f\right]\,, \quad x\in\left[-\frac{L}{2},\frac{L}{2}\right]\,.
\end{equation}
The decomposition treats the one-sided restrictions $\phi_L$ and $\phi_R$ as independent off-shell variables on the left and right half-intervals. Their real-time action is
\begin{multline}
    S = \int_{t_i}^{t_f} \mathrm{d} t \int_{-L/2}^0 \mathrm{d} x \frac{1}{2} \left[\left(\partial_t \phi_L\right)^2 - \left(\partial_x \phi_L\right)^2\right] \\ + \int_{t_i}^{t_f} \mathrm{d} t C \phi_L\left(t,0^-\right) \partial_t \phi_R\left(t,0^+\right) + \int_{t_i}^{t_f} \mathrm{d} t \int_0^{L/2} \mathrm{d} x \frac{1}{2} \left[\left(\partial_t \phi_R\right)^2 - \left(\partial_x \phi_R\right)^2\right]\,.
\end{multline}
At the internal boundary $x=0$, we vary $\phi_L(t,0^-)$ and $\phi_R(t,0^+)$ independently off shell and relate their derivatives on shell. The two one-sided bulk fields constitute the full field content of the model; the internal matching equations become gluing conditions after folding, whereas the outer endpoints carry Dirichlet conditions.

The coupling is dimensionless in two spacetime dimensions. The outer conditions are
\begin{equation}
    \phi_L\left(t, -\frac{L}{2}\right) = \phi_R\left(t, \frac{L}{2}\right) = 0\,.
\end{equation}
No interface condition is imposed before variation. Integrating by parts on each half-interval gives
\begin{multline}
    \delta S = \int_{t_i}^{t_f} \mathrm{d} t \int_{-L/2}^{0} \mathrm{d} x \left(-\partial_t^2\phi_L+\partial_x^2\phi_L\right)\delta\phi_L + \int_{t_i}^{t_f} \mathrm{d} t \int_{0}^{L/2} \mathrm{d} x \left(-\partial_t^2\phi_R+\partial_x^2\phi_R\right)\delta\phi_R \\
    + \int_{t_i}^{t_f} \mathrm{d} t \left(-\partial_x\phi_L\left(t,0^-\right)+C\partial_t\phi_R\left(t,0^+\right)\right)\delta\phi_L\left(t,0^-\right) \\
    + \int_{t_i}^{t_f} \mathrm{d} t \left(\partial_x\phi_R\left(t,0^+\right)-C\partial_t\phi_L\left(t,0^-\right)\right)\delta\phi_R\left(t,0^+\right) + \Theta\big|_{t_i}^{t_f}\,,
\end{multline}
where $\Theta$ collects the initial- and final-time contributions. Interior stationarity gives the two wave equations
\begin{equation}
    \left(-\partial_t^2+\partial_x^2\right)\phi_L=0\,, \quad \left(-\partial_t^2+\partial_x^2\right)\phi_R=0\,.
\end{equation}
Independent variation of the two one-sided interface values gives
\begin{equation}
    -\partial_x\phi_L\left(t,0^-\right)+C\partial_t\phi_R\left(t,0^+\right)=0\,, \quad \partial_x\phi_R\left(t,0^+\right)-C\partial_t\phi_L\left(t,0^-\right)=0\,.
    \label{eq:InterfaceConditions}
\end{equation}
These matching equations realize the off-diagonal free-boson conformal gluing conditions on the finite interval~\cite{Bachas:2001vj}. At $C=1$, they also reduce to the massless, zero-potential first-order integrable-defect conditions of~\cite{Bowcock:2003dr}. Here they fix the signs and normalization inherited by the regulated theory.

The first-order interface term contributes to the conserved symplectic form that defines the canonical variables (appendix~\ref{app:SymplecticStructure}), unlike an algebraic interface constraint whose coupling-dependent matching conditions leave both the bulk symplectic form and the finite-interval spectrum unchanged (section~\ref{subsec:ScatteringPerspectiveExplanation} and appendix~\ref{app:ConstraintSpectrum}).

\section{Open-channel partition function}\label{sec:OpenChannelPartitionFunction}

\subsection{Continuum spectrum}\label{subsec:ContinuumSpectrum}

Positive-frequency modes satisfying the outer Dirichlet conditions take the form
\begin{equation}
    \phi_L\left(t,x\right)=A\mathrm{e}^{-\mathrm{i}\omega t}\sin k\left(x+\frac{L}{2}\right)\,, \quad \phi_R\left(t,x\right)=B\mathrm{e}^{-\mathrm{i}\omega t}\sin k\left(\frac{L}{2}-x\right)\,, \quad \omega=k>0\,.
\end{equation}
Substituting into the interface conditions~\eqref{eq:InterfaceConditions} yields the linear system
\begin{equation}
    \begin{pmatrix} \cos\frac{kL}{2} & \mathrm{i}C\sin\frac{kL}{2} \\
        -\mathrm{i}C\sin\frac{kL}{2} & \cos\frac{kL}{2}
    \end{pmatrix}
    \begin{pmatrix} A \\ B
    \end{pmatrix}=0\,.
\end{equation}
A nontrivial vector $\left(A,B\right)$ requires a vanishing determinant. We parametrize the resulting condition by
\begin{equation}
    \tan \frac{kL}{2} = \pm\tan\delta\,, \quad \tan\delta :=\frac{1}{|C|}\,, \quad \delta\in\left(0,\frac{\pi}{2}\right)\,.
    \label{eq:PhaseShiftCondition}
\end{equation}
The phase-shift condition~\eqref{eq:PhaseShiftCondition} organizes the positive frequencies into two towers,
\begin{equation}
    \omega_n^{(+)}=\frac{2}{L}\left(n\pi+\delta\right)\,, n=0,1,...\,; \quad \omega_n^{(-)}=\frac{2}{L}\left(n\pi-\delta\right)\,, n=1,2,...\,.
\end{equation}
Canonical quantization of these independent modes gives
\begin{equation}
    E_{\{N_n^{(\pm)}\}}=\sum_{n=0}^{\infty}\left(N_n^{(+)}+\frac{1}{2}\right)\hbar\omega_n^{(+)}+\sum_{n=1}^{\infty}\left(N_n^{(-)}+\frac{1}{2}\right)\hbar\omega_n^{(-)}\,.
\end{equation}
At $C=0$, equivalently $\delta=\frac{\pi}{2}$, the two towers reduce to Dirichlet--Neumann spectra on the two half-intervals. The thermodynamic trace is
\begin{align}
    Z &= \mathrm{Tr}\,\mathrm{e}^{-\beta H} = \prod_{n=0}^{\infty}\frac{1}{2\sinh\left[\frac{\beta\hbar}{L}\left(n\pi+\delta\right)\right]} \prod_{n=1}^{\infty}\frac{1}{2\sinh\left[\frac{\beta\hbar}{L}\left(n\pi-\delta\right)\right]} \notag\\
    &= \mathrm{e}^{-\frac{\pi\beta\hbar}{L}\sum_{n=0}^\infty\left(n+\frac{\delta}{\pi}\right) -\frac{\pi\beta\hbar}{L}\sum_{n=1}^\infty\left(n-\frac{\delta}{\pi}\right)} \prod_{n=0}^{\infty}\frac{1}{1-\mathrm{e}^{-\frac{2\beta\hbar}{L}\left(n\pi+\delta\right)}} \prod_{n=1}^{\infty}\frac{1}{1-\mathrm{e}^{-\frac{2\beta\hbar}{L}\left(n\pi-\delta\right)}} \notag\\
    &= \mathrm{e}^{\pi\frac{\beta\hbar}{L}\left[\left(\frac{\delta}{\pi}\right)^2-\frac{\delta}{\pi}+\frac{1}{6}\right]} \prod_{n=0}^{\infty}\frac{1}{1-\mathrm{e}^{-\frac{2\pi\hbar\beta}{L}\left(n+\frac{\delta}{\pi}\right)}} \prod_{n=0}^{\infty}\frac{1}{1-\mathrm{e}^{-\frac{2\pi\hbar\beta}{L}\left(n+1-\frac{\delta}{\pi}\right)}}\,.
    \label{eq:OpenChannelZ}
\end{align}
The last line uses the standard Hurwitz-$\zeta$ finite-part prescription~\cite{Elizalde:1994gf,Kirsten:2003py}, $\sum_{n=0}^\infty\left(n+\frac{\delta}{\pi}\right)+\sum_{n=1}^\infty\left(n-\frac{\delta}{\pi}\right)=\zeta\left(-1,\delta/\pi\right)+\zeta\left(-1,1-\delta/\pi\right)=-\left[\left(\frac{\delta}{\pi}\right)^2-\frac{\delta}{\pi}+\frac{1}{6}\right]$. An exponential cutoff selects the same finite part:
\begin{multline}
    \sum_{n=0}^\infty\left(n+\frac{\delta}{\pi}\right)\mathrm{e}^{-\lambda\left(n+\frac{\delta}{\pi}\right)}+\sum_{n=1}^\infty\left(n-\frac{\delta}{\pi}\right)\mathrm{e}^{-\lambda\left(n-\frac{\delta}{\pi}\right)} \\ = - \frac{\left(1-\frac{\delta}{\pi}\right)\cosh\left(\frac{\delta}{\pi}\lambda\right) + \frac{\delta}{\pi} \cosh \left[\left(1-\frac{\delta}{\pi}\right)\lambda\right]}{1-\cosh\lambda} = \frac{2}{\lambda^2}-\left[\left(\frac{\delta}{\pi}\right)^2-\frac{\delta}{\pi}+\frac{1}{6}\right]+\mathcal{O}(\lambda^2)\,.
\end{multline}
We adopt the Hurwitz-$\zeta$ finite part for the vacuum energy because it is compact and matches the finite part of the lattice trace directly. Any alternative prescription shifts $\log Z$ by regulator-local terms proportional to $\beta$~\cite{Vassilevich:2003xt}, which the entropy operator $1-\beta\partial_\beta$ annihilates without requiring a separate Hamiltonian shift convention. The open-channel logarithm and its difference from the $C=0$ value are
\begin{align}
    \log Z &= \pi\frac{\beta\hbar}{L}\left[\left(\frac{\delta}{\pi}\right)^2-\frac{\delta}{\pi}+\frac{1}{6}\right] \notag\\
    &\quad - \sum_{n=0}^\infty \log \left(1-\mathrm{e}^{-\frac{2\pi\hbar\beta}{L}\left(n+\frac{\delta}{\pi}\right)}\right) - \sum_{n=0}^\infty \log \left(1-\mathrm{e}^{-\frac{2\pi\hbar\beta}{L}\left(n+1-\frac{\delta}{\pi}\right)}\right)\,, \\
    \log\frac{Z(C)}{Z(0)} &= \pi\frac{\beta\hbar}{L}\left[\left(\frac{\delta}{\pi}\right)^2-\frac{\delta}{\pi}+\frac{1}{4}\right] \notag\\
    &\quad - \sum_{n=0}^\infty \log\frac{1-\mathrm{e}^{-\frac{2\pi\hbar\beta}{L}\left(n+\frac{\delta}{\pi}\right)}}{1-\mathrm{e}^{-\frac{2\pi\hbar\beta}{L}\left(n+\frac{1}{2}\right)}} - \sum_{n=0}^\infty \log\frac{1-\mathrm{e}^{-\frac{2\pi\hbar\beta}{L}\left(n+1-\frac{\delta}{\pi}\right)}}{1-\mathrm{e}^{-\frac{2\pi\hbar\beta}{L}\left(n+\frac{1}{2}\right)}}\,.
\end{align}

\subsection{Lattice spectrum and continuum limit}\label{subsec:LatticeContinuumLimit}

We discretize the two half-intervals by
\begin{equation}
    \frac{L}{2}=N_x a\,, \quad x_{L,j}=-ja\,, \quad x_{R,j}=ja\,, \quad j=0,1,...,N_x\,,
\end{equation}
with the continuum limit taken as
\begin{equation}
    N_x\to\infty\,, \quad a\to 0\,, \quad N_x a=\frac{L}{2}\,.
\end{equation}
The bulk spatial integrals become the quadrature sum $\int\mathrm{d}x\,\mathcal L_{\mathrm{bulk}}\to\sum_j w_j\mathcal L_{\mathrm{bulk},j}$. Every retained bulk variable in this regulator, including the two one-sided endpoints, carries $w_j=a$. The interface action already has one lower dimension and contains no spatial integral; its spatial discretization is
\begin{equation}
    S_{\mathrm{int}}\longrightarrow \int\mathrm{d}t\,C\phi_{L,0}(t)\dot\phi_{R,0}(t)\,.
    \label{eq:SpatialInterfaceDiscretization}
\end{equation}
No additional factor of $a$ multiplies this term, and the lattice contains $2N_x$ bulk variables. The outer Dirichlet conditions become
\begin{equation}
    \phi_{L,N_x}:=\phi_L\left(x_{L,N_x}\right)=0\,, \quad \phi_{R,N_x}:=\phi_R\left(x_{R,N_x}\right)=0\,.
\end{equation}
Using nearest-neighbor differences on each half-interval, the discretized Lagrangian is
\begin{equation}
    \mathcal{L} = \frac{a}{2}\sum_{j=0}^{N_x-1}\left(\dot{\phi}_{L,j}^2+\dot{\phi}_{R,j}^2\right) -\frac{1}{2a}\sum_{j=0}^{N_x-1}\left[\left(\phi_{L,j+1}-\phi_{L,j}\right)^2+\left(\phi_{R,j+1}-\phi_{R,j}\right)^2\right] + C\phi_{L,0}\dot{\phi}_{R,0}\,.
\end{equation}
The canonical momenta are
\begin{multline}
    \pi_{L,j}=a\dot{\phi}_{L,j}\,, j=0,1,...,N_x-1 \\ \pi_{R,0}=a\dot{\phi}_{R,0}+C\phi_{L,0}\,, \quad \pi_{R,j}=a\dot{\phi}_{R,j}\,, \quad j=1,2,...,N_x-1\,.
\end{multline}
The corresponding Hamiltonian is
\begin{multline}
    H = \frac{1}{2a}\sum_{j=0}^{N_x-1}\pi_{L,j}^2+\frac{1}{2a}\left(\pi_{R,0}-C\phi_{L,0}\right)^2 \\ +\frac{1}{2a}\sum_{j=1}^{N_x-1}\pi_{R,j}^2 +\frac{1}{2a}\sum_{j=0}^{N_x-1}\left[\left(\phi_{L,j+1}-\phi_{L,j}\right)^2+\left(\phi_{R,j+1}-\phi_{R,j}\right)^2\right]\,.
\end{multline}
The lattice equations of motion read
\begin{multline}
    a\ddot{\phi}_{L,j}=\frac{\phi_{L,j+1}-2\phi_{L,j}+\phi_{L,j-1}}{a}\,, \quad a\ddot{\phi}_{R,j}=\frac{\phi_{R,j+1}-2\phi_{R,j}+\phi_{R,j-1}}{a}\,; \\ a\ddot{\phi}_{L,0}=\frac{\phi_{L,1}-\phi_{L,0}}{a}+C\dot{\phi}_{R,0}\,, \quad a\ddot{\phi}_{R,0}+C\dot{\phi}_{L,0}=\frac{\phi_{R,1}-\phi_{R,0}}{a}\,.
\end{multline}
The normal-mode ansatz is
\begin{equation}
    \phi_{L,j}(t)=A\mathrm{e}^{-\mathrm{i}\omega t}\sin\left[\left(N_x-j\right)\alpha\right]\,, \quad \phi_{R,j}(t)=B\mathrm{e}^{-\mathrm{i}\omega t}\sin\left[\left(N_x-j\right)\alpha\right]\,, \quad \omega(\alpha)=\frac{2}{a}\sin\frac{\alpha}{2}\,.
\end{equation}
The interface equations reduce to the finite-dimensional linear system
\begin{equation}
    \begin{pmatrix} \cos\frac{\left(2N_x+1\right)\alpha}{2} & \mathrm{i}C\sin\left(N_x\alpha\right) \\
        -\mathrm{i}C\sin\left(N_x\alpha\right) & \cos\frac{\left(2N_x+1\right)\alpha}{2}
    \end{pmatrix}
    \begin{pmatrix} A \\ B
    \end{pmatrix}=0\,.
\end{equation}
For $0<\alpha<\pi$, the determinant condition gives two branches,
\begin{equation}
    \frac{\cos[(N_x+\tfrac12)\alpha]}{\sin(N_x\alpha)}=\pm |C|\,. \label{eq:SingleLatticeSecular}
\end{equation}
Between successive poles at $j\pi/N_x$ and $(j+1)\pi/N_x$, with $j=0,\ldots,N_x-2$, the left-hand side of~\eqref{eq:SingleLatticeSecular} ranges from $+\infty$ to $-\infty$, giving one root per branch. In the last interval its limit at $\alpha=\pi$ is $-(1+1/(2N_x))$. The positive branch therefore has a root in this interval for every $C$, and the negative branch has one for $|C|<1+1/(2N_x)$. At $C=0$ the two branches coincide and each frequency has multiplicity two.

At $\alpha=\pi$ the sine profile vanishes on every site. Dividing it by $\pi-\alpha$ before taking the limit yields a band-edge mode proportional to $(-1)^j(N_x-j)$, with frequency $2/a$, precisely at $|C|=1+1/(2N_x)$. Above this threshold the last root of the negative branch takes the form $\alpha=\pi+\mathrm{i}\kappa$, where
\begin{equation}
    |C|=\frac{\sinh[(N_x+\tfrac12)\kappa]}{\sinh(N_x\kappa)}\,, \quad \omega=\frac{2}{a}\cosh\frac{\kappa}{2}\,.
\end{equation}
The ratio increases from $1+1/(2N_x)$ to infinity for $\kappa>0$, so exactly one mode lies above the band. Counting multiplicities gives the full set of $2N_x$ positive frequencies,
\begin{equation}
    \omega_{\pm,r}(C;N_x)=\frac{2}{a}\sin\frac{\alpha_{\pm,r}(C;N_x)}{2}\,, \quad r=1,\ldots,N_x\,.
\end{equation}
Canonical quantization gives the finite-lattice spectrum
\begin{equation}
    E_{\{n_{s,r}\}} = \sum_{s=\pm}\sum_{r=1}^{N_x}\left(n_{s,r}+\frac{1}{2}\right)\hbar\omega_{s,r}\left(C;N_x\right)\,.
\end{equation}
The finite thermodynamic trace is
\begin{multline}
    Z = \mathrm{Tr}\,\mathrm{e}^{-\beta H} = \prod_{s=\pm}\prod_{r=1}^{N_x} \frac{1}{2\sinh\left[\frac{\beta\hbar}{a}\sin\frac{\alpha_{s,r}\left(C;N_x\right)}{2}\right]} \\ = \mathrm{e}^{-\frac{\beta\hbar}{a}\sum_{s=\pm}\sum_{r=1}^{N_x}\sin\frac{\alpha_{s,r}\left(C;N_x\right)}{2}} \prod_{s=\pm}\prod_{r=1}^{N_x} \frac{1}{1-\mathrm{e}^{-\frac{2\beta\hbar}{a}\sin\frac{\alpha_{s,r}\left(C;N_x\right)}{2}}}\,.
\end{multline}
Its logarithm is
\begin{equation}
    \log Z = -\frac{\beta\hbar}{a}\sum_{s=\pm}\sum_{r=1}^{N_x}\sin\frac{\alpha_{s,r}\left(C;N_x\right)}{2} - \sum_{s=\pm}\sum_{r=1}^{N_x} \log \left(1-\mathrm{e}^{-\frac{2\beta\hbar}{a}\sin\frac{\alpha_{s,r}\left(C;N_x\right)}{2}}\right)\,.
\end{equation}

The zero-point energy determines the linear cutoff term in $\log Z$ through
\begin{equation}
    \frac{L}{\hbar}E_0(N_x,C)=\frac{L}{2}\sum_{s,r}\omega_{s,r}(C;N_x)=\frac{8}{\pi}N_x^2+\mathcal{B}(C)N_x+O(1)\,.
\end{equation}
At $C=0$, summing the two degenerate branches with $\alpha_r=(2r-1)\pi/(2N_x+1)$ gives $aE_0(N_x,0)/\hbar=\csc[\pi/(4N_x+2)]-1$. Expansion at large $N_x$ then gives $\mathcal{B}(0)=4/\pi-2$.

To isolate the coupling-dependent part, evaluate the frequency determinant at $a\omega=\mathrm{i}(v^{-1}-v)$ with $0<v<1$. The spatial recurrence on each half-chain has solutions $v^{2j}$ and $v^{-2j}$. Imposing the outer Dirichlet condition and taking the determinant of the two remaining endpoint equations gives
\begin{equation}
    \prod_{s,r}\frac{(v^{-1}-v)^2+a^2\omega_{s,r}^2(C;N_x)}{(v^{-1}-v)^2+a^2\omega_{s,r}^2(0;N_x)}=1+C^2v^2\left(\frac{1-v^{4N_x}}{1+v^{4N_x+2}}\right)^2\,.
\end{equation}
The integral of the logarithm over $v^{-1}-v$ from zero to infinity equals $2\pi a[E_0(N_x,C)-E_0(N_x,0)]/\hbar$. This follows by rescaling each mode integral and using $\int_0^\infty\mathrm{d}u\,\log(1+u^{-2})=\pi$. The fraction on the right tends to one at fixed $v$ and is bounded by one. The limiting integrand $(1+v^{-2})\log(1+C^2v^2)$ is integrable on $(0,1)$. Using $L=2N_xa$ and integrating by parts gives
\begin{equation}
    \mathcal{B}(C)-\mathcal{B}(0) =\frac{1}{\pi}\int_0^1\mathrm{d}v\,(1+v^{-2})\log(1+C^2v^2) =\frac{2C^2}{\pi}\int_0^1\mathrm{d}v\,\frac{1-v^2}{1+C^2v^2}\,.
\end{equation}
For the full-cell regulator this yields
\begin{equation}
    \mathcal{B}(C)=\frac{2}{\pi}\left[1+\frac{1+C^2}{C}\arctan C\right]-2\,, \quad \mathcal{B}(0)=\frac{4}{\pi}-2\,. \label{eq:SingleLatticeLinearCoefficient}
\end{equation}
As a numerical check, we fitted the canonical $\log Z$ at $\beta\hbar/L=1$ to the powers $N_x^2$, $N_x$, $1$, $N_x^{-1}$ and $N_x^{-2}$ using $N_x=32,48,64,96,128,160$. At $C=0.5,1,2$ the fitted coefficient of $N_x$ agrees with $-\mathcal{B}(C)$ to within $5.3\times10^{-9}$.

As in the free-scalar calculation of appendix~\ref{app:FreeScalarReference}, the bulk and endpoint terms are local cutoff contributions~\cite{Vassilevich:2003xt}. Subtracting them leaves the continuum spectral partition function~\eqref{eq:OpenChannelZ}:
\begin{multline}
    \lim_{N_x\to\infty} \left(\log Z + \frac{\beta\hbar}{L} \left[\frac{8}{\pi} N_x^2 + \mathcal{B}(C) N_x\right]\right) \\ = \pi\frac{\beta\hbar}{L}\left[\left(\frac{\delta}{\pi}\right)^2-\frac{\delta}{\pi}+\frac{1}{6}\right] - \sum_{n=0}^\infty \log \left(1-\mathrm{e}^{-\frac{2\pi\hbar\beta}{L}\left(n+\frac{\delta}{\pi}\right)}\right) - \sum_{n=0}^\infty \log \left(1-\mathrm{e}^{-\frac{2\pi\hbar\beta}{L}\left(n+1-\frac{\delta}{\pi}\right)}\right)\,.
\end{multline}
The decoupled lattice already has an endpoint contribution to the vacuum energy. The difference $\mathcal B(C)-\mathcal B(0)$ is localized at the interface, where the Hamiltonians differ.

\subsection{Time-sliced functional determinant}\label{subsec:TimeSlicedFunctionalDeterminant}

We apply a local first-order Trotter regulator to the lattice Hamiltonian~\cite{Trotter:1959ytf} (appendix~\ref{app:QuantumPathIntegral}). At fixed spatial lattice the short-time approximation gives the canonical thermal trace as $N_t\to\infty$. Keeping the finite-dimensional measure explicit fixes the normalization of the same determinant in both orders of limits.

The Euclidean-time slicing obeys
\begin{equation}
    \tau_f - \tau_i = N_t \epsilon\,, \quad \tau_i = \tau_0\,, \quad \tau_f \equiv \tau_{N_t}\,.
\end{equation}
The continuum limit is then
\begin{equation}
    N_t\to\infty\,, \quad \epsilon\to 0\,, \quad N_t \epsilon = \tau_f - \tau_i\,.
\end{equation}
Each slice uses the field basis and resolution
\begin{multline}
    |\phi\rangle=\left(\bigotimes_{j=0}^{N_x-1}|\phi_{L,j}\rangle\right)\otimes \left(\bigotimes_{j=0}^{N_x-1}|\phi_{R,j}\rangle\right)\,, \\ 1=\int\mathrm{d}\phi|\phi\rangle\langle\phi|:=\int\prod_{j=0}^{N_x-1}\mathrm{d}\phi_{L,j}\mathrm{d}\phi_{R,j} |\phi\rangle\langle\phi|\,.
\end{multline}
We choose the momentum normalization
\begin{equation}
    \langle\phi|\pi\rangle=\frac{1}{\left(2\pi\hbar\right)^{N_x}} \mathrm{e}^{\frac{\mathrm{i}}{\hbar}\sum_{j=0}^{N_x-1}\left(\pi_{L,j}\phi_{L,j}+\pi_{R,j}\phi_{R,j}\right)}\,.
\end{equation}
Inserting the resolutions gives the Euclidean propagator
\begin{equation}
    \langle\phi_f|\mathrm{e}^{-H\left(\tau_f-\tau_i\right)/\hbar}|\phi_i\rangle = \lim \int \prod_{n=1}^{N_t-1}\mathrm{d}\phi_n \prod_{n=1}^{N_t}\langle\phi_n|\mathrm{e}^{-H\epsilon/\hbar}|\phi_{n-1}\rangle\,.
\end{equation}
The infinitesimal kernel is
\begin{align}
    &\quad\langle\phi_n|\mathrm{e}^{-H\epsilon/\hbar}|\phi_{n-1}\rangle \notag\\
    &\simeq \frac{1}{\left(2\pi\hbar\right)^{2N_x}}\int\mathrm{d}\pi_n \mathrm{e}^{-H_n\epsilon/\hbar+\frac{\mathrm{i}}{\hbar}\sum_{j=0}^{N_x-1}\pi_{L,n,j}\left(\phi_{L,n,j}-\phi_{L,n-1,j}\right)+\frac{\mathrm{i}}{\hbar}\sum_{j=0}^{N_x-1}\pi_{R,n,j}\left(\phi_{R,n,j}-\phi_{R,n-1,j}\right)} \notag\\
    &= \left(\frac{a}{2\pi\hbar\epsilon}\right)^{N_x} \mathrm{e}^{-\left[\frac{a}{2}\sum_{j=0}^{N_x-1}\left(\frac{\phi_{L,n,j}-\phi_{L,n-1,j}}{\epsilon}\right)^2 +\frac{1}{2a}\sum_{j=0}^{N_x-1}\left(\phi_{L,n,j+1}-\phi_{L,n,j}\right)^2\right]\epsilon/\hbar} \notag\\
    &\quad\cdot \mathrm{e}^{\frac{\mathrm{i}}{\hbar} C\phi_{L,n,0}\left(\phi_{R,n,0}-\phi_{R,n-1,0}\right)} \cdot \mathrm{e}^{-\left[\frac{a}{2}\sum_{j=0}^{N_x-1}\left(\frac{\phi_{R,n,j}-\phi_{R,n-1,j}}{\epsilon}\right)^2 + \frac{1}{2a}\sum_{j=0}^{N_x-1}\left(\phi_{R,n,j+1}-\phi_{R,n,j}\right)^2\right]\epsilon/\hbar}\,.
\end{align}
The real-time derivative coupling gives the factor $\mathrm{i}$. Under time slicing, $\int\mathrm{d}\tau$ becomes $\sum_n\epsilon$, so the temporal measure cancels the inverse step in the finite difference for $\partial_\tau\phi_{R,0}$ and leaves no explicit $\epsilon$ in the mixed exponential. Integration over the momenta of the positive lattice Hamiltonian defines the complex Gaussian. The bulk terms give its real part and the interface term its imaginary part. The finite-dimensional momentum integral thus fixes the value of the determinant before either continuum limit. Combining the slices gives
\begin{align}
    &\quad \langle\phi_f|\mathrm{e}^{-H\left(\tau_f-\tau_i\right)/\hbar}|\phi_i\rangle \notag\\
    &= \lim\left(\frac{a}{2\pi\hbar\epsilon}\right)^{N_tN_x} \int\prod_{n=1}^{N_t-1}\mathrm{d}\phi_n \notag\\
    &\quad\cdot \exp\Biggl\{-\frac{\epsilon}{\hbar}\sum_{n=1}^{N_t}\sum_{j=0}^{N_x-1} \biggl[\frac{a}{2}\left(\frac{\phi_{L,n,j}-\phi_{L,n-1,j}}{\epsilon}\right)^2 +\frac{1}{2a}\left(\phi_{L,n,j+1}-\phi_{L,n,j}\right)^2\biggr]\Biggr\} \notag\\
    &\quad\cdot \exp\Biggl\{\frac{\mathrm{i}}{\hbar} \sum_{n=1}^{N_t} C\phi_{L,n,0}\left(\phi_{R,n,0}-\phi_{R,n-1,0}\right)\Biggr\} \notag\\
    &\quad\cdot \exp\Biggl\{-\frac{\epsilon}{\hbar}\sum_{n=1}^{N_t}\sum_{j=0}^{N_x-1} \biggl[\frac{a}{2}\left(\frac{\phi_{R,n,j}-\phi_{R,n-1,j}}{\epsilon}\right)^2 + \frac{1}{2a}\left(\phi_{R,n,j+1}-\phi_{R,n,j}\right)^2\biggr]\Biggr\}\,.
\end{align}
The thermal trace makes the Euclidean-time lattice periodic, with $\tau_f-\tau_i=\beta\hbar$ and $\phi_{\lambda,0,j}\equiv\phi_{\lambda,N_t,j}$ ($\lambda\in\{L,R\}$), yielding
\begin{align}
    &\quad Z = \int\mathrm{d}\phi\langle\phi|\mathrm{e}^{-\beta H}|\phi\rangle \notag\\
    &= \lim\left(\frac{a}{2\pi\hbar\epsilon}\right)^{N_tN_x} \int\prod_{n=1}^{N_t}\mathrm{d}\phi_n \notag\\
    &\quad\cdot \exp\Biggl\{-\frac{\epsilon}{\hbar}\sum_{n=1}^{N_t}\sum_{j=0}^{N_x-1} \biggl[\frac{a}{2}\left(\frac{\phi_{L,n,j}-\phi_{L,n-1,j}}{\epsilon}\right)^2 +\frac{1}{2a}\left(\phi_{L,n,j+1}-\phi_{L,n,j}\right)^2\biggr]\Biggr\} \notag\\
    &\quad\cdot \exp\Biggl\{\frac{\mathrm{i}}{\hbar} \sum_{n=1}^{N_t} C\phi_{L,n,0}\left(\phi_{R,n,0}-\phi_{R,n-1,0}\right)\Biggr\} \notag\\
    &\quad\cdot \exp\Biggl\{-\frac{\epsilon}{\hbar}\sum_{n=1}^{N_t}\sum_{j=0}^{N_x-1} \biggl[\frac{a}{2}\left(\frac{\phi_{R,n,j}-\phi_{R,n-1,j}}{\epsilon}\right)^2 + \frac{1}{2a}\left(\phi_{R,n,j+1}-\phi_{R,n,j}\right)^2\biggr]\Biggr\} \notag\\
    &= \lim \left(\frac{a}{2\pi\hbar\epsilon}\right)^{N_tN_x} \int \prod_{n=1}^{N_t} \prod_{j=0}^{N_x-1} \mathrm{d}\phi_{L,n,j} \mathrm{d}\phi_{R,n,j} \notag\\
    &\quad\cdot \exp\Biggl\{-\frac{a}{2\hbar\epsilon} \sum{}^3 \phi_{\lambda_1,m,j}\delta_{\lambda_1\lambda_2}\biggl[\left(2\delta_{mn}-\delta_{m,n+1}-\delta_{m,n-1}\right)\delta_{jk} \notag\\
    &\qquad\qquad\qquad\qquad\qquad\qquad\qquad\quad + \frac{\epsilon^2}{a^2} \delta_{mn} \left(2\delta_{jk}-\delta_{j,k-1}-\delta_{j,k+1}-\delta_{j0}\delta_{k0}\right)\biggr]\phi_{\lambda_2,n,k}\Biggr\} \notag\\
    &\quad\cdot \exp\Biggl\{\frac{\mathrm{i}C}{2\hbar} \sum{}^3 \phi_{\lambda_1,m,j} \bigl[\delta_{\lambda_1L}\delta_{\lambda_2R}\left(\delta_{mn}-\delta_{m,n+1}\right) \notag\\
    &\qquad\qquad\qquad\qquad\qquad\quad +\delta_{\lambda_1R}\delta_{\lambda_2L}\left(\delta_{mn}-\delta_{m,n-1}\right)\bigr]\delta_{j0}\delta_{k0} \phi_{\lambda_2,n,k}\Biggr\} \notag\\
    &= \lim \prod_{r=1}^{2N_x} \prod_{k=1}^{N_t} \left[4\sin^2\frac{k\pi}{N_t} + \epsilon^2\Omega_r^2\right]^{-1/2} = \lim \prod_{r=1}^{2N_x} \frac{1}{2\sinh\left(N_t\mathrm{arcsinh}\frac{\beta\hbar\Omega_r}{2N_t}\right)}\,.
\end{align}
Here $\sum{}^3$ denotes $\sum_{\lambda_1,\lambda_2\in\{L,R\}}\sum_{m,n=1}^{N_t}\sum_{j,k=0}^{N_x-1}$. The positive roots $\Omega_r$ are determined by the vanishing determinant of
\begin{equation}
    \begin{pmatrix} \left(2\delta_{jk}-\delta_{j,k-1}-\delta_{j,k+1}-\delta_{j0}\delta_{k0}\right) - a^2 \Omega_s^2 \delta_{jk} & \mathrm{i}Ca\Omega_s\delta_{j0}\delta_{k0} \\
        -\mathrm{i}Ca\Omega_s\delta_{j0}\delta_{k0} & \left(2\delta_{jk}-\delta_{j,k-1}-\delta_{j,k+1}-\delta_{j0}\delta_{k0}\right) - a^2 \Omega_s^2 \delta_{jk}
    \end{pmatrix}\,.
\end{equation}
For the order $\lim_{N_x\to\infty}\lim_{N_t\to\infty}$, local subtraction reduces the determinant to the continuum spectral result:
\begin{multline}
    \lim_{N_x\to\infty}\left[\lim_{N_t\to\infty} \log Z + \frac{\beta\hbar}{L} \left(\frac{8}{\pi} N_x^2 + \mathcal{B}(C) N_x\right)\right] \\ = \frac{\beta\hbar}{L}\left(\frac{\delta^2}{\pi}-\delta+\frac{\pi}{6}\right) - \sum_{n=0}^\infty \log \left(1-\mathrm{e}^{-\frac{2\pi\hbar\beta}{L}\left(n+\frac{\delta}{\pi}\right)}\right) - \sum_{n=0}^\infty \log \left(1-\mathrm{e}^{-\frac{2\pi\hbar\beta}{L}\left(n+1-\frac{\delta}{\pi}\right)}\right)\,.
\end{multline}

\section{Defect entropy}\label{sec:OpenChannelDefectEntropy}

To extract the high-temperature constant, we write the renormalized open-channel product of eq.~\eqref{eq:OpenChannelZ} as
\begin{equation}
    \log Z=\frac{\beta\hbar}{L}\left(\frac{\delta^2}{\pi}-\delta+\frac{\pi}{6}\right)-\sum_{n=0}^\infty \log \left(1-\mathrm{e}^{-\frac{2\pi\hbar\beta}{L}\left(n+\frac{\delta}{\pi}\right)}\right) - \sum_{n=0}^\infty \log \left(1-\mathrm{e}^{-\frac{2\pi\hbar\beta}{L}\left(n+1-\frac{\delta}{\pi}\right)}\right)\,.
\end{equation}
The limit $\beta\to0$ must be taken on each shifted infinite product as a whole; termwise expansion of its logarithms is nonuniform. Standard $q$-shifted-factorial asymptotics~\cite{McIntosh:1999qshifted} give, for the first tower,
\begin{multline}
    \sum_{n=0}^\infty \log \left(1-\mathrm{e}^{-\frac{2\pi\hbar\beta}{L}\left(n+\frac{\delta}{\pi}\right)}\right) = \log \left(\mathrm{e}^{-\frac{2\pi\hbar\beta}{L}\frac{\delta}{\pi}};\mathrm{e}^{-\frac{2\pi\hbar\beta}{L}}\right)_\infty \\ = -\frac{\pi^2/6}{2\pi\beta\hbar/L} + \left(\frac{1}{2}-\frac{\delta}{\pi}\right) \log \frac{2\pi\hbar\beta}{L} + \frac{1}{2} \log \left(2\pi\right) - \log\Gamma\left(\frac{\delta}{\pi}\right) + \mathcal{O}(\beta)\,.
\end{multline}
The second tower has the complementary shift. Adding the two asymptotic products gives
\begin{multline}
    \sum_{n=0}^\infty \log \left(1-\mathrm{e}^{-\frac{2\pi\hbar\beta}{L}\left(n+\frac{\delta}{\pi}\right)}\right) + \sum_{n=0}^\infty \log \left(1-\mathrm{e}^{-\frac{2\pi\hbar\beta}{L}\left(n+1-\frac{\delta}{\pi}\right)}\right) \\ = -\frac{\pi^2/3}{2\pi\beta\hbar/L} + \log\left(2\sin\delta\right) + \mathcal{O}(\beta)\,.
\end{multline}
Euler's reflection formula $\Gamma\left(\frac{\delta}{\pi}\right)\Gamma\left(1-\frac{\delta}{\pi}\right)=\frac{\pi}{\sin\delta}$ combines the two constants. Substitution into the open-channel product gives
\begin{equation}
    \log Z=\frac{\pi L}{6\beta\hbar}-\log\left(2\sin\delta\right)+\mathcal{O}(\beta)\,.
\end{equation}
Local subtraction gives this continuum product. At fixed cutoff the subtracted vacuum-energy terms are proportional to $\beta$, so $1-\beta\partial_\beta$ annihilates them and preserves the constant.

The thermal entropy before reference subtraction is
\begin{equation}
    S\left(\beta,\delta\right)=\left(1-\beta\partial_\beta\right)\log Z\left(\beta,\delta\right)\,.
\end{equation}
The high-temperature expansion then gives
\begin{equation}
    S\left(\beta,\delta\right)=\left(1-\beta\partial_\beta\right)\left[\frac{\pi L}{6\beta\hbar}-\log\left(2\sin\delta\right)+\mathcal{O}(\beta)\right]=\frac{\pi L}{3\beta\hbar}-\log\left(2\sin\delta\right)+\mathcal{O}(\beta)\,.
\end{equation}
The leading term is the bulk thermal entropy. The constant depends on the interface phase.

At $C=0$, equivalently $\delta=\pi/2$, the same expansion gives
\begin{equation}
    S\left(\beta,\pi/2\right)=\frac{\pi L}{3\beta\hbar}-\log2+\mathcal{O}(\beta)\,.
\end{equation}
The modular transform in section~\ref{subsec:ReversedLimitsFinitePart} gives the same high-temperature constant. Subtracting the entropy at the same-family reference $C=0$ gives the defect entropy
\begin{equation}
    S_{\mathrm{defect}}(\delta)=\lim_{\beta\to0}\left[S\left(\beta,\delta\right)-S\left(\beta,\pi/2\right)\right]=-\log\left(\sin\delta\right)\,.
\end{equation}
Using $\tan\delta=1/|C|$, or $\sin\delta=1/\sqrt{1+C^2}$, gives
\begin{equation}
    S_{\mathrm{defect}}(C)=\frac12\log\left(1+C^2\right)\,.
    \label{eq:DefectEntropy}
\end{equation}
Equation~\eqref{eq:DefectEntropy} takes the continuum limit before the high-temperature limit. At fixed $N_x$, the product of the positive frequencies is independent of $C$, since its square is $\det\mathcal H=\det K$ in~\eqref{eq:SpatialLatticeHamiltonianMatrix}. The finite oscillator product then gives $\log[Z(C)/Z(0)]=O(\beta^2)$ as $\beta\to0$, so taking the high-temperature limit first gives zero for the entropy difference.

\section{Closed-channel interpretation}\label{sec:ClosedChannelInterpretation}

\subsection{Reversed order of limits and modular finite part}\label{subsec:ReversedLimitsFinitePart}

In section~\ref{subsec:TimeSlicedFunctionalDeterminant} we took the temporal continuum limit before $N_x\to\infty$. We now take $N_x\to\infty$ at fixed $N_t$, followed by $N_t\to\infty$. The open-channel frequencies are the same in both calculations. The order of limits selects the representation of their partition function.

Diagonalize the Euclidean-time direction and write its $l$-th Fourier mode as
\begin{equation}
    \theta_l=2\pi l/N_t\,, \quad l=1,\ldots,N_t\,.
\end{equation}
Each temporal mode leaves a matrix on the spatial sites of the two half-intervals. Let $A_l$ be the one-sided free operator. The indices $j,k=0,\ldots,N_x-1$ run over the dynamical variables after eliminating the outer Dirichlet value; the last Laplacian term records the one-sided endpoint at $j=0$:
\begin{equation}
    (A_l)_{jk} = 4 \sin^2 \frac{\theta_l}{2} \delta_{jk} + \frac{\epsilon^2}{a^2} \left(2\delta_{jk}-\delta_{j,k-1}-\delta_{j,k+1}-\delta_{j0}\delta_{k0}\right)\,.
\end{equation}
The interface couples the two copies only at $j=0$, so each two-component block is a rank-one endpoint mixing of the decoupled operators:
\begin{multline}
    \det = \prod_{l=1}^{N_t} \det
    \begin{pmatrix} A_l & -\frac{\mathrm{i}C\epsilon}{a} \left(1-\mathrm{e}^{-\mathrm{i}\theta_l}\right) \delta_{j0}\delta_{k0} \\
        -\frac{\mathrm{i}C\epsilon}{a} \left(1-\mathrm{e}^{\mathrm{i}\theta_l}\right) \delta_{j0}\delta_{k0} & A_l
    \end{pmatrix} \\ = \prod_{l=1}^{N_t} \det{}^2 A_l \left[1+4 \left(\frac{\epsilon C}{a}\right)^2 \sin^2 \frac{\theta_l}{2} \left(A_l^{-1}\right)_{00}^2\right]\,.
\end{multline}
The Schur complement, equivalently the matrix-determinant lemma, gives the second line; denoting the finite-$(N_x,N_t)$ time-sliced determinant again by $Z$ prior to taking the continuum limits, we have
\begin{equation}
    \log Z = - \sum_{l=1}^{N_t} \log \det A_l - \frac{1}{2} \sum_{l=1}^{N_t} \log \left[1+4 \left(\frac{C \beta\hbar/N_t}{L/\left(2N_x\right)}\right)^2 \sin^2 \frac{\theta_l}{2} \left(A_l^{-1}\right)_{00}^2\right]\,.
\end{equation}

We take the limits in the order $\lim_{N_t\to\infty}\lim_{N_x\to\infty}$. At fixed $N_t$, the first term is the bulk determinant of the decoupled half-intervals. With $\mu_l=2\operatorname{arcsinh}\!\left[(a/\epsilon)|\sin(\theta_l/2)|\right]$, the finite-lattice determinant takes the form
\begin{multline}
    - \sum_{l=1}^{N_t} \log \det A_l = - \sum_{l=1}^{N_t} \log \left(\left(\frac{\beta\hbar}{L}\frac{2N_x}{N_t}\right)^{2N_x} \frac{\cosh\left[\left(N_x+\frac{1}{2}\right)\mu_l\right]}{\cosh\frac{\mu_l}{2}}\right) \\ = -2N_xN_t\log\left(\frac{\beta\hbar}{L}\frac{2N_x}{N_t}\right) - \sum_{l=1}^{N_t} \log\frac{\cosh\left[\left(N_x+\frac{1}{2}\right)\mu_l\right]}{\cosh\frac{\mu_l}{2}}\,.
\end{multline}
The first term on the right is local and bulk-supported. Subtracting it leaves
\begin{multline}
    \lim_{N_x\to\infty} \left[- \sum_{l=1}^{N_t} \log \det A_l + 2N_xN_t\log \frac{\beta\hbar/L}{N_t/\left(2N_x\right)}\right] \\ = - \lim_{N_x\to\infty} \sum_{l=1}^{N_t} \log\frac{\cosh\left[\left(N_x+\frac{1}{2}\right)\mu_l\right]}{\cosh\frac{\mu_l}{2}} = - \sum_{l=1}^{N_t} \log\cosh\left(\frac{N_t}{\beta\hbar/L} \sin \frac{\pi l}{N_t}\right)\,.
\end{multline}
The interface block at the same fixed $N_t$ then gives
\begin{multline}
    \lim_{N_x\to\infty} \left(\log Z + 2N_xN_t\log\frac{\beta\hbar/L}{N_t/\left(2N_x\right)}\right) \\ = - \sum_{l=1}^{N_t} \log\cosh\left(\frac{N_t}{\beta\hbar/L} \sin \frac{\pi l}{N_t}\right) - \frac{1}{2} \sum_{l=1}^{N_t} \log \left[1+C^2\tanh^2\left(\frac{N_t}{\beta\hbar/L} \sin \frac{\pi l}{N_t}\right)\right]\,.
\end{multline}
After the spatial limit, expand the bulk and interface terms separately as $N_t\to\infty$. The bulk term is
\begin{multline}
    -\sum_{l=1}^{N_t} \log\cosh\left(\frac{N_t}{\beta\hbar/L} \sin \frac{\pi l}{N_t}\right) = -\sum_{l=1}^{N_t} \left[\frac{N_t}{\beta\hbar/L} \sin \frac{\pi l}{N_t} - \log 2 + \log \left(1+\mathrm{e}^{-\frac{2N_t}{\beta\hbar/L} \sin \frac{\pi l}{N_t}}\right)\right] \\ = -\frac{N_t}{\beta\hbar/L} \cot \frac{\pi}{2N_t} + N_t \log 2 - \sum_{l=1}^{N_t} \log \left(1+\mathrm{e}^{-\frac{2N_t}{\beta\hbar/L} \sin \frac{\pi l}{N_t}}\right) \\ = - \frac{2N_t^2}{\pi\beta\hbar/L} + \left(N_t-1\right) \log 2 + \frac{\pi}{6\beta\hbar/L} - 2 \sum_{m=1}^\infty \log \left(1+\mathrm{e}^{-\frac{2\pi m}{\beta\hbar/L}}\right) + o(1)\,.
\end{multline}
The interface-dependent term is
\begin{multline}
    - \frac{1}{2} \sum_{l=1}^{N_t} \log \left[1+C^2\tanh^2\left(\frac{N_t}{\beta\hbar/L} \sin \frac{\pi l}{N_t}\right)\right] \\ = -\frac{N_t}{2} \log\left(1+C^2\right) -\frac{1}{2} \sum_{l=1}^{N_t} \log\frac{1+C^2\tanh^2\left(\frac{N_t}{\beta\hbar/L} \sin \frac{\pi l}{N_t}\right)}{1+C^2} \\ =-\frac{N_t-1}{2} \log\left(1+C^2\right) - \sum_{m=1}^\infty \log \frac{1+C^2\tanh^2\frac{m\pi}{\beta\hbar/L}}{1+C^2} + o(1)\,.
\end{multline}
Terms proportional to $N_t^2$ and $N_t$ are local artifacts of this regulator order, realizing the general heat-kernel organization of local determinant terms~\cite{Vassilevich:2003xt}. Their subtraction leaves the finite object to be compared with the closed-channel amplitude:
\begin{multline}
    \lim_{N_t\to\infty}\left[\lim_{N_x\to\infty} \left(\log Z + 2N_xN_t\log\frac{\beta\hbar/L}{N_t/\left(2N_x\right)}\right) + \frac{2N_t^2}{\pi\beta\hbar/L} + \left(\frac{\log\left(1+C^2\right)}{2}-\log 2\right) N_t\right] \\ = \frac{\pi/6}{\beta\hbar/L} + \left(\frac{\log\left(1+C^2\right)}{2}-\log 2\right) - 2 \sum_{m=1}^\infty \log \left(1+\mathrm{e}^{-\frac{2\pi m}{\beta\hbar/L}}\right) - \sum_{m=1}^\infty \log \frac{1+C^2\tanh^2\frac{m\pi}{\beta\hbar/L}}{1+C^2} \\ = \frac{\pi/6}{\beta\hbar/L} - \log\left(2\sin\delta\right) - \sum_{m=1}^\infty \log\left[1-2\cos\left(2\delta\right)\mathrm{e}^{-\frac{2\pi m}{\beta\hbar/L}}+\mathrm{e}^{-\frac{4\pi m}{\beta\hbar/L}}\right]\,.
\end{multline}
This form also exposes the high-temperature expansion used in section~\ref{sec:OpenChannelDefectEntropy}.

The two products are related by the Siegel transformation for real characteristics, $-g_{[a_1,a_2]}(-1/\tau)=\mathrm{i}g_{[a_2,-a_1]}(\tau)$, whose rational-characteristic and theta/eta foundations are reviewed in~\cite{JTNB_2008__20_2_289_0,Eum_Koo_Shin_2016,apostol2012modular} and extended to real characteristics in appendix~\ref{app:SiegelTransformation}. The open-channel form is
\begin{multline}
    - \log\left[-g_{\left[\frac{\delta}{\pi}, 0\right]}\left(\mathrm{i}\frac{\beta\hbar}{L}\right)\right] \\ = \pi\frac{\beta\hbar}{L}\left[\left(\frac{\delta}{\pi}\right)^2-\frac{\delta}{\pi}+\frac{1}{6}\right] - \sum_{n=0}^\infty \log \left(1-\mathrm{e}^{-\frac{2\pi\hbar\beta}{L}\left(n+\frac{\delta}{\pi}\right)}\right) - \sum_{n=0}^\infty \log \left(1-\mathrm{e}^{-\frac{2\pi\hbar\beta}{L}\left(n+1-\frac{\delta}{\pi}\right)}\right)\,.
\end{multline}
The transformed characteristic gives
\begin{multline}
    -\log\left[\mathrm{i}g_{\left[0,-\frac{\delta}{\pi}\right]}\left(\frac{\mathrm{i}}{\beta\hbar/L}\right)\right] \\ = \frac{\pi/6}{\beta\hbar/L} - \log\left(2\sin\delta\right) - \sum_{m=1}^\infty \log\left[1 - 2 \cos\left(2\delta\right) \mathrm{e}^{-\frac{2\pi m}{\beta\hbar/L}} + \mathrm{e}^{-\frac{4\pi m}{\beta\hbar/L}}\right]\,.
\end{multline}
In terms of the time step $\epsilon=\beta\hbar/N_t$, the subtracted determinant is
\begin{equation}
    \lim_{\epsilon\to 0}\left[\lim_{N_x\to\infty} \left(\log Z + 2N_x\frac{\beta\hbar}{\epsilon}\log\frac{\epsilon}{L/\left(2N_x\right)}\right) + \frac{2L\beta\hbar}{\pi\epsilon^2} + \left(\frac{\log\left(1+C^2\right)}{2}-\log 2\right)\frac{\beta\hbar}{\epsilon}\right]\,.
\end{equation}
Each displayed counterterm is proportional to $\beta\hbar$ and drops out of the entropy.

\subsection{Closed-channel path integral}\label{subsec:ClosedChannelPathIntegral}

We evaluate the closed-channel Gaussian integral using the exact oscillator propagator of appendix~\ref{app:QuantumPathIntegral}. Time is continuous for each mode, and we use the lattice finite part for the remaining Fourier product. The spatial coordinate $y$ runs along the original Euclidean-time circle, with
\begin{equation}
    y\sim y+\beta\hbar\,,
\end{equation}
and the original interval becomes a nonperiodic Euclidean propagation direction:
\begin{equation}
    \tau\in\left[-L/2,L/2\right]\,.
\end{equation}
The original Dirichlet conditions fix the initial and final field configurations,
\begin{equation}
    \phi_L\left(\tau=-\frac{L}{2},y\right)=0\,, \quad \phi_R\left(\tau=\frac{L}{2},y\right)=0\,.
\end{equation}
Away from the midpoint insertion, the two fields propagate freely on their respective half-intervals:
\begin{equation}
    S_{\mathrm{bulk}} = \int_{-L/2}^0\mathrm{d}\tau \int_0^{\beta\hbar}\mathrm{d}y \frac{1}{2} \left[\left(\partial_\tau \phi_L\right)^2 + \left(\partial_y \phi_L\right)^2\right] + \int_0^{L/2}\mathrm{d}\tau \int_0^{\beta\hbar}\mathrm{d}y \frac{1}{2} \left[\left(\partial_\tau \phi_R\right)^2 + \left(\partial_y \phi_R\right)^2\right]\,.
\end{equation}
At the midpoint $\tau=0$, the interface contributes the local insertion
\begin{equation}
    S_{\mathrm{defect}} = -\mathrm{i}C\int_0^{\beta\hbar}\mathrm{d}y\phi_L\left(0,y\right)\partial_y\phi_R\left(0,y\right)\,.
\end{equation}
The closed-channel action is
\begin{equation}
    S = S_{\mathrm{bulk}} + S_{\mathrm{defect}}\,.
\end{equation}

Periodicity in the new spatial direction permits the real Fourier expansion ($\sigma\in\{L,R\}$, $k_n=2\pi n/(\beta\hbar)$)
\begin{equation}
    \phi_\sigma\left(\tau,y\right)=\frac{q_{\sigma,0}(\tau)}{\sqrt{\beta\hbar}}+\sum_{n=1}^{\infty}\sqrt{\frac{2}{\beta\hbar}}\left[q_{\sigma,n}^{(c)}(\tau)\cos k_n y+q_{\sigma,n}^{(s)}(\tau)\sin k_n y\right]\,.
\end{equation}
Substitution into $S_{\mathrm{bulk}}$ gives
\begin{multline}
    S_{\mathrm{bulk}}=\int_{-L/2}^{0}\frac{\mathrm{d}\tau}{2}\left[\left(\partial_\tau q_{L,0}\right)^2+\sum_{n=1}^{\infty}\left(S_{L,n}^{(c)}+S_{L,n}^{(s)}\right)\right] \\
    {}+\int_{0}^{L/2}\frac{\mathrm{d}\tau}{2}\left[\left(\partial_\tau q_{R,0}\right)^2+\sum_{n=1}^{\infty}\left(S_{R,n}^{(c)}+S_{R,n}^{(s)}\right)\right]\,,
\end{multline}
where
\begin{equation}
    S_{\sigma,n}^{(c,s)}=\left(\partial_\tau q_{\sigma,n}^{(c,s)}\right)^2+k_n^2\left(q_{\sigma,n}^{(c,s)}\right)^2\,, \quad \sigma\in\{L,R\}\,.
\end{equation}
The zero modes decouple from $S_{\mathrm{defect}}$, while the nonzero part factorizes by Fourier level:
\begin{equation}
    S_{\mathrm{defect}}=\sum_{n=1}^{\infty}S_{\mathrm{defect},n}\,, \quad S_{\mathrm{defect},n}=-\mathrm{i}Ck_n\left(q_{L,n}^{(c)}(0)q_{R,n}^{(s)}(0)-q_{L,n}^{(s)}(0)q_{R,n}^{(c)}(0)\right)\,.
\end{equation}

Let $\hat{\rho}$ map the left field states to the right field states. Its kernel in the field basis is
\begin{equation}
    \langle\phi_R|\hat{\rho}|\phi_L\rangle=\mathrm{e}^{-S_{\mathrm{defect}}[\phi_L,\phi_R]/\hbar}\,. \label{eq:ClosedInterfaceKernel}
\end{equation}
At $C=0$ the kernel equals one, and the two midpoint fields are integrated independently. Inserting a field-basis resolution on each side gives
\begin{equation}
    Z=\int\mathrm{d}\phi_R\,\mathrm{d}\phi_L\,\langle\phi_f|\mathrm{e}^{-LH_{\mathrm{bulk}}/(2\hbar)}|\phi_R\rangle \langle\phi_R|\hat{\rho}|\phi_L\rangle \langle\phi_L|\mathrm{e}^{-LH_{\mathrm{bulk}}/(2\hbar)}|\phi_i\rangle\,.
\end{equation}
The bulk Hamiltonian and insertion factorize in the same Fourier basis, so
\begin{equation}
    Z=Z_0\prod_{n=1}^{\infty}Z_n\,.
\end{equation}
Here $Z_0$ is the $C$-independent zero-mode factor, whose bulk action is
\begin{equation}
    S_{\mathrm{bulk},0}=\frac12\int_{-L/2}^{0}\mathrm{d}\tau\,\dot q_{L,0}^{\,2}+\frac12\int_{0}^{L/2}\mathrm{d}\tau\,\dot q_{R,0}^{\,2}\,.
\end{equation}
These are free-particle kernels from each outer Dirichlet value to its midpoint value. With
\begin{equation}
    K_0\left(x;L/2\right):=\langle x|\mathrm{e}^{-\frac{L}{2\hbar}H_0}|0\rangle=\frac{1}{\sqrt{\pi\hbar L}}\exp\left(-\frac{x^2}{\hbar L}\right)\,, \quad H_0=\frac{p^2}{2}\,,
\end{equation}
the zero-mode contribution is
\begin{equation}
    Z_0=\int_{\mathbb{R}}\mathrm{d}q_{L,0}\,K_0\left(q_{L,0};L/2\right)\int_{\mathbb{R}}\mathrm{d}q_{R,0}\,K_0\left(q_{R,0};L/2\right)=1\,.
\end{equation}
The normalized free-particle kernels give a $C$-independent zero-mode factor and no midpoint determinant. For $n\ge1$, define the oscillator kernel
\begin{equation}
    K_n\left(x;L/2\right):=\langle x|\mathrm{e}^{-\frac{L}{2}H_n/\hbar}|0\rangle\,.
\end{equation}
For $H_n=\frac12p^2+\frac12k_n^2q^2$, the exact kernel is
\begin{equation}
    K_n\left(x;L/2\right)=\left(\frac{k_n}{2\pi\hbar\sinh\left(k_nL/2\right)}\right)^{1/2}\exp\left[-\frac{k_n}{2\hbar}\coth\left(\frac{k_nL}{2}\right)x^2\right]\,.
\end{equation}
Then the $n$-th nonzero Fourier level is
\begin{multline}
    Z_n=\int_{\mathbb{R}^4}\mathrm{d}q_{L,n}^{(c)}(0)\mathrm{d}q_{L,n}^{(s)}(0)\mathrm{d}q_{R,n}^{(c)}(0)\mathrm{d}q_{R,n}^{(s)}(0) \\ \cdot K_n\left(q_{L,n}^{(c)}(0);L/2\right)K_n\left(q_{L,n}^{(s)}(0);L/2\right)\mathrm{e}^{-S_{\mathrm{defect},n}/\hbar}K_n\left(q_{R,n}^{(c)}(0);L/2\right)K_n\left(q_{R,n}^{(s)}(0);L/2\right)\,.
\end{multline}
Substituting the kernel and $S_{\mathrm{defect},n}$ gives the four-dimensional Gaussian
\begin{multline}
    Z_n=\left(\frac{k_n}{2\pi\hbar\sinh\left(k_nL/2\right)}\right)^2\int_{\mathbb{R}^4}\mathrm{d}q_{L,n}^{(c)}(0)\mathrm{d}q_{L,n}^{(s)}(0)\mathrm{d}q_{R,n}^{(c)}(0)\mathrm{d}q_{R,n}^{(s)}(0) \\ \cdot\mathrm{e}^{-\frac{k_n}{2\hbar}\coth\left(\frac{k_nL}{2}\right)\left(q_{L,n}^{(c)}(0)^2+q_{L,n}^{(s)}(0)^2+q_{R,n}^{(c)}(0)^2+q_{R,n}^{(s)}(0)^2\right)} \\ \cdot\mathrm{e}^{\frac{\mathrm{i}}{\hbar}Ck_n\left(q_{L,n}^{(c)}(0)q_{R,n}^{(s)}(0)-q_{L,n}^{(s)}(0)q_{R,n}^{(c)}(0)\right)}\,.
\end{multline}
The variables split into the $\left(q_{L,n}^{(c)}(0),q_{R,n}^{(s)}(0)\right)$ and $\left(q_{L,n}^{(s)}(0),q_{R,n}^{(c)}(0)\right)$ blocks. Each block has determinant
\begin{equation}
    \frac{k_n^2}{4\hbar^2} \left(C^2+\coth^2\frac{k_nL}{2}\right)\,,
\end{equation}
and therefore
\begin{equation}
    Z_n=\left(\frac{k_n}{2\pi\hbar\sinh\frac{k_nL}{2}}\right)^2\frac{\pi^2}{\frac{k_n^2}{4\hbar^2} \left(C^2+\coth^2\frac{k_nL}{2}\right)}=\frac{1}{\cosh^2\frac{k_nL}{2}+C^2\sinh^2\frac{k_nL}{2}}\,.
\end{equation}
Using $C^2=\cot^2\delta$ rewrites the single-mode factor as
\begin{equation}
    Z_n=\frac{4\sin^2\delta\,\mathrm{e}^{-\frac{2\pi nL}{\beta\hbar}}}{1-2\cos\left(2\delta\right)\mathrm{e}^{-\frac{2\pi nL}{\beta\hbar}}+\mathrm{e}^{-\frac{4\pi nL}{\beta\hbar}}}\,.
\end{equation}
Since $Z_0=1$, the bare product becomes
\begin{equation}
    Z=\prod_{n=1}^{\infty}\frac{4\sin^2\delta\,\mathrm{e}^{-\frac{2\pi nL}{\beta\hbar}}}{1-2\cos\left(2\delta\right)\mathrm{e}^{-\frac{2\pi nL}{\beta\hbar}}+\mathrm{e}^{-\frac{4\pi nL}{\beta\hbar}}}\,.
\end{equation}
The spatially regulated finite part of this bare product is compactly represented by $\zeta$-function notation:
\begin{equation}
    \prod_{n=1}^{\infty}4\sin^2\delta=\left(4\sin^2\delta\right)^{\zeta(0)}=\frac{1}{2\sin\delta}\,, \quad \prod_{n=1}^{\infty}\mathrm{e}^{-\frac{2\pi nL}{\beta\hbar}}=\mathrm{e}^{-\frac{2\pi L}{\beta\hbar}\zeta(-1)}=\mathrm{e}^{\frac{\pi L}{6\beta\hbar}}\,.
\end{equation}
Therefore
\begin{equation}
    Z=\frac{\mathrm{e}^{\frac{\pi L}{6\beta\hbar}}}{2\sin\delta}\prod_{n=1}^{\infty}\frac{1}{1-2\cos\left(2\delta\right)\mathrm{e}^{-\frac{2\pi nL}{\beta\hbar}}+\mathrm{e}^{-\frac{4\pi nL}{\beta\hbar}}}\,,
\end{equation}
or equivalently
\begin{equation}
    \log Z=\frac{\pi L}{6\beta\hbar}-\log\left(2\sin\delta\right)-\sum_{n=1}^{\infty}\log\left[1-2\cos\left(2\delta\right)\mathrm{e}^{-\frac{2\pi nL}{\beta\hbar}}+\mathrm{e}^{-\frac{4\pi nL}{\beta\hbar}}\right]\,.
\end{equation}

\subsection{Closed channel from boundary states}\label{subsec:ClosedChannelBoundaryState}

In boundary conformal field theory~\cite{Cardy:2004hm,Blumenhagen:2009zz}, folding the free-boson interface gives a boundary-state overlap~\cite{Bachas:2001vj,Becker:2017zai}. The thermal circle of circumference $\beta\hbar$ becomes spatial. The interface separates two segments of Euclidean evolution along the original interval,
\begin{equation}
    Z = \langle\langle D_R,0|\mathrm{e}^{-\frac{L}{2}\mathcal{H}}\hat{\rho}\mathrm{e}^{-\frac{L}{2}\mathcal{H}}|D_L,0\rangle\rangle\,.
\end{equation}
Appendix~\ref{app:ClosedChannelReference} records the free-boson reference amplitudes.

Maintaining the closed-channel convention of section~\ref{subsec:ClosedChannelPathIntegral} in which $y\sim y+\beta\hbar$ runs along the periodic spatial circle, we denote the folded propagation coordinate by $s\in[-L/2,0]$ and fold the right half-interval onto the left via $\phi_R^{\mathrm{fold}}(s,y):=\phi_R(-s,y)$ (or $\phi_R^{\mathrm{fold}}(t,s):=\phi_R(t,-s)$ in real time). The doubled field is
\begin{equation}
    \Phi = \left(\phi_L,\phi_R^{\mathrm{fold}}\right)^T\,, \quad Z = \langle\langle D,D|\mathrm{e}^{-\frac{L}{2}\mathcal{H}}|\text{Interface}\rangle\rangle\,.
\end{equation}
The closed-channel Hamiltonian describes two free bosons on a circle of circumference $\beta\hbar$,
\begin{equation}
    \mathcal{H} = \frac{2\pi}{\beta\hbar} \sum_{\sigma\in\{L,R\}} \left(L_0^{(\sigma)}+\bar{L}_0^{(\sigma)}-\frac{c}{12}\right)\,, \quad c=1\ \text{for each boson}\,.
\end{equation}
Our convention splits the zero-mode momentum equally between the left- and right-moving Virasoro generators,
\begin{equation}
    L_0^{(\sigma)}=\frac{p_\sigma^2}{4}+\sum_{n=1}^\infty \alpha_{-n}^{(\sigma)}\alpha_n^{(\sigma)}\,, \quad \bar{L}_0^{(\sigma)}=\frac{p_\sigma^2}{4}+\sum_{n=1}^\infty \bar{\alpha}_{-n}^{(\sigma)}\bar{\alpha}_n^{(\sigma)}\,, \quad \sigma\in\{L,R\}\,.
\end{equation}
For $n>0$, introduce canonical oscillators through
\begin{equation}
    \alpha_n^{(\sigma)}=\sqrt{n}\,a_n^{(\sigma)}\,, \quad \alpha_{-n}^{(\sigma)}=\sqrt{n}\,a_n^{(\sigma)\dagger}\,, \quad \bar{\alpha}_n^{(\sigma)}=\sqrt{n}\,\bar{a}_n^{(\sigma)}\,, \quad \bar{\alpha}_{-n}^{(\sigma)}=\sqrt{n}\,\bar{a}_n^{(\sigma)\dagger}\,.
\end{equation}
Their bilinears are number operators,
\begin{equation}
    \alpha_{-n}^{(\sigma)}\alpha_n^{(\sigma)}=nN_n^{(\sigma)}\,, \quad \bar{\alpha}_{-n}^{(\sigma)}\bar{\alpha}_n^{(\sigma)}=n\bar{N}_n^{(\sigma)}\,,
\end{equation}
so the Hamiltonian becomes
\begin{equation}
    \mathcal{H} = \frac{2\pi}{\beta\hbar} \sum_{\sigma\in\{L,R\}} \left[\frac{p_\sigma^2}{2}+\sum_{n=1}^\infty n\left(N_n^{(\sigma)}+\bar{N}_n^{(\sigma)}\right)-\frac{c}{12}\right]\,, \quad c=1\ \text{for each boson}\,.
\end{equation}
At the folded boundary $s=0$ of $s\in\left[-\frac{L}{2},0\right]$, the real-time matching conditions~\eqref{eq:InterfaceConditions} read
\begin{equation}
    \partial_s\phi_L=C\partial_t\phi_R^{\mathrm{fold}}\,, \quad \partial_s\phi_R^{\mathrm{fold}}=-C\partial_t\phi_L\,,
\end{equation}
or in vector notation,
\begin{equation}
    \partial_s\Phi=CJ\partial_t\Phi\,, \quad J=
    \begin{pmatrix} 0 & 1 \\ -1 & 0
    \end{pmatrix}\,.
\end{equation}
Under the Wick rotation $t=-\mathrm{i}y$ ($\partial_t=\mathrm{i}\partial_y$), this becomes
\begin{equation}
    \partial_s\Phi=\mathrm{i}CJ\partial_y\Phi\,,
\end{equation}
where $\partial_s$ is the outward normal derivative at $s=0$; the same condition follows directly by varying the Euclidean bulk action together with the interface kernel~\eqref{eq:ClosedInterfaceKernel}.

Introducing complex coordinates $z=s+\mathrm{i}y$ and $\bar{z}=s-\mathrm{i}y$ gives
\begin{equation}
    \partial_s\Phi=\left(\partial_z+\partial_{\bar{z}}\right)\Phi\,, \quad \partial_y\Phi=\mathrm{i}\left(\partial_z-\partial_{\bar{z}}\right)\Phi\,,
\end{equation}
so the interface condition takes the form
\begin{equation}
    \left(\partial_z+\partial_{\bar{z}}\right)\Phi=-CJ\left(\partial_z-\partial_{\bar{z}}\right)\Phi\,.
\end{equation}
Its mode expansion implies
\begin{equation}
    a_n+\bar{a}_n^\dagger=-CJ\left(a_n-\bar{a}_n^\dagger\right)\,.
\end{equation}
Solving the linear relation gives
\begin{equation}
    0=a_n-R(C)\bar{a}_n^\dagger\,,
\end{equation}
where $R(C):=\cos\left(2\delta\right)\mathbf{1}+\mathrm{sgn}(C)\sin\left(2\delta\right)J$. Changing the sign of $C$ interchanges the two eigenvalue branches and leaves the partition function even in $C$. The interface state obeys
\begin{equation}
    \left(a_n-R(C)\bar{a}_n^\dagger\right)|\text{Interface}\rangle\rangle=0\,,
\end{equation}
with oscillator part
\begin{equation}
    |\text{Interface}\rangle\rangle_\emptyset = \prod_{n=1}^\infty|\text{Interface}\rangle\rangle_n\,, \quad |\text{Interface}\rangle\rangle_n = \exp\left[\sum_{\sigma,\rho\in\{L,R\}}a_n^{(\sigma)\dagger} R_{\sigma\rho}(C) \bar{a}_n^{(\rho)\dagger}\right]|0\rangle_n\,.
    \label{eq:BoundaryStateOscillatorPart}
\end{equation}
Diagonalizing $R(C)$ gives the oscillator basis
\begin{equation}
    |D,D\rangle\rangle_n = \mathrm{e}^{b_{+,n}^\dagger \bar{b}_{+,n}^\dagger+b_{-,n}^\dagger \bar{b}_{-,n}^\dagger}|0\rangle_n\,, \quad |\text{Interface}\rangle\rangle_n = \mathrm{e}^{\lambda_+b_{+,n}^\dagger\bar{b}_{+,n}^\dagger+\lambda_-b_{-,n}^\dagger\bar{b}_{-,n}^\dagger}|0\rangle_n\,,
\end{equation}
with eigenvalues $\lambda_\pm = \mathrm{e}^{\pm 2\mathrm{i}\delta}$. One level in either branch contributes
\begin{equation}
    Z_{n,\pm} = \langle 0|\mathrm{e}^{b_n\bar{b}_n} \mathrm{e}^{-\frac{L}{2}\frac{2\pi}{\beta\hbar}n\left(N_n+\bar{N}_n\right)} \mathrm{e}^{\lambda_\pm b_n^\dagger\bar{b}_n^\dagger}|0\rangle = \sum_{m=0}^\infty \lambda_\pm^m \mathrm{e}^{-\frac{2\pi nL}{\beta\hbar}m} = \frac{1}{1-\lambda_\pm\mathrm{e}^{-\frac{2\pi nL}{\beta\hbar}}}\,.
\end{equation}
Multiplying the two branches gives
\begin{equation}
    Z_n = Z_{n,+} Z_{n,-} = \frac{1}{1-2\cos\left(2\delta\right)\mathrm{e}^{-2\pi nL/\left(\beta\hbar\right)}+\mathrm{e}^{-4\pi nL/\left(\beta\hbar\right)}}\,.
\end{equation}
The Dirichlet state fixes both positions, whereas the interface state is translationally invariant in both zero modes:
\begin{align}
    |D,D\rangle\rangle_0&=|q_L=0,q_R=0\rangle\,, \\
    |\text{Interface}\rangle\rangle_0&=\mathcal{N}_C\int_{\mathbb{R}^2}\mathrm{d}q_L\mathrm{d}q_R|q_L,q_R\rangle=2\pi\mathcal{N}_C|p_L=0,p_R=0\rangle\,.
\end{align}
The overlap is
\begin{align}
    Z_0 &= {}_0\langle\langle D,D|\mathrm{e}^{-\frac{L}{2}\frac{2\pi}{\beta\hbar}\frac{p_L^2+p_R^2}{2}}|\text{Interface}\rangle\rangle_0 \notag\\
    &= \mathcal{N}_C \int_{\mathbb{R}^2}\mathrm{d}q_L\mathrm{d}q_R \langle 0,0|\mathrm{e}^{-\frac{L}{2}\frac{2\pi}{\beta\hbar}\frac{p_L^2+p_R^2}{2}}|q_L,q_R\rangle \notag\\
    &= \mathcal{N}_C \int_{\mathbb{R}^4}\mathrm{d}q_L\mathrm{d}q_R\mathrm{d}p_L\mathrm{d}p_R \frac{1}{2\pi} \mathrm{e}^{-\frac{L}{2}\frac{2\pi}{\beta\hbar}\frac{p_L^2+p_R^2}{2}} \frac{1}{2\pi} \mathrm{e}^{-\mathrm{i}\left(p_Lq_L+p_Rq_R\right)} = \mathcal{N}_C\,.
\end{align}
Whereas the Gaussian integral of section~\ref{subsec:ClosedChannelPathIntegral} yields $Z_0=1$ and obtains $(2\sin\delta)^{-1}$ from the $\zeta$-regularized product $\prod_{n=1}^\infty(4\sin^2\delta)$ of nonzero-mode prefactors, the coherent-state convention~\eqref{eq:BoundaryStateOscillatorPart} normalizes each oscillator overlap $Z_n$ to start at unity and leaves the zero-mode normalization $\mathcal{N}_C$ free. Matching to the modular transform of the locally subtracted open-channel partition function before division by its $C=0$ value therefore places this finite factor into $Z_0=\mathcal{N}_C=\frac{1}{2\sin\delta}$. Including the Casimir factor $\mathrm{e}^{-\frac{L}{2}\frac{2\pi}{\beta\hbar}\cdot 2\left(-\frac{1}{12}\right)}=\mathrm{e}^{\frac{\pi/6}{\beta\hbar/L}}$ gives
\begin{multline}
    \log Z = \log \left(Z_0 Z_\emptyset \mathrm{e}^{\frac{\pi/6}{\beta\hbar/L}}\right) \\ = \frac{\pi/6}{\beta\hbar/L} - \log\left(2\sin\delta\right) - \sum_{n=1}^\infty \log \left[1-2\cos\left(2\delta\right)\mathrm{e}^{-2\pi nL/\left(\beta\hbar\right)}+\mathrm{e}^{-4\pi nL/\left(\beta\hbar\right)}\right]\,.
\end{multline}

The Gaussian integral and the folded overlap thus reproduce the same cylinder amplitude after local subtraction, realizing open--closed consistency~\cite{Affleck:1991tk,Cardy:1990jg,Cardy:2004hm} for this free-boson interface~\cite{Bachas:2001vj,Becker:2017zai}.

\section{Regional entanglement diagnostics}\label{sec:RegionalEntanglementDiagnostics}

The finite-lattice Hamiltonian of section~\ref{subsec:LatticeContinuumLimit} also defines a Gaussian ground state whose reduced density matrices probe spatial correlations across the interface. Below we set up the shared finite-lattice covariance and two endpoint quadratures (section~\ref{subsec:SpatialLatticeCovariance}), examine the equal-time mutual information between separated windows (section~\ref{sec:SpatialMutualInformation}), and contrast the raw entanglement entropy of an interface-crossing interval with $S_{\mathrm{defect}}(C)$ (section~\ref{sec:InterfaceCrossingEntropy}).

\subsection{Finite-lattice Gaussian setup and endpoint quadratures}
\label{subsec:SpatialLatticeCovariance}

Throughout this section we set $\hbar=1$. In the full-cell Hamiltonian of section~\ref{subsec:LatticeContinuumLimit} ($w_j=a$), passing to unit-kinetic coordinates $q_{\lambda,j}=\sqrt{a}\,\phi_{\lambda,j}$ rescales the localized coupling to $C_{\mathrm{lat}}=C/a$ through the endpoint normalization. More generally, for bulk quadrature weight $w_j$ at site $j$, the unit-kinetic coordinates are
\begin{equation}
    q_{\lambda,j}=\sqrt{w_j}\,\phi_{\lambda,j}\,, \qquad p_{\lambda,j}=\frac{\pi_{\lambda,j}}{\sqrt{w_j}}\,, \qquad \lambda\in\{L,R\}\,.
    \label{eq:SpatialCanonicalVariables}
\end{equation}
For a positive quadratic Hamiltonian, Williamson diagonalization gives the ground-state covariance~\cite{Williamson:1936}. At fixed $N_x$,
\[
    (K,d)\longmapsto \mathcal H \xrightarrow{\mathrm{Williamson}}\Gamma \longmapsto \Gamma_A \longmapsto S(A),
\]
where the endpoint quadrature enters only through the endpoint entries of $K$ and the rescaled coupling $C_{\mathrm{lat}}$ in $d$. Appendix~\ref{app:LatticeMINumerics} details the real-polar construction of $\Gamma$ and the regional symplectic spectrum.

The full covariance has the block form
\begin{equation}
    \Gamma=
    \begin{pmatrix} \langle q_iq_j\rangle & \frac12\langle\{q_i,p_j\}\rangle\\
        \frac12\langle\{p_i,q_j\}\rangle & \langle p_ip_j\rangle
    \end{pmatrix} =
    \begin{pmatrix} X & R\\
        R^T & P
    \end{pmatrix}.
    \label{eq:FullLatticeCovariance}
\end{equation}
The mixed block $R$ carries correlations that a construction based on $\sqrt{XP}$ would omit. For any subset of sites $A$, restricting $\Gamma$ to the corresponding $q_i$ and $p_i$ yields $\Gamma_A$; with canonical symplectic form $\Omega_A$, the positive symplectic eigenvalues $\nu_a\ge1/2$ are the absolute eigenvalues of $\mathrm{i}\Omega_A^{-1}\Gamma_A$, giving the Gaussian von Neumann entropy~\cite{Eisler:2009vye,Weedbrook:2011wxo}
\begin{equation}
    S(A)=\sum_a\Bigl[ \bigl(\nu_a+\tfrac12\bigr)\log\bigl(\nu_a+\tfrac12\bigr) -\bigl(\nu_a-\tfrac12\bigr)\log\bigl(\nu_a-\tfrac12\bigr)\Bigr].
    \label{eq:LatticeSymplecticEntropy}
\end{equation}

\subsubsection{Endpoint quadratures and lattice Hamiltonian}
\label{subsec:SpatialPrescriptions}

\begin{figure}[t]
    \centering
    \includegraphics[width=.86\textwidth]{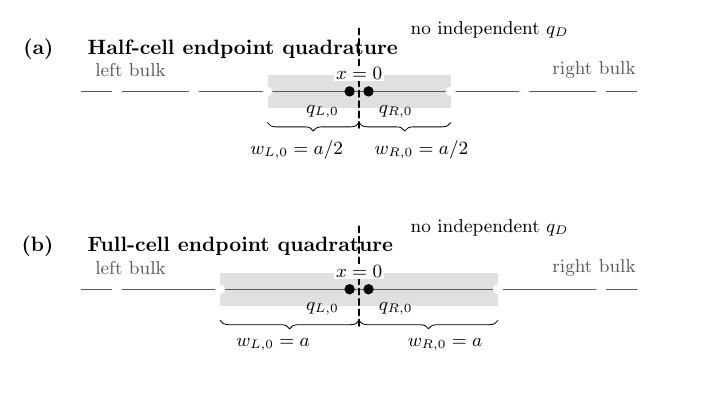}
    \caption{Endpoint quadrature for the same $2N_x$ bulk variables. The shading marks the weight of each one-sided endpoint, $w_0=a/2$ (top) and $w_0=a$ (bottom). The markers for $q_{L,0}$ and $q_{R,0}$ are offset only to distinguish the two limits at the vertical line.}
    \label{fig:EndpointQuadraturePrescriptions}
\end{figure}

We compare two endpoint quadratures that retain the same $N_x$ bulk variables per side ($2N_x$ in total) and differ only in the endpoint weight $w_0$ (figure~\ref{fig:EndpointQuadraturePrescriptions}): $w_0=a/2$ for a lumped half cell (the two one-sided supports together carry measure $a$) and $w_0=a$ for a full cell (each support carries measure $a$).

Label the interface endpoint of a half-chain by $0$ and its nearest interior neighbor by $1$. In unit-kinetic coordinates, their bond energy
\[
    V_{01}=\frac{1}{2a}(\phi_1-\phi_0)^2=\frac12\left[\frac{q_0^2}{a w_0}+\frac{q_1^2}{a w_1}-\frac{2q_0q_1}{a\sqrt{w_0w_1}}\right]
\]
contributes
\begin{align*}
    (K_{00})_{01}=\frac{1}{a w_0}\,,\qquad (K_{11})_{01}=\frac{1}{a w_1}\,,\qquad K_{01}=K_{10}=-\frac{1}{a\sqrt{w_0w_1}}
\end{align*}
to $V=\frac12 q^T Kq$, while bond $(1,2)$ adds a second diagonal term so that $K_{11}=2/a^2$ in both quadratures. Endpoint weights enter the interface interaction only through unit-kinetic rescaling:
\begin{equation}
    C\phi_L(0^-)\dot\phi_R(0^+) \longrightarrow \frac{C}{\sqrt{w_{L,0}w_{R,0}}}\,q_{L,0}\dot q_{R,0} \equiv C_{\mathrm{lat}}\,q_{L,0}\dot q_{R,0},
    \label{eq:InterfaceInteractionDiscreteMap}
\end{equation}
so equal endpoint weights give $C_{\mathrm{lat}}=C/w_0$. Substituting $w_0=w_1=a$ (full cell) and $w_0=a/2,\,w_1=a$ (half cell) yields
\begin{equation}
    \begin{gathered} w_0=a,\qquad C_{\mathrm{lat}}=\frac{C}{a},\\
        K_{\{0,1\}}^{\mathrm{bond}} =\frac{1}{a^2}
        \begin{pmatrix}1&-1\\-1&1
        \end{pmatrix}, \qquad K_{00}=\frac{1}{a^2},\quad K_{01}=-\frac{1}{a^2},\quad K_{11}=\frac{2}{a^2},
    \end{gathered}
    \label{eq:FullCellInterfaceScaling}
\end{equation}
and
\begin{equation}
    \begin{gathered} w_0=\frac{a}{2},\qquad C_{\mathrm{lat}}=\frac{2C}{a},\\
        K_{\{0,1\}}^{\mathrm{bond}} =\frac{1}{a^2}
        \begin{pmatrix}2&-\sqrt2\\-\sqrt2&1
        \end{pmatrix}, \qquad K_{00}=\frac{2}{a^2},\quad K_{01}=-\frac{\sqrt2}{a^2},\quad K_{11}=\frac{2}{a^2},
    \end{gathered}
    \label{eq:HalfCellInterfaceScaling}
\end{equation}
respectively, where the factor $\sqrt2$ reflects canonical rescaling across weights $a/2$ and $a$ and the single endpoint bond explains $K_{00}=1/a^2$ in the full-cell case (the assembled matrix entries in the ordered site basis are listed in appendix~\ref{app:LatticeMICovariance}).

Let $K=K_L\oplus K_R$ and let $d$ have a single nonzero entry $-C_{\mathrm{lat}}$ in row $q_{L,0}$ and column $p_{R,0}$. In the ordering $z=(q_L,q_R,p_L,p_R)$,
\begin{equation}
    H=\frac12 z^T\mathcal H z, \qquad \mathcal H=
    \begin{pmatrix}K+dd^T&d\\d^T&\mathbf1
    \end{pmatrix},
    \label{eq:SpatialLatticeHamiltonianMatrix}
\end{equation}
which reproduces $\frac12(p_{R,0}-C_{\mathrm{lat}}q_{L,0})^2$ plus the bulk springs and satisfies $\mathcal H>0$ for finite $N_x$ and real $C$ because $K>0$. Williamson diagonalization $S^T\mathcal H S=\operatorname{diag}(\omega_1,\ldots,\omega_{2N_x},\allowbreak\omega_1,\ldots,\omega_{2N_x})$ for symplectic $S$ gives $\Gamma=\frac12 SS^T$. Both quadratures recover the shifted infrared towers of section~\ref{subsec:ContinuumSpectrum}, while their endpoint spring matrices and rescaled couplings define distinct finite-spacing Hamiltonians acting on the kinematic Hilbert space
\begin{equation}
    \mathcal H_{\mathrm{kin}}^{(N_x)} =\mathcal H_L^{(N_x)}\otimes\mathcal H_R^{(N_x)}, \qquad \text{with no factor }\mathcal H_D.
    \label{eq:NoDefectHilbertFactor}
\end{equation}
The tensor product specifies the canonical coordinates on the two sides, while the derivative interaction couples the two factors in the Gaussian ground state.

\subsection{Finite-lattice mutual information}
\label{sec:SpatialMutualInformation}

For two disjoint windows on opposite sides of the interface, the finite-$N_x$ mutual information is
\begin{equation}
    I_{N_x}(A_L:A_R)=S_{N_x}(A_L)+S_{N_x}(A_R)-S_{N_x}(A_L\cup A_R).
    \label{eq:LatticeMutualInformation}
\end{equation}
We use $I_{N_x}$ to identify which covariance block carries cross-interface correlations and to test sensitivity to the two endpoint quadratures. We restrict $\Gamma$ to two window pairs,
\begin{align}
    A_L^{\mathrm{away}}&=[-0.5,-0.2], & A_R^{\mathrm{away}}&=[0.2,0.5],
    \label{eq:AwayWindows}\\
    A_L^{\mathrm{closer}}&=[-0.5,-0.05], & A_R^{\mathrm{closer}}&=[0.05,0.5].
    \label{eq:CloserWindows}
\end{align}
Both pairs exclude the endpoint variables. Fixing these regional algebras before extrapolating in $N_x$ keeps the site selection independent of the endpoint quadrature.

\subsubsection{Finite-size and coupling dependence}
\label{subsec:SpatialFiniteSize}

\begin{figure}[t]
    \centering
    \includegraphics[width=.96\textwidth]{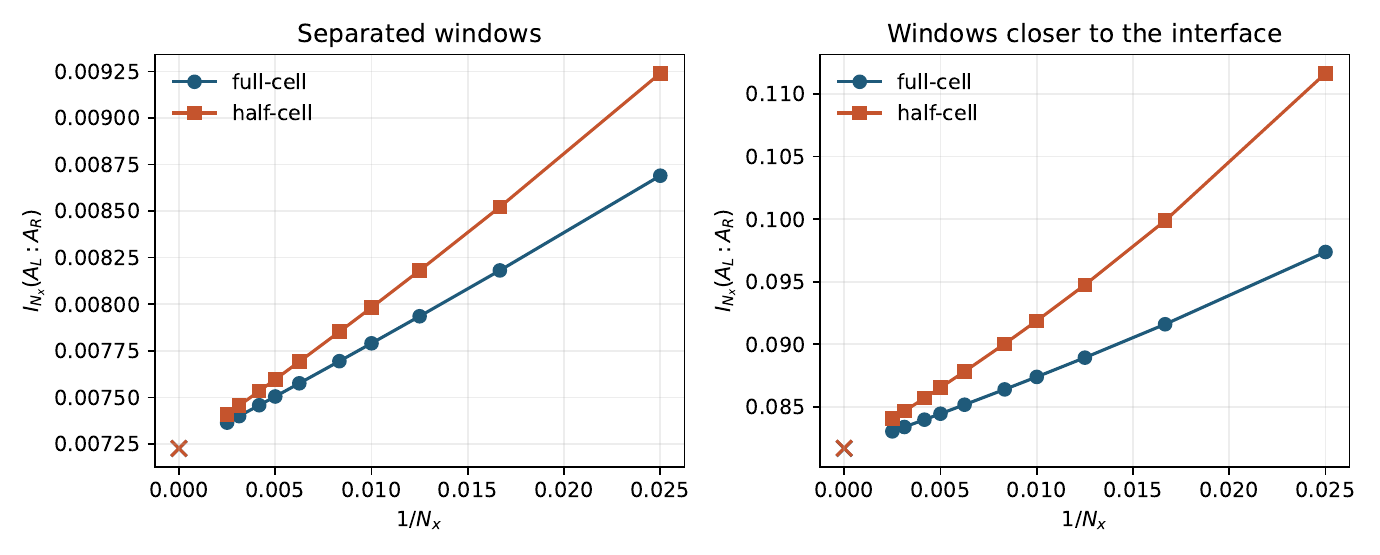}
    \caption{Finite-size behavior of the finite-lattice mutual information at $C=1$, plotted against $1/N_x$. Left: separated windows $A_L=[-0.5,-0.2]$ and $A_R=[0.2,0.5]$; right: closer non-touching windows $A_L=[-0.5,-0.05]$ and $A_R=[0.05,0.5]$. Blue circles denote full-cell weights, orange squares half-cell weights, and crosses at $1/N_x=0$ the quadratic-fit intercepts (finite-lattice extrapolations).}
    \label{fig:LatticeFiniteSize}
\end{figure}

We evaluate $I_{N_x}$ over ten lattice sizes $N_x\in[40,400]$ at $C=0.25,1,5$ and fit the eight-point tail $N_x\ge80$ to linear ($b_0+b_1/N_x$), quadratic ($b_0+b_1/N_x+b_2/N_x^2$), and logarithmically corrected inverse-size models (grids, fit forms, and numerical cross-checks are collected in appendices~\ref{app:LatticeMIProductionGrid}--\ref{app:LatticeMINumericalGates}). Table~\ref{tab:LatticeLargeNFits} reports the quadratic intercept $b_0^{\mathrm{quad}}$, its root-mean-square residual, and the spread across the three models, which measures intercept sensitivity to the fit model at fixed window.
\begin{table}[t]
    \centering
    \small
    \begin{tabular}{c c c c c}
        \toprule
        $C$ & prescription & $b_0^{\mathrm{quad}}$ & quadratic RMSE & fit-model spread\\
        \midrule
        0.25 & full-cell & 0.001117 & $2.96\times10^{-9}$ & $7.00\times10^{-7}$\\
        1 & full-cell & 0.007226 & $2.50\times10^{-8}$ & $1.03\times10^{-5}$\\
        5 & full-cell & 0.003226 & $3.14\times10^{-9}$ & $1.20\times10^{-5}$\\
        \addlinespace[2pt]
        0.25 & half-cell & 0.001117 & $5.94\times10^{-9}$ & $3.85\times10^{-6}$\\
        1 & half-cell & 0.007226 & $4.25\times10^{-8}$ & $2.44\times10^{-5}$\\
        5 & half-cell & 0.003226 & $2.16\times10^{-9}$ & $1.27\times10^{-5}$\\
        \bottomrule
    \end{tabular}
    \caption{Large-$N_x$ finite-lattice fits for the away windows $A_L=[-0.5,-0.2]$ and $A_R=[0.2,0.5]$ (not continuum limits). The quoted central value is the coefficient $b_0$ of the quadratic tail fit over $N_x\ge80$, followed by its root-mean-square residual and the spread among the linear, quadratic, and logarithmically corrected inverse-size fits.}
    \label{tab:LatticeLargeNFits}
\end{table}
Figure~\ref{fig:LatticeFiniteSize} shows that moving the windows inward raises the signal by roughly one order of magnitude and that both endpoint families approach nearby intercepts. The agreement of the extrapolated values tests how sensitively the mutual information depends on the endpoint normalization.

\begin{figure}[!t]
    \centering
    \includegraphics[width=.54\textwidth]{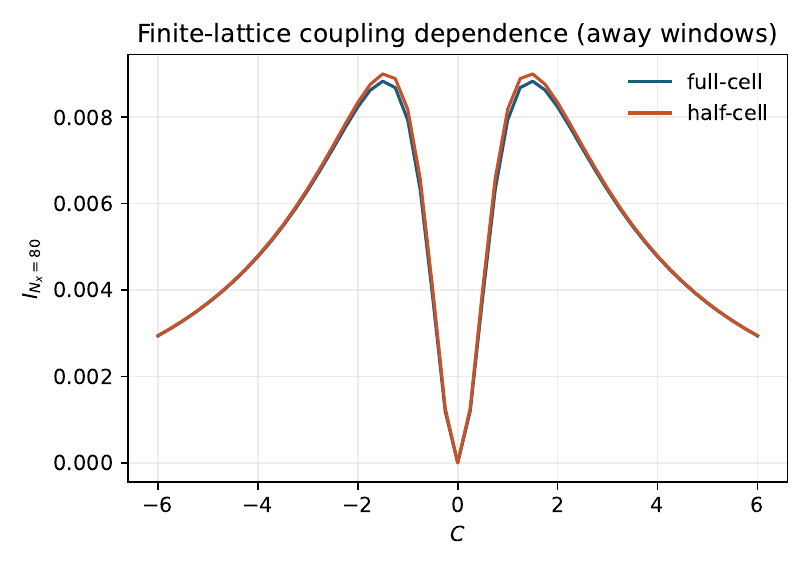}
    \caption{Coupling dependence of the finite-lattice mutual information at $N_x=80$ for the away windows $A_L=[-0.5,-0.2]$ and $A_R=[0.2,0.5]$. The blue and orange curves denote the full-cell and half-cell prescriptions, respectively, and connect 49 sampled values on $-6\le C\le6$. The signal is even in $C$, vanishes at $C=0$, reaches a finite-geometry maximum near $|C|\simeq1.5$, and is suppressed at larger $|C|$.}
    \label{fig:LatticeCouplingDependence}
\end{figure}

In the coupling scan at $N_x=80$ on the away windows (figure~\ref{fig:LatticeCouplingDependence}), canonical parity $(q_L,p_L)\mapsto(-q_L,-p_L)$ maps $\mathcal H(C)$ to $\mathcal H(-C)$ and factorizes across the left/right bipartition, giving $I_{N_x}(C)=I_{N_x}(-C)$ exactly. On the sampled grid the nonnegative branch rises from zero at $C=0$, peaks near $|C|\simeq1.5$, and decreases at larger coupling. The large-$|C|$ suppression characterizes this finite window geometry.

\subsubsection{Mixed canonical origin of the lattice signal}
\label{subsec:SpatialMixedBlockOrigin}

The cross-interface covariance is sparse across every tested coupling and cutoff: $X_{LR}$ and $P_{LR}$ remain at the level of numerical noise while $R_{LR}$ is resolved. At $C=1$ and $N_x=80$ (full-cell), $\lVert R_{LR}\rVert_F=0.03987$ for the away windows and $0.12563$ for the closer windows, whereas $\lVert X_{LR}\rVert_F$ and $\lVert P_{LR}\rVert_F$ lie between $10^{-15}$ and $10^{-13}$.

Setting only $R_{LR}$ and $R_{RL}$ to zero in the restricted union covariance makes it block diagonal to roundoff and reduces $|I_{N_x}|$ below $6\times10^{-13}$ throughout the away-window scan (figure~\ref{fig:LatticeAblation}); in the arbitrary-precision check of appendix~\ref{app:LatticeMINumericalGates}, $\lVert X_{LR}\rVert_F$, $\lVert P_{LR}\rVert_F$, and the ablated $|I_{N_x}|$ all vanish below $10^{-44}$, confirming that the double-precision residuals are pure floating-point roundoff. Because the modified covariance still satisfies the uncertainty bound in every run, it defines a physical Gaussian state whose symplectic eigenvalues give the entropy used in this sensitivity test at fixed Hamiltonian.

\begin{figure}[t]
    \centering
    \includegraphics[width=.54\textwidth]{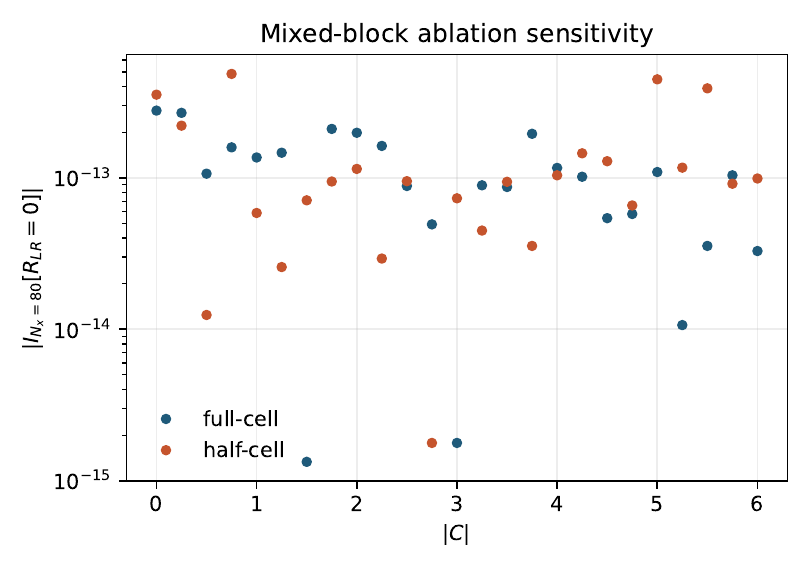}
    \caption{Absolute mutual information at $N_x=80$ for the away windows, on a logarithmic scale. We apply the ablation to the covariance restricted to the union of the two windows. After setting only $R_{LR}$ and $R_{RL}$ to zero, the residuals range from $1.3\times10^{-15}$ to $4.9\times10^{-13}$ for the two quadratures. The unconnected markers show numerical noise. The original signal in figure~\ref{fig:LatticeCouplingDependence} is of order $10^{-3}$--$10^{-2}$.}
    \label{fig:LatticeAblation}
\end{figure}

To evaluate the continuum mixed kernel, let $\ell=L/2$, take $x<0<y$, and define
\begin{equation}
    \xi=x+\ell,\qquad \eta=\ell-y, \qquad a=\frac{\xi}{\ell},\qquad b=\frac{\eta}{\ell}.
    \label{eq:CrossCanonicalCoordinates}
\end{equation}
For nonzero $C$, set $\sigma_C=\operatorname{sgn}C$ and $\tan\delta=1/|C|$. Substitution of the normalized shifted modes from appendix~\ref{app:SymplecticStructure} into the damped equal-time Wightman correlator gives
\begin{equation}
    G^+_{LR,\rho}(0,x;0,y) =-\frac{\mathrm{i}\sigma_C}{L}\sum_{n,s} \frac{s\rho(k_{n,s})}{k_{n,s}} \sin(k_{n,s}\xi)\sin(k_{n,s}\eta).
    \label{eq:CrossCanonicalWightman}
\end{equation}
In the strict interior the canonical momentum equals $\dot\phi$. Defining the unequal-time Wightman function $G^+_{LR}(t,x;t',y)=\langle\phi_L(t,x)\phi_R(t',y)\rangle$, the symmetrized equal-time blocks are
\[
    X_{LR}=\operatorname{Re}G^+_{LR},\qquad R_{LR}=\operatorname{Re}\partial_{t'}G^+_{LR},\qquad P_{LR}=\operatorname{Re}\partial_t\partial_{t'}G^+_{LR}\qquad (t=t'=0).
\]
Because each summand in eq.~\eqref{eq:CrossCanonicalWightman} is purely imaginary, zero or two time derivatives leave no real part while one derivative supplies a factor of $\mathrm{i}$:
\begin{equation}
    X_{LR,\rho}(x,y)=0,\qquad P_{LR,\rho}(x,y)=0,
    \label{eq:CrossCanonicalXPZero}
\end{equation}
and
\begin{equation}
    R_{LR,\rho}(x,y)=\frac{\sigma_C}{L} \sum_{n,s}s\rho(k_{n,s}) \sin(k_{n,s}\xi)\sin(k_{n,s}\eta).
    \label{eq:CrossCanonicalRModeSum}
\end{equation}
The regulated mode sum thus reproduces the lattice hierarchy directly.

For points strictly separated from the interface, removing the damping by radial summation defines
\begin{align}
    \mathcal S_{\delta,r}(z) &:=\operatorname{Re} \frac{\mathrm{e}^{\mathrm{i}\delta z}-\mathrm{e}^{\mathrm{i}(\pi-\delta)z}} {1-r\mathrm{e}^{\mathrm{i}\pi z}}, \nonumber\\
    \mathcal S_\delta(z) &:=\lim_{r\to1^-}\mathcal S_{\delta,r}(z) =\frac{\sin[(\pi/2-\delta)z]}{\sin(\pi z/2)}, \qquad z\notin2\mathbb Z.
    \label{eq:CrossCanonicalShiftedSum}
\end{align}
Applying $\sin A\sin B=[\cos(A-B)-\cos(A+B)]/2$ to eq.~\eqref{eq:CrossCanonicalRModeSum} yields
\begin{equation}
    R_{LR}(x,y)=\frac{\sigma_C}{2L} \left[\mathcal S_\delta(a-b)-\mathcal S_\delta(a+b)\right].
    \label{eq:CrossCanonicalRClosed}
\end{equation}
At interior mirror points $x=-y$ ($a-b=0$, $0<a+b<2$), continuous extension from $z=a-b\ne0$ gives
\begin{equation}
    \mathcal S_\delta^{\mathrm{ps}}(0) :=\lim_{z\to0}\lim_{r\to1^-}\mathcal S_{\delta,r}(z) =1-\frac{2\delta}{\pi}.
    \label{eq:CrossCanonicalPointSplit}
\end{equation}
By contrast, the equal-index radial weighting $r^n$ in~\eqref{eq:CrossCanonicalShiftedSum} cancels paired terms at $z=0$ for every $r<1$, giving $\lim_{r\to1^-}\lim_{z\to0}\mathcal S_{\delta,r}(z)=0$; the two limits fail to commute. Weighting instead by Euclidean time separation $\mathrm{e}^{-\epsilon k}$ retains the frequency splitting and yields $\lim_{\epsilon\to0^+}(\mathrm{e}^{-\epsilon\delta/\ell}-\mathrm{e}^{-\epsilon(\pi-\delta)/\ell})/(1-\mathrm{e}^{-\epsilon\pi/\ell})=1-2\delta/\pi$, reproducing the spatial point-split value~\eqref{eq:CrossCanonicalPointSplit}. This single-point prescription difference does not establish a distributional contact term. A second nonuniform regime occurs as both points approach the interface ($a+b\to2$), and $R_{LR}$ vanishes continuously as $C\to0$.

\subsubsection{Mutual information and defect entropy}
\label{subsec:SpatialDefectDistinction}

Whereas $S_{\mathrm{defect}}(C)$ grows monotonically with $|C|$, $I_{N_x}$ peaks at intermediate coupling and depends on the windows and endpoint weights, with eq.~\eqref{eq:CrossCanonicalRClosed} identifying the mixed kernel responsible for the cross-interface correlations. We therefore interpret $I_{N_x}$ as a finite-lattice diagnostic: defining a continuum regional entropy would require a regional algebra, same-side covariance operators and their domains, a prescription for windows touching the interface, and a lattice-to-continuum matching condition yielding the same limiting mutual information across regulators.

\subsection{Entanglement entropy of an interface-crossing interval}
\label{sec:InterfaceCrossingEntropy}

In the mutual information, the entangling-cut divergences of the separated windows cancel against those of their union. For a connected interval $A_f$ containing the interface, the raw entanglement entropy $S_{A_f}^{(N_x,p)}(C)$ retains its logarithmic entangling-cut divergence. For the comparison in section~\ref{subsec:CrossingEntropyVersusSpectral}, we define
\begin{equation}
    \Delta S_{A_f}^{(N_x,p)}(C):=S_{A_f}^{(N_x,p)}(C)-S_{A_f}^{(N_x,p)}(0)\,,
    \label{eq:CrossingSubtractedEntropyDefinition}
\end{equation}
relative to the decoupled reference $C=0$ in the same lattice family. Below we compute $S_{A_f}^{(N_x,p)}(C)$ from the Gaussian ground state and contrast its coupling dependence with the defect entropy
\begin{equation}
    S_{\mathrm{defect}}(C)=\frac12\log(1+C^2).
    \label{eq:CrossingSpectralReference}
\end{equation}

\subsubsection{Interval definition and log-leading UV scaling}
\label{subsec:CrossingIntervalDefinition}

For $0<f<1$, let $m=\operatorname{round}(fN_x)$ and take $A_f$ to contain the $m$ bulk variables nearest the interface on each side (including the two one-sided endpoints), so that in the large-resolution geometry
\begin{equation}
    A_f\longrightarrow \left[-\frac{fL}{2},\frac{fL}{2}\right].
    \label{eq:CrossingIntervalGeometry}
\end{equation}
Both quadratures use the same $m$ and coordinate interval while assigning different weights to the two endpoints at finite spacing. With coordinate-index set $\mathcal I_f$ and $N_q=2N_x$, restricting $\Gamma$ to
\begin{equation}
    \Gamma_{A_f} =\Gamma\bigl[\mathcal I_f\cup(N_q+\mathcal I_f), \mathcal I_f\cup(N_q+\mathcal I_f)\bigr]
    \label{eq:CrossingIntervalCovariance}
\end{equation}
and applying eq.~\eqref{eq:LatticeSymplecticEntropy} gives the raw entropy at fixed $(N_x,p,f)$,
\begin{equation}
    S_{A_f}^{(N_x,p)}(C) =-\operatorname{Tr}\!\left(\rho_{A_f}^{(N_x,p)}(C) \log\rho_{A_f}^{(N_x,p)}(C)\right), \qquad p\in\{\text{full-cell},\text{half-cell}\}.
    \label{eq:CrossingRawEntropyDefinition}
\end{equation}
We scan eight resolutions $N_x\in[40,240]$, five interval fractions $f\in[0.1,0.5]$, and four couplings $C\in\{0,0.25,1,5\}$, supplemented by an 18-point coupling scan on $|C|\in[0,10]$ at $N_x=80$ (full parameter grids and cross-checks are recorded in appendices~\ref{app:LatticeMIProductionGrid}--\ref{app:LatticeMINumericalGates}).

In two-dimensional local QFT, an interval with two entangling points exhibits logarithmic UV scaling~\cite{Calabrese:2004eu,Casini:2009sr}. At fixed $(C,p,f)$, we fit the resolution sequence on two windows ($N_x\ge80$ and $N_x\ge120$) to three log-leading families:
\begin{align}
    S_{A_f}^{(N_x,p)}(C) &=a\log N_x+b+\frac{d}{N_x}, \label{eq:CrossingRawUVFitLinear}\\
    S_{A_f}^{(N_x,p)}(C) &=a\log N_x+b+\frac{d}{N_x^2}, \label{eq:CrossingRawUVFitQuadratic}\\
    S_{A_f}^{(N_x,p)}(C) &=a\log N_x+b+d\frac{\log N_x}{N_x}.
    \label{eq:CrossingRawUVFitLogCorrected}
\end{align}
Comparing all three families and both windows tests sensitivity to the fitting ansatz and lattice-spacing range. The slope $a$ measures the leading logarithm, whereas the intercept $b=b(C,p,f;\text{fit family},\text{window})$ depends on the geometry, quadrature, and fit prescription.

Across the full parameter grid (both quadratures, four couplings, five fractions, two windows, and three families), all $240$ fits have full rank three and give
\begin{equation}
    0.331258\leq a\leq0.336575, \qquad \max\left|a-\frac13\right|=0.003242,
    \label{eq:CrossingRawLogCoefficientRange}
\end{equation}
consistent with the expected two-cut logarithmic coefficient $c/3=1/3$. Table~\ref{tab:CrossingRawUVFitCoefficients} shows representative values for $N_x\geq80$, $f=0.3$, and eq.~\eqref{eq:CrossingRawUVFitLinear}.
\begin{table}[t]
    \centering
    \small
    \begin{tabular}{c c c c c c c}
        \toprule
        $|C|$ & $a$ (full) & $a$ (half) & $b$ (full) & $b$ (half) & $b(C)-b(0)$ (full) & $b(C)-b(0)$ (half)\\
        \midrule
        $0$ & $0.333288$ & $0.333286$ & $0.174631$ & $0.174645$ & $0$ & $0$\\
        $0.25$ & $0.333291$ & $0.333290$ & $0.165557$ & $0.165565$ & $-0.009074$ & $-0.009081$\\
        $1$ & $0.333324$ & $0.333322$ & $0.078170$ & $0.078182$ & $-0.096461$ & $-0.096463$\\
        $5$ & $0.333342$ & $0.333339$ & $-0.150373$ & $-0.150356$ & $-0.325004$ & $-0.325002$\\
        \bottomrule
    \end{tabular}
    \caption{Representative log-leading slope $a$, finite-lattice fit intercept $b$, and subtracted intercept shift $b(C)-b(0)$ from eq.~\eqref{eq:CrossingRawUVFitLinear} on $N_x\ge80$ at $f=0.3$.}
    \label{tab:CrossingRawUVFitCoefficients}
\end{table}
The fitted slope $a\approx 1/3$ is insensitive to $C$ within $\mathcal{O}(10^{-4})$ across the couplings in table~\ref{tab:CrossingRawUVFitCoefficients} (and remains within $0.0033$ of $1/3$ across all $240$ fits), while the finite-lattice intercept $b$ decreases with $|C|$.

\subsubsection{Sampled coupling dependence}
\label{subsec:CrossingEntropyMonotonicity}

Canonical parity $(q_{L,j},p_{L,j})\mapsto(-q_{L,j},-p_{L,j})$ maps $C\to-C$ and factorizes across the $A_f:A_f^c$ bipartition, preserving the reduced-state spectrum:
\begin{equation}
    S_{A_f}^{(N_x,p)}(-C)=S_{A_f}^{(N_x,p)}(C).
    \label{eq:CrossingEntropyEvenInC}
\end{equation}
Numerical checks at $|C|=0.25,1,5$ satisfy this identity within tolerance, so we examine the coupling dependence as a function of $|C|$.

\begin{figure}[t]
    \centering
    \includegraphics[width=0.98\textwidth]{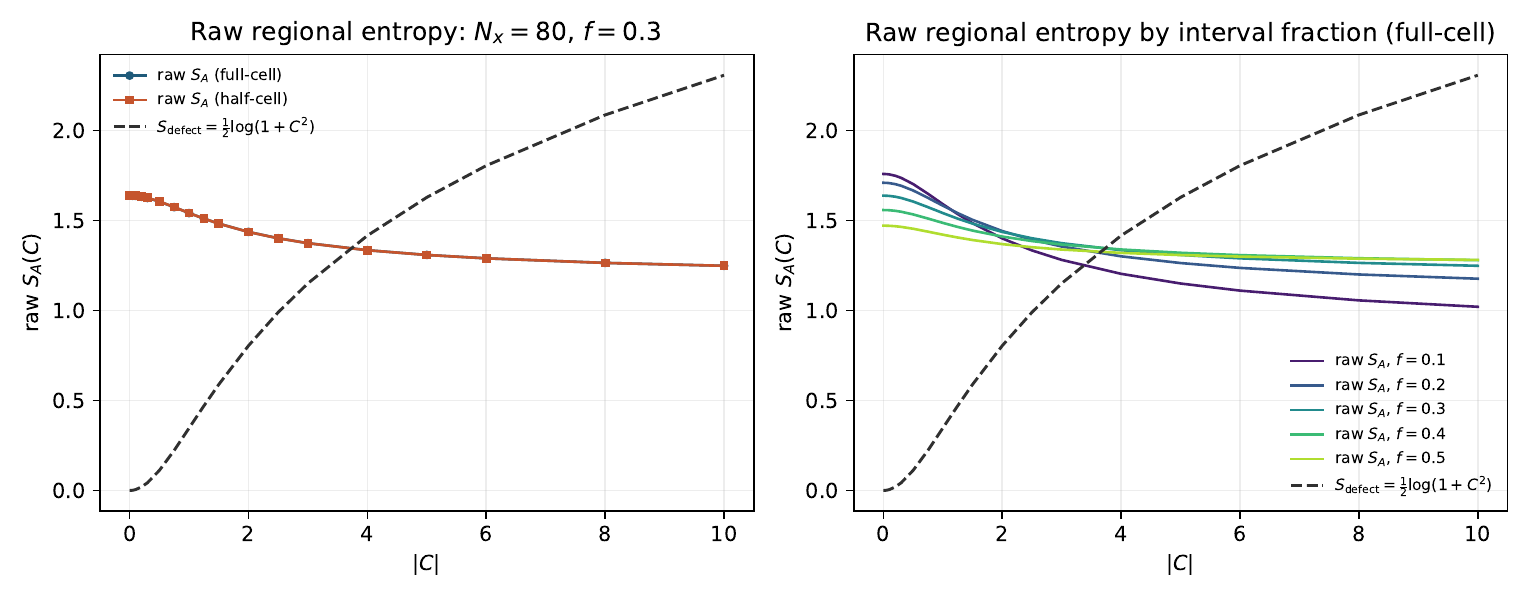}
    \caption{Raw entanglement entropy of an interface-crossing interval $S_{A_f}^{(N_x,p)}(C)$ against sampled $|C|$ at $N_x=80$. The left panel compares both quadratures at $f=0.3$, and the right panel shows all five interval fractions for full-cell weights. The dashed curve shows the monotonically increasing defect entropy $S_{\mathrm{defect}}(C)$ for contrast.}
    \label{fig:CrossingRawEntropyCouplingDependence}
\end{figure}

At fixed $N_x=80$ and $f=0.3$, the raw entanglement entropy decreases at every step of the dense grid in eq.~\eqref{eq:CrossingEntropyDenseGrid} for both quadratures (table~\ref{tab:CrossingRawEntropySpectralComparison} and figure~\ref{fig:CrossingRawEntropyCouplingDependence}). It decreases from $1.638481$ to $1.248679$ (full-cell) and from $1.639773$ to $1.248637$ (half-cell) as $|C|$ runs from $0$ to $10$. On the coarser grid $C\in\{0,0.25,1,5\}$, the same strict decrease holds for every tested combination of quadrature, resolution, and interval fraction.
\begin{table}[t]
    \centering
    \small
    \begin{tabular}{c c c c c c}
        \toprule
        $|C|$ & $S_{A_f}$ (full) & $S_{A_f}$ (half) & $\Delta S_{A_f}$ (full) & $\Delta S_{A_f}$ (half) & $S_{\mathrm{defect}}$\\
        \midrule
        $0$ & $1.638481$ & $1.639773$ & $0$ & $0$ & $0$\\
        $0.25$ & $1.629455$ & $1.630568$ & $-0.009026$ & $-0.009205$ & $0.030312$\\
        $1$ & $1.541824$ & $1.541863$ & $-0.096657$ & $-0.097910$ & $0.346574$\\
        $5$ & $1.308972$ & $1.308848$ & $-0.329509$ & $-0.330925$ & $1.629048$\\
        $10$ & $1.248679$ & $1.248637$ & $-0.389803$ & $-0.391136$ & $2.307560$\\
        \bottomrule
    \end{tabular}
    \caption{Finite-lattice raw entanglement entropy of an interface-crossing interval $S_{A_f}^{(N_x,p)}(C)$ and reference-subtracted difference $\Delta S_{A_f}^{(N_x,p)}(C)=S_{A_f}^{(N_x,p)}(C)-S_{A_f}^{(N_x,p)}(0)$ at $N_x=80$ and $f=0.3$, contrasted with the defect entropy $S_{\mathrm{defect}}(C)$.}
    \label{tab:CrossingRawEntropySpectralComparison}
\end{table}

\subsubsection{Reference-subtracted crossing-interval entropy versus defect entropy}
\label{subsec:CrossingEntropyVersusSpectral}

The raw interval entropy $S_{A_f}^{(N_x,p)}(C)$ grows as $\frac{1}{3}\log N_x$. Its fitted leading slope $a\approx1/3$ is insensitive to $C$ within $\mathcal{O}(10^{-4})$, while $S_{\mathrm{defect}}(C)$ is ultraviolet finite. We compare the reference-subtracted entropy~\eqref{eq:CrossingSubtractedEntropyDefinition} and the fitted intercept shift $b(C)-b(0)$ with the defect entropy~\eqref{eq:CrossingSpectralReference}. Comparing tables~\ref{tab:CrossingRawUVFitCoefficients} and~\ref{tab:CrossingRawEntropySpectralComparison} shows that the leading $\frac{1}{3}\log N_x$ divergence cancels numerically across the tested resolutions $N_x\in[40,240]$: $\Delta S_{A_f}^{(N_x,p)}(C)$ at $N_x=80$ already lies close to $b(C)-b(0)$ and is nearly insensitive to the choice of endpoint quadrature.

A transparent physical mechanism for the opposite signs and trends of $\Delta S_{A_f}^{(N_x,p)}(C)$ and $S_{\mathrm{defect}}(C)$ is visible in the lattice Hamiltonian of section~\ref{subsec:LatticeContinuumLimit}. The interface interaction enters through the coupling term
\begin{equation}
    H_{\mathrm{int}}=\frac{1}{2a}\left(\pi_{R,0}-C\phi_{L,0}\right)^2\,,
    \label{eq:CrossingEndpointSuppressionTerm}
\end{equation}
which in the unit-kinetic canonical variables $(q,p)$ of section~\ref{subsec:SpatialLatticeCovariance} expands as
\begin{equation}
    \frac{1}{2}\left(p_{R,0}-C_{\mathrm{lat}}q_{L,0}\right)^2 = \frac{1}{2}p_{R,0}^2 - C_{\mathrm{lat}}q_{L,0}p_{R,0} + \frac{1}{2}C_{\mathrm{lat}}^2 q_{L,0}^2\,.
    \label{eq:CrossingEndpointCanonicalExpansion}
\end{equation}
Because this adds both a positive endpoint stiffness $\frac{1}{2}C_{\mathrm{lat}}^2 q_{L,0}^2$ and the indefinite cross term $-C_{\mathrm{lat}}q_{L,0}p_{R,0}$, the difference $\mathcal{H}(C)-\mathcal{H}(0)$ is not sign-definite and eq.~\eqref{eq:CrossingEndpointCanonicalExpansion} does not by itself prove global monotonicity for all real $C$. Physically, however, increasing $|C|$ stiffens the endpoint fluctuations and, once $|C|>1+1/(2N_x)$ (section~\ref{subsec:LatticeContinuumLimit}), drives one eigenmode above the bulk band into a high-frequency mode exponentially localized near the interface strictly inside $A_f$, suppressing its entanglement across the exterior cuts $x=\pm fL/2$. For all sampled nonzero couplings, interval fractions, and lattice resolutions, both $\Delta S_{A_f}^{(N_x,p)}(C)$ and the fitted intercept shift $b(C)-b(0)$ are negative and decrease monotonically with $|C|$.

The defect entropy $S_{\mathrm{defect}}(C)=\frac{1}{2}\log(1+C^2)$ is strictly positive for $C\ne0$ and increases monotonically with $|C|$: as shown in section~\ref{sec:OpenChannelPartitionFunction}, increasing $|C|$ shifts the eigenphase $\delta=\operatorname{arccot}|C|$ toward zero, lowering the lowest positive-frequency tower and enhancing the high-temperature density of states relative to the decoupled Dirichlet--Neumann spectrum. Across the sampled grid, $\Delta S_{A_f}^{(N_x,p)}(C)$ and $S_{\mathrm{defect}}(C)$ therefore respond to the same derivative coupling with opposite signs and opposite monotonicity, ruling out an additive decomposition $S_{A_f}^{(N_x,p)}(C)=U_A(N_x,p,f)+S_{\mathrm{defect}}(C)$ with a $C$-independent ultraviolet term $U_A$. Although the interface lies strictly inside $A_f$ away from the entangling points $x=\pm fL/2$, it modifies the replica gluing and channel normalization; determining the continuum limit of $\Delta S_{A_f}(C)$ or whether a separately normalized $\log g$ contribution emerges requires an explicit continuum replica partition-function calculation~\cite{Kruthoff:2021vgv,Wang:2026xqp}.

\section{Discussion and conclusions}\label{sec:Discussion}

\subsection{Summary}

On a finite Dirichlet interval, the derivative coupling shifts the standing-wave spectrum without introducing an independent defect Hilbert-space factor. Subtracting the analytically determined bulk and endpoint cutoff terms from either the lattice Hamiltonian trace or the Euclidean time-sliced determinant recovers the renormalized open-channel partition function and yields the defect entropy $S_{\mathrm{defect}}(C)=\frac12\log(1+C^2)$ relative to the decoupled $C=0$ interface. Reversing the spatial and temporal continuum limits produces the modular transform of the same finite part, which is reproduced directly by the closed-channel Gaussian integral and fixes the zero-mode normalization of the folded boundary state.

Finite-lattice ground-state entanglement diagnostics respond to the same coupling through distinct mechanisms. Across the interface, the interior position--position and momentum--momentum kernels vanish identically while the mixed position--momentum kernel admits a closed form; removing the mixed cross blocks reduces the lattice mutual information to numerical noise. For a connected interval straddling the interface, the raw entanglement entropy exhibits a logarithmic ultraviolet divergence with fitted coefficient $0.331258\le a\le 0.336575$ and, across all sampled couplings, interval fractions, and lattice resolutions, is even in $C$ and decreases monotonically with $|C|$, in direct contrast to the monotonically increasing defect entropy $S_{\mathrm{defect}}(C)$.

\subsection{Interface interaction versus an independent defect system}
\label{subsec:InterfaceVersusDefectSystem}

The regulated model consists of two bulk sectors coupled by a localized interface functional,
\begin{equation}
    S=S_{\mathrm{bulk},L}[\phi_L]+S_{\mathrm{bulk},R}[\phi_R] +S_{\mathrm{int}}[\phi_L(0^-),\phi_R(0^+)].
    \label{eq:InterfaceInteractionModelClass}
\end{equation}
An autonomous localized coordinate would instead define a different model,
\begin{equation}
    S'=S_{\mathrm{bulk},L}+S_{\mathrm{bulk},R}+S_D[q_D] +S_{\mathrm{coupling}}[\phi_L(0^-),q_D,\phi_R(0^+)].
    \label{eq:IndependentDefectModelClass}
\end{equation}
At fixed cutoff the interface acts on $\mathcal H_L^{(N_x)}\otimes\mathcal H_R^{(N_x)}$. All endpoint coordinates belong to these bulk factors, so there is no independent defect subsystem to trace over.

A localized coordinate $q_D$ would instead carry its own algebra. Recovering the present interaction from such an impurity model would require a controlled reduction, for example by integrating out $q_D$.

\subsection{Scattering perspective}\label{subsec:ScatteringPerspectiveExplanation}

The scattering eigenphase fixes the defect entropy, whereas the transmission probability loses the phase information that distinguishes two fully reflecting interfaces. For the derivative coupling, the scattering matrix is independent of frequency~\cite{Bachas:2001vj,Quella:2006de} and yields reflection amplitude and transmission probability
\[
    r(C)=\frac{1-C^2}{1+C^2}\,, \qquad \mathcal{T}(C)=\frac{4C^2}{(1+C^2)^2}\,,
\]
with eigenvalues $\mathrm{e}^{\pm\mathrm{i}\theta}$ fixed by $C=-\tan(\theta/2)$ (derived in appendix~\ref{app:ScatteringControl}). On the finite Dirichlet interval, outer reflection returns each eigenchannel with factor $-\mathrm{e}^{\mathrm{i}kL}$, giving the standing-wave condition
\[
    -\mathrm{e}^{\mathrm{i}kL}\mathrm{e}^{\pm\mathrm{i}\theta}=1 \quad\Longrightarrow\quad kL=2n\pi+2\delta \ \ \text{or}\ \ kL=2n\pi+2\pi-2\delta\,,
\]
where $|\theta|=\pi-2\delta$ and $\tan\delta=1/|C|$. Both the decoupled interface $C=0$ and the strong-coupling limit $|C|\to\infty$ have vanishing transmission ($\mathcal{T}\to0$), yet their reflection amplitudes have opposite signs ($r=+1$ versus $r\to-1$). This relative phase shifts the two frequency towers and accounts for the growth $S_{\mathrm{defect}}\sim\log|C|$ at strong coupling, whereas perfect transmission ($\mathcal{T}=1$) occurs at $|C|=1$ with $S_{\mathrm{defect}}=\frac12\log2$.

An algebraic constraint $\phi_L(t,0^-)=c\phi_R(t,0^+)$ imposed with a Lagrange multiplier gives an isospectral control with coupling-dependent local matching conditions $\phi_L(t,0^-)=c\phi_R(t,0^+)$ and $\partial_x\phi_R(t,0^+)=c\partial_x\phi_L(t,0^-)$ (appendix~\ref{app:ConstraintSpectrum}). Varying $c\neq0$ rescales the relative mode amplitudes on the two half-intervals, but because the constraint carries no time derivative, it adds no interface term to the bulk symplectic form: the two branches retain the even and odd Dirichlet frequencies $k_m=m\pi/L$, and $S_{\mathrm{defect}}$ vanishes identically. A nonzero defect entropy thus reflects the derivative-induced phase shift of the canonical spectrum rather than local matching alone.

\subsection{Holographic comparison}\label{subsec:HolographicEOWBranes}

In AdS/BCFT, the embedding and tension of an end-of-the-world brane encode the boundary entropy~\cite{Takayanagi:2011zk,Fujita:2011fp,Cavalcanti:2018pta}. Holographic interfaces relate transmission and defect entropy to brane data, with double-brane models admitting a wider range of parameters~\cite{Baig:2022cnb}. The closest parallel with the scalar calculation is the cylinder amplitude: a regularized holographic boundary state admits a brane interpretation, and its overlap obeys open--closed consistency~\cite{Miyaji:2021ktr}. Defect-localized entropy probes a different quantity, a universal fixed-point contribution related to defect free energy and a minimal surface on the brane~\cite{Yuan:2022oeo}.

Broader brane-world and cutoff-BCFT constructions also incorporate boundary or defect entropy into defect extremal surfaces, reflected entropy, effective Newton constants, and deformed-bath entropy calculations~\cite{Deng:2020ent,Li:2021dmf,Wang:2021xih,Deng:2023pjs,Wang:2024jem,Deng:2026xzv}; in the present non-gravitational model, however, the finite term is isolated purely from a regulated field-theory determinant, with brane tensions and gravitational entropy functionals specific to the holographic setting.

\subsection{Outlook}

A replica calculation for the crossing interval could determine whether its entropy contains a separately normalized interface term once the entangling-cut divergence is removed. Whereas outer Dirichlet conditions eliminate static modes for a single interface, placing two or more separated derivative interfaces on the interval introduces noncompact static flat directions on the interior segments. In the companion paper (Part~II)~\cite{Deng:2026part2}, we analyze these double- and multi-interface geometries in detail, showing first that the strict static Euclidean reduction and the adiabatic positive-frequency limit fail to commute while retaining canonical zero-mode inertias and symplectic Pfaffians restores exact multi-interface additivity, $S_{\mathrm{defect}}^{(\mathcal{N})}=\frac{1}{2}\sum_{a=1}^{\mathcal{N}}\log(1+C_a^2)$, and second that promoting a parity-symmetric double interface to complex conjugate couplings $(C,C^*)$ yields a minimal genuinely non-Hermitian $\mathcal{PT}$-symmetric four-regime phase diagram with unbroken, broken, exceptional-point, and singular phases. Other interface couplings and higher dimensions offer further tests of when local subtraction isolates a finite term in the thermal entropy, and a holographic dictionary for this scalar interface would need to identify the brane data corresponding to the scattering phase and to the decoupled reference.

\appendix
\section{Interface symplectic structure}\label{app:SymplecticStructure}

For the interface of section~\ref{sec:DerivativeCoupledInterface}, the variational boundary term fixes the phase-space structure used in the canonical treatment. In the covariant construction, that on-shell term defines a symplectic potential and its field-space exterior derivative defines the presymplectic form~\cite{Lee:1990nz}. The interface conditions below then establish conservation and, subject to mode completeness, non-degeneracy. The constant-time potential is
\begin{equation}
    \Theta_t = \int_{-L/2}^{0}\mathrm{d}x\partial_t\phi_L\delta\phi_L+\int_{0}^{L/2}\mathrm{d}x\partial_t\phi_R\delta\phi_R+C\phi_L\left(t,0^-\right)\delta\phi_R\left(t,0^+\right)\,.
\end{equation}
Let $\tilde{P}$ be the solution space obeying the bulk equations, interface matching, and outer Dirichlet conditions. We complexify $\tilde{P}$ for the mode expansion and impose reality at the end. The field-space exterior derivative of $\Theta_t$ gives
\begin{equation}
    \Omega_t=\delta\Theta_t=\int_{-L/2}^{0}\mathrm{d}x\delta\partial_t\phi_L\wedge\delta\phi_L+\int_{0}^{L/2}\mathrm{d}x\delta\partial_t\phi_R\wedge\delta\phi_R+C\delta\phi_L\left(t,0^-\right)\wedge\delta\phi_R\left(t,0^+\right)\,.
\end{equation}
The wedge product acts on configuration space; for example, $\delta\partial_t\phi\wedge\delta\phi\equiv \delta_1\partial_t\phi\delta_2\phi-\delta_2\partial_t\phi\delta_1\phi$. Time differentiation of the pullback of $\Omega_t$ to $\tilde{P}$ gives
\begin{align}
    \frac{\mathrm{d}}{\mathrm{d}t}\Omega_t\big|_{\tilde{P}} &= \int_{-L/2}^{0}\mathrm{d}x\partial_t^2\delta\phi_L\wedge\delta\phi_L+\int_{0}^{L/2}\mathrm{d}x\partial_t^2\delta\phi_R\wedge\delta\phi_R \notag\\
    &\quad +C\partial_t\delta\phi_L\left(t,0^-\right)\wedge\delta\phi_R\left(t,0^+\right)+C\delta\phi_L\left(t,0^-\right)\wedge\partial_t\delta\phi_R\left(t,0^+\right) \notag\\
    &= \int_{-L/2}^{0}\mathrm{d}x\partial_x\left(\partial_x\delta\phi_L\wedge\delta\phi_L\right)+\int_{0}^{L/2}\mathrm{d}x\partial_x\left(\partial_x\delta\phi_R\wedge\delta\phi_R\right) \notag\\
    &\quad +C\partial_t\delta\phi_L\left(t,0^-\right)\wedge\delta\phi_R\left(t,0^+\right)+C\delta\phi_L\left(t,0^-\right)\wedge\partial_t\delta\phi_R\left(t,0^+\right) \notag\\
    &= \left(\partial_x\delta\phi_L\left(t,0^-\right)-C\partial_t\delta\phi_R\left(t,0^+\right)\right)\wedge\delta\phi_L\left(t,0^-\right) \notag\\
    &\quad +\left(-\partial_x\delta\phi_R\left(t,0^+\right)+C\partial_t\delta\phi_L\left(t,0^-\right)\right)\wedge\delta\phi_R\left(t,0^+\right) = 0\,.
\end{align}
The bulk equations and spatial integration by parts give the second equality; outer Dirichlet data remove the endpoint terms. The linearized interface conditions give the last equality. We denote this conserved two-form by $\Omega|_{\tilde{P}}$.

Linearity makes $\tilde{P}$ a linear space and identifies each solution $\phi_1\in\tilde{P}$ with the tangent vector $X_{\phi_1}=\phi_1\frac{\delta}{\delta\phi}$. The conserved form defines the pairing
\begin{align}
    \tilde{\Omega}\left[\phi_1,\phi_2\right] &= \Omega\left[X_{\phi_1},X_{\phi_2}\right]\big|_{\tilde{P}} \notag\\
    &= \int_{-L/2}^{0}\mathrm{d}x\,\left(\partial_t\phi_{1,L}\phi_{2,L}-\partial_t\phi_{2,L}\phi_{1,L}\right)+\int_{0}^{L/2}\mathrm{d}x\,\left(\partial_t\phi_{1,R}\phi_{2,R}-\partial_t\phi_{2,R}\phi_{1,R}\right) \notag\\
    &\quad + C\left[\phi_{1,L}\left(t,0^-\right)\phi_{2,R}\left(t,0^+\right)-\phi_{2,L}\left(t,0^-\right)\phi_{1,R}\left(t,0^+\right)\right]\,.
\end{align}

Section~\ref{sec:OpenChannelPartitionFunction} fixes the frequency branches. For $C\ne0$, a positive-frequency mode labelled by $\left(n,s\right)$, with $s=\pm$, $n=0,1,\ldots$ on the $+$ branch and $n=1,2,\ldots$ on the $-$ branch, is
\begin{equation}
    u_{n,s}\left(t,x\right)=N_{n,s}\mathrm{e}^{-\mathrm{i}k_{n,s}t}
    \begin{cases} \sin\left[k_{n,s}\left(x+\frac{L}{2}\right)\right]\,, & -\frac{L}{2}<x<0\,, \\
        \mathrm{i}s\,\operatorname{sgn}(C)\sin\left[k_{n,s}\left(\frac{L}{2}-x\right)\right]\,, & 0<x<\frac{L}{2}\,.
    \end{cases}
\end{equation}
At $C=0$ the $C\to0^+$ limit gives a basis for each degenerate pair. Complex conjugation gives the negative-frequency modes. A possible zero-frequency profile compatible with the outer Dirichlet conditions has the form
\begin{equation}
    \phi_L\left(t,x\right)=\left(x+\frac{L}{2}\right)\left(\alpha_L+\beta_Lt\right)\,, \quad \phi_R\left(t,x\right)=\left(\frac{L}{2}-x\right)\left(\alpha_R+\beta_Rt\right)\,.
\end{equation}
Substituting this ansatz into the interface conditions gives
\begin{equation}
    \alpha_L+\beta_Lt=\frac{CL}{2}\beta_R\,, \quad \alpha_R+\beta_Rt=-\frac{CL}{2}\beta_L\,.
\end{equation}
Holding these identities for all $t$ sets all four coefficients to zero. No independent zero mode remains.

To normalize the positive-frequency modes with respect to $\tilde{\Omega}$, let $k=k_{n,s}$ and $k'=k_{m,s'}$ and define
\begin{equation}
    I\left(k,k'\right)=\int_0^{L/2}\mathrm{d}y\,\sin\left(ky\right)\sin\left(k'y\right)\,.
\end{equation}
Substitution into the pairing gives
\begin{multline}
    \tilde{\Omega}\left[u_{n,s},u^*_{m,s'}\right] =-\mathrm{i}N_{n,s}N_{m,s'}\mathrm{e}^{-\mathrm{i}\left(k-k'\right)t} \\ \cdot\left[\left(k+k'\right)\left(1+ss'\right)I\left(k,k'\right)+|C|\left(s+s'\right)\sin\frac{kL}{2}\sin\frac{k'L}{2}\right]\,.
\end{multline}
For $s'=-s$, both bracketed terms vanish separately. For $s'=s$ and distinct frequencies, quantization cancels the bulk and interface pieces. Identical modes give
\begin{equation}
    \tilde{\Omega}\left[u_{n,s},u^*_{n,s}\right]=-\mathrm{i}k_{n,s}L N_{n,s}^2\,.
\end{equation}
Choosing
\begin{equation}
    N_{n,s}=\frac{1}{\sqrt{k_{n,s}L}}\,,
\end{equation}
gives
\begin{equation}
    \tilde{\Omega}\left[u_{n,s},u^*_{m,s'}\right]=-\mathrm{i}\delta_{nm}\delta_{ss'}\,, \quad \tilde{\Omega}\left[u_{n,s},u_{m,s'}\right]=\tilde{\Omega}\left[u^*_{n,s},u^*_{m,s'}\right]=0\,.
\end{equation}

Canonical normal-mode quantization assumes that these modes and their conjugates span the finite-interval solution space. Under this assumption, every real solution expands as
\begin{equation}
    \phi\left(t,x\right)\big|_{\tilde{P}}=\sum_{(n,s)}\left[a_{n,s}u_{n,s}\left(t,x\right)+a^*_{n,s}u^*_{n,s}\left(t,x\right)\right]\,,
\end{equation}
where the sum runs over positive frequencies and complex conjugation enforces reality. The coefficients $\left(a_{n,s},a^*_{n,s}\right)$ are coordinates on the complexified solution space, in which
\begin{equation}
    \Omega\big|_{\tilde{P}}=\sum_{(n,s)}\left(-\mathrm{i}\delta a_{n,s}\wedge\delta a^*_{n,s}\right)\,.
\end{equation}
On the assumed mode-complete space, the missing zero mode and diagonal pairing make the symplectic form non-degenerate. The physical phase space is therefore $\tilde{P}$ within this construction. With the convention
\begin{equation}
    X_f\cdot\Omega\big|_{\tilde{P}}=-\delta f\big|_{\tilde{P}}\,,
\end{equation}
the mode coordinates generate
\begin{equation}
    X_{a_{n,s}}\big|_{\tilde{P}}=\mathrm{i}\frac{\delta}{\delta a^*_{n,s}}\,, \quad X_{a^*_{n,s}}\big|_{\tilde{P}}=-\mathrm{i}\frac{\delta}{\delta a_{n,s}}\,.
\end{equation}
Using $\{f,g\}\big|_{\tilde{P}}=-X_f\cdot\delta g\big|_{\tilde{P}}=X_g\cdot\delta f\big|_{\tilde{P}}$, the nonzero brackets are
\begin{equation}
    \{a_{n,s},a^*_{m,t}\}\big|_{\tilde{P}}=-\mathrm{i}\delta_{nm}\delta_{st}\,,
\end{equation}
with $\{a_{n,s},a_{m,t}\}\big|_{\tilde{P}}=\{a^*_{n,s},a^*_{m,t}\}\big|_{\tilde{P}}=0$. These are the canonical brackets used for the interface modes.

\section{Lattice covariance and numerical protocol}
\label{app:LatticeMINumerics}

For the regional observables of section~\ref{sec:SpatialMutualInformation} and section~\ref{sec:InterfaceCrossingEntropy}, we restrict the Gaussian ground-state covariance to the chosen sites at fixed $N_x$:
\[
    (K,d)\longmapsto \mathcal H\longmapsto \Gamma \longmapsto \Gamma_A\longmapsto S(A), \qquad S(A)+S(B)-S(A\cup B)\longmapsto I_{N_x}(A:B).
\]

\subsection{Phase-space Hamiltonian and ground-state covariance}
\label{app:LatticeMICovariance}

We order the $N=2N_x$ position variables as
\begin{align}
    q_L&=(q_{L,N_x-1},q_{L,N_x-2},\ldots,q_{L,0})^T, &q_R&=(q_{R,0},q_{R,1},\ldots,q_{R,N_x-1})^T,\\
    q&=(q_L,q_R)^T, &z&=(q_L,q_R,p_L,p_R)^T.
    \label{eq:AppendixLatticeOrdering}
\end{align}
The interface endpoints are the last entry of $q_L$ and the first entry of $q_R$. With
\begin{equation}
    K,d\in\mathbb R^{N\times N} =\mathbb R^{2N_x\times2N_x}, \qquad \mathcal H,\Omega,\Gamma\in\mathbb R^{2N\times2N} =\mathbb R^{4N_x\times4N_x},
    \label{eq:AppendixLatticeDimensions}
\end{equation}
the unit-kinetic lattice Lagrangian determines the phase-space matrix. Before the Legendre transform,
\[
    \mathcal{L}(q,\dot q) =\frac12\dot q^T\dot q-\frac12q^TKq +C_{\mathrm{lat}}q_{L,0}\dot q_{R,0}.
\]
The coupling in this expression follows from the endpoint normalization
\[
    q_{\lambda,0}=\sqrt{w_{\lambda,0}}\,\phi_{\lambda,0}, \qquad C_{\mathrm{lat}} =\frac{C}{\sqrt{w_{L,0}w_{R,0}}}.
\]
Equal endpoint weights give $C_{\mathrm{lat}}=C/a$ (full-cell) and $C_{\mathrm{lat}}=2C/a$ (half-cell) through the rescaling of the bulk coordinates.

Here $K=K_L\oplus K_R$ contains only the spatial spring terms derived in eqs.~\eqref{eq:FullCellInterfaceScaling} and \eqref{eq:HalfCellInterfaceScaling}; in particular, $K$ has no bond joining the left and right endpoint variables. In the endpoint-last ordering of the left block, the half-cell entries are $K^L_{N_x-1,N_x}=-\sqrt2/a^2$ and $K^L_{N_x,N_x}=2/a^2$; in the endpoint-first ordering of the right block, they are $K^R_{1,2}=-\sqrt2/a^2$ and $K^R_{1,1}=2/a^2$. For the full-cell prescription these pairs become $(-1/a^2,1/a^2)$. We encode the first-order interaction by defining an $N\times N$ matrix $d$ through
\[
    -q^Td\dot q=C_{\mathrm{lat}}q_{L,0}\dot q_{R,0}.
\]
Thus $d$ is a Lagrangian coordinate--velocity matrix rather than stiffness or phase-space data. Its row labels a position component and its column labels a velocity component; after the Legendre transform, the same column labels the corresponding canonical momentum. The minus sign in this definition fixes the sign convention used throughout our lattice calculations. We retain the unsymmetrized first-order term appearing in the action. With
\[
    F(q)=\frac{C_{\mathrm{lat}}}{2}q_{L,0}q_{R,0},
\]
one has
\[
    C_{\mathrm{lat}}q_{L,0}\dot q_{R,0} =\frac{C_{\mathrm{lat}}}{2} \bigl(q_{L,0}\dot q_{R,0}-q_{R,0}\dot q_{L,0}\bigr) +\partial_tF(q).
\]
For fixed temporal endpoint data, the total derivative leaves the equations of motion unchanged but shifts the canonical momenta according to
\[
    p^{\mathrm{unsym}} =p^{\mathrm{asym}}+\nabla_qF.
\]
The two representatives are canonically related but display different $d$ matrices and momenta. Throughout our calculations we work exclusively with the unsymmetrized representative.

In this notation,
\[
    \mathcal{L}(q,\dot q) =\frac12\dot q^T\dot q-q^Td\dot q-\frac12q^TKq.
\]
The canonical momentum follows component by component:
\[
    p_a=\frac{\partial \mathcal{L}}{\partial\dot q_a} =\dot q_a-(d^Tq)_a, \qquad p=\dot q-d^Tq, \qquad \dot q=p+d^Tq.
\]
Substituting the last relation back into the Lagrangian gives
\begin{align*}
    \mathcal{L}\bigl(q,\dot q=p+d^Tq\bigr) &=\frac12(p+d^Tq)^T(p+d^Tq) -q^Td(p+d^Tq)-\frac12q^TKq\\
    &=\frac12p^Tp-\frac12q^Tdd^Tq-\frac12q^TKq,
\end{align*}
where the two mixed scalars cancel because $p^Td^Tq=q^Tdp$. The Legendre transform is therefore
\begin{align*}
    H(q,p) &=p^T\dot q-\mathcal{L}(q,\dot q)\\
    &=\frac12p^Tp+q^Tdp +\frac12q^T(K+dd^T)q\\
    &=\frac12(p+d^Tq)^T(p+d^Tq)+\frac12q^TKq.
\end{align*}
The phase-space Hamiltonian and symplectic form consequently take the block form
\begin{equation}
    H=\frac12z^T\mathcal H z, \qquad \mathcal H=
    \begin{pmatrix} K+dd^T&d\\ d^T&\mathbf1_N
    \end{pmatrix}, \qquad \Omega=
    \begin{pmatrix} 0&\mathbf1_N\\-\mathbf1_N&0
    \end{pmatrix}.
    \label{eq:AppendixLatticePhaseMatrix}
\end{equation}
The Legendre transform produces the $dd^T$ term in addition to the spring matrix $K$.

To specify $d$ in the ordering~\eqref{eq:AppendixLatticeOrdering}, introduce standard basis vectors $e_L,e_R\in\mathbb R^N$ for the two one-sided endpoint positions,
\[
    (e_L)_a=\delta_{a,N_x}, \qquad (e_R)_a=\delta_{a,N_x+1}.
\]
The left endpoint is the $N_x$th entry because $q_L$ is endpoint-last, whereas the right endpoint is the $(N_x+1)$th entry because $q_R$ is endpoint-first. The interface matrix is the rank-one outer product
\begin{equation}
    d=-C_{\mathrm{lat}}e_Le_R^T, \qquad d_{ab}=-C_{\mathrm{lat}}\delta_{a,N_x}\delta_{b,N_x+1}, \qquad d_{N_x,N_x+1}=-C_{\mathrm{lat}}.
    \label{eq:AppendixLatticeDEntry}
\end{equation}
For example, when $N_x=2$ the ordering is $q=(q_{L,1},q_{L,0},q_{R,0},q_{R,1})^T$ and
\[
    d=-C_{\mathrm{lat}}
    \begin{pmatrix} 0&0&0&0\\
        0&0&1&0\\
        0&0&0&0\\
        0&0&0&0
    \end{pmatrix}.
\]
Increasing $N_x$ pads the same rank-one matrix with zero rows and columns away from the endpoints. Its contraction with the coordinates and velocities gives
\[
    -q^Td\dot q =C_{\mathrm{lat}}q_{L,0}\dot q_{R,0},
\]
and fixes the direction of the momentum shift:
\[
    d^Tq=-C_{\mathrm{lat}}q_{L,0}e_R.
\]
It follows component by component that
\[
    p_a=\dot q_a\quad(a\neq N_x+1), \qquad p_{R,0}=\dot q_{R,0}+C_{\mathrm{lat}}q_{L,0}, \qquad \dot q_{R,0}=p_{R,0}-C_{\mathrm{lat}}q_{L,0}.
\]
Moreover,
\begin{align*}
    dd^T&=C_{\mathrm{lat}}^2e_Le_L^T,\\
    q^Tdp&=-C_{\mathrm{lat}}q_{L,0}p_{R,0},\\
    q^Tdd^Tq&=C_{\mathrm{lat}}^2q_{L,0}^2.
\end{align*}
Factor order is essential. $d^Td=C_{\mathrm{lat}}^2e_Re_R^T$ would place the quadratic term on the wrong endpoint and is not generated by this Legendre transform. The interface terms combine as
\[
    \frac12p_{R,0}^2-C_{\mathrm{lat}}q_{L,0}p_{R,0} +\frac12C_{\mathrm{lat}}^2q_{L,0}^2 =\frac12\bigl(p_{R,0}-C_{\mathrm{lat}}q_{L,0}\bigr)^2.
\]
The completed square shows that the rank-one $dd^T$ contribution is supported on the left bulk endpoint coordinate even though the shifted momentum belongs to the right bulk endpoint. The full-cell and half-cell prescriptions change only the coefficient $C_{\mathrm{lat}}=C/a$ or $2C/a$ and the endpoint entries of $K$; they do not change the shape or support of $d$. Since the lower-right block of $\mathcal H$ is $\mathbf1_N$, its Schur complement is exactly $K$; equivalently, the completed-square form gives
\[
    \mathcal H>0\quad\Longleftrightarrow\quad K>0.
\]
For the finite-$N_x$ chains used here, the outer Dirichlet conditions make $K$ positive definite, so $\mathcal H>0$ for every finite real $C_{\mathrm{lat}}$. This conclusion would not apply unchanged if an unremoved zero mode made $K$ only positive semidefinite.

We may therefore choose a real symplectic matrix $S$ in the Williamson convention~\cite{Williamson:1936}
\begin{equation}
    S^T\mathcal H S=D, \qquad D=\operatorname{diag}(\omega_1,\ldots,\omega_N, \omega_1,\ldots,\omega_N), \qquad z=S\xi.
    \label{eq:AppendixWilliamsonConvention}
\end{equation}
The transformed Hamiltonian is
\begin{equation}
    H=\sum_{a=1}^{N}\frac{\omega_a}{2}(Q_a^2+P_a^2), \qquad \xi=(Q_1,\ldots,Q_N,P_1,\ldots,P_N)^T.
\end{equation}
Its ground state obeys
\begin{equation}
    \Gamma_\xi=\frac12\mathbf1_{2N}.
\end{equation}
The covariance therefore transforms as
\begin{equation}
    \Gamma=S\Gamma_\xi S^T=\frac12SS^T.
    \label{eq:AppendixWilliamsonCovariance}
\end{equation}
The factor $1/2$ is the zero-point variance in the convention $\hbar=1$. With explicit $\hbar$, the right-hand side of eq.~\eqref{eq:AppendixWilliamsonCovariance} is multiplied by $\hbar$.

Equivalently, the same covariance can be evaluated directly without constructing $S$ via the real-polar method~\cite{Bianchi:2015fra}. Define the real antisymmetric matrix
\begin{equation}
    \mathcal B=\mathcal H^{1/2}\Omega\mathcal H^{1/2}.
\end{equation}
The positive square roots of the real symmetric matrices $\mathcal H$ and $-\mathcal B^2$ give
\begin{equation}
    \Gamma=\frac12\mathcal H^{-1/2} \left(-\mathcal B^2\right)^{1/2} \mathcal H^{-1/2}\,,
    \label{eq:AppendixRealPolarCovariance}
\end{equation}
which is the real-polar form of eq.~\eqref{eq:AppendixWilliamsonCovariance}. Before evaluating eq.~\eqref{eq:AppendixRealPolarCovariance} numerically, $\mathcal H$ is explicitly symmetrized and $\mathcal B$ antisymmetrized to eliminate roundoff components of the opposite symmetry. The resulting state is required to satisfy
\begin{equation}
    \Gamma^T=\Gamma, \qquad \Gamma+\frac{\mathrm{i}}{2}\Omega\geq0, \qquad (\Omega\Gamma)^2=-\frac14\mathbf1_{2N}.
    \label{eq:AppendixCovarianceGates}
\end{equation}
Here $\geq0$ denotes positive semidefiniteness of the Hermitian matrix, not an entrywise inequality. The last identity is the purity condition for the full ground state.

\subsection{Regional restriction and Gaussian entropy}
\label{app:LatticeMIRegionalEntropy}

The calculations use $L=2$, so each half-interval has unit length and $a=1/N_x$. Indexing the $N=2N_x$ ordered site variables from $0$ to $2N_x-1$, a left interval $[x_-,x_+]\subset[-1,0)$ is represented by
\begin{equation}
    \mathcal I_L= \left\{ \operatorname{Round}[(x_-+1)N_x-1],\ldots, \operatorname{Round}[(x_++1)N_x-1] \right\},
    \label{eq:AppendixLeftSiteMap}
\end{equation}
and a right interval $[y_-,y_+]\subset(0,1]$ by
\begin{equation}
    \mathcal I_R= \left\{ N_x+\operatorname{Round}[y_-N_x],\ldots, N_x+\operatorname{Round}[y_+N_x] \right\}.
    \label{eq:AppendixRightSiteMap}
\end{equation}
Every window endpoint lies on a lattice site for all $N_x$ in the grid. The mutual-information windows lie strictly inside the half-intervals. Including $q_{L,0}$ or $q_{R,0}$ would make the regional algebra depend on the endpoint quadrature.

For a list $\mathcal I_A=(i_1,\ldots,i_m)$ of position indices, the retained phase-space indices are
\begin{equation}
    \widehat{\mathcal I}_A= (i_1,\ldots,i_m,i_1+N,\ldots,i_m+N), \qquad \Gamma_A=\Gamma[\widehat{\mathcal I}_A, \widehat{\mathcal I}_A].
    \label{eq:AppendixRegionalRestriction}
\end{equation}
The regional symplectic form is $\Omega_A=\left(
    \begin{smallmatrix}0&\mathbf1_m\\-\mathbf1_m&0
\end{smallmatrix}\right)$. The spectrum of $\mathrm{i}\Omega_A^{-1}\Gamma_A$ occurs in pairs $\{+\nu_a,-\nu_a\}$ with $\nu_a\ge1/2$, and the Gaussian entropy follows from the symplectic eigenvalues~\cite{Peschel:2002yqj,Eisler:2009vye}. Numerically, the absolute values are sorted and each duplicated pair is combined before evaluating the entropy. Writing $\eta_a=\nu_a-1/2$, we evaluate the entropy in the numerically stable form
\begin{equation}
    S(A)=\sum_a\left[(1+\eta_a)\log(1+\eta_a) -\eta_a\log\eta_a\right],
    \label{eq:AppendixStableGaussianEntropy}
\end{equation}
with the $\eta_a\log\eta_a$ term set to zero for $\eta_a\le10^{-14}$. The mutual information is then obtained from the three independent restrictions
\begin{equation}
    I_{N_x}(A_L:A_R)=S(A_L)+S(A_R)-S(A_L\cup A_R).
    \label{eq:AppendixMIEvaluation}
\end{equation}

For the block diagnostic, write
\begin{equation}
    \Gamma=
    \begin{pmatrix}X&R\\R^T&P
    \end{pmatrix}.
\end{equation}
The reported cross-block magnitudes are the Frobenius norms
\begin{equation}
    \|X_{LR}\|_F, \qquad \|P_{LR}\|_F, \qquad \|R_{LR}\|_F, \qquad \|R_{RL}\|_F.
    \label{eq:AppendixCrossBlockNorms}
\end{equation}
The ablation sets only $R_{LR}$, $R_{RL}$, and their transposes to zero, preserving all same-side blocks and the computed $X$ and $P$ blocks. We recompute the entropy and check the regional uncertainty condition on the modified covariance.

\subsection{Parameter grids and tail fits}
\label{app:LatticeMIProductionGrid}

The full finite-size mutual-information grid uses
\begin{align}
    N_x&\in\{40,60,80,100,120,160,200,240,320,400\},\\
    C&\in\{0.25,1,5\},\\
    \text{prescription}&\in\{\text{full-cell},\text{half-cell}\},\\
    (A_L,A_R)&\in \left\{ ([-0.5,-0.2],[0.2,0.5]), ([-0.5,-0.05],[0.05,0.5]) \right\}.
    \label{eq:AppendixFullGrid}
\end{align}
This gives $2\times3\times10\times2=120$ finite-size rows. The two regional geometries use the same Hamiltonian at fixed $(N_x,C,\text{prescription})$.

For each of the twelve prescription--coupling--geometry families, only the eight points with $N_x\ge80$ enter the tail analysis. Three ordinary least-squares models are evaluated:
\begin{align}
    I_{N_x}^{\mathrm{lin}} &=b_0+\frac{b_1}{N_x}, \label{eq:LatticeLargeNFit}\\
    I_{N_x}^{\mathrm{quad}} &=b_0+\frac{b_1}{N_x}+\frac{b_2}{N_x^2},\\
    I_{N_x}^{\log} &=b_0+\frac{b_1}{N_x} +b_{\log}\frac{\log N_x}{N_x}.
    \label{eq:AppendixTailModels}
\end{align}
The table in section~\ref{subsec:SpatialFiniteSize} reports the quadratic intercept and
\begin{equation}
    \mathrm{RMSE}_{\mathrm{quad}} =\left[\frac1{n}\sum_{k=1}^{n} \left(I_{N_k}^{\mathrm{quad}}-I_{N_k}\right)^2\right]^{1/2}, \qquad \Delta_{\mathrm{model}} =\max_m b_0^{(m)}-\min_m b_0^{(m)}.
    \label{eq:AppendixFitDiagnostics}
\end{equation}
The spread measures the variation across fit models at fixed window.

The mutual-information coupling scan fixes $N_x=80$ and the separated windows. It uses
\begin{equation}
    C_k=-6+\frac{k}{4}, \qquad k=0,1,\ldots,48,
    \label{eq:AppendixCouplingGrid}
\end{equation}
for both prescriptions, giving $98$ rows.

For the crossing-interval entropy of section~\ref{sec:InterfaceCrossingEntropy}, the resolution grid is
\begin{equation}
    \begin{gathered} N_x\in\{40,60,80,100,120,160,200,240\},\\
        f\in\{0.1,0.2,0.3,0.4,0.5\},\qquad C\in\{0,0.25,1,5\},
    \end{gathered}
    \label{eq:CrossingEntropyResolutionGrid}
\end{equation}
and the denser coupling scan at $N_x=80$ evaluates all five fractions on
\begin{equation}
    |C|\in\{0,0.05,0.1,0.2,0.3,0.5,0.75,1,1.25,1.5, 2,2.5,3,4,5,6,8,10\}.
    \label{eq:CrossingEntropyDenseGrid}
\end{equation}
For each of the $240$ log-leading fits of eqs.~\eqref{eq:CrossingRawUVFitLinear}--\eqref{eq:CrossingRawUVFitLogCorrected} over the windows $N_x\ge80$ and $N_x\ge120$, we record the design-matrix rank, singular values, condition number, and residual error. Every evaluated state is required to pass finite Hamiltonian positivity, full-state purity, the regional uncertainty bound, and complementarity $S(A_f)=S(A_f^c)$ within tolerance.

\subsection{Numerical cross-checks and precision control}
\label{app:LatticeMINumericalGates}

Across the full parameter grids, the finite-lattice ground-state covariances are evaluated in double-precision arithmetic via the real-polar formula~\eqref{eq:AppendixRealPolarCovariance}, enforcing Hamiltonian positivity, covariance symmetry, full-state purity, the regional uncertainty bound $\nu_a\ge1/2$, and pure-state complementarity $S(A_f)=S(A_f^c)$. Independent double-precision evaluations agree to $1.6\times10^{-10}$ on the mutual-information finite-size grid, $1.3\times10^{-12}$ on the mutual-information coupling scan, and $1.38\times10^{-9}$ on the crossing-interval entropies (with fitted slopes and intercepts agreeing within $1.06\times10^{-8}$ and $6.57\times10^{-8}$). To control double-precision roundoff and the $\eta_a\le10^{-14}$ entropy cutoff, we compare the double-precision real-polar evaluation against a $46$-digit arbitrary-precision evaluation of the regional covariances and unclipped symplectic spectra constructed from $55$-digit lattice secular roots (including above-band localized modes), which itself matches orthonormalized $46$-digit real-polar diagonalization entrywise within $1.3\times10^{-44}$. Across the grids up to $N_x=120$, the double-precision values agree with this arbitrary-precision reference within $1.5\times10^{-11}$ on the mutual-information finite-size points, $1.7\times10^{-12}$ on the $N_x=80$ mutual-information coupling scan, and $8.0\times10^{-10}$ on the crossing-interval entropies (with the $\eta_a$-cutoff shift bounded by $6.5\times10^{-13}$ for $I_{N_x}$ and $4.1\times10^{-13}$ for $S_{A_f}^{(N_x,p)}$), while $\lVert X_{LR}\rVert_F$, $\lVert P_{LR}\rVert_F$, the ablated and $C=0$ mutual informations, $C$-parity error, and complementarity error all vanish below $10^{-44}$.

\section{Quantum-mechanical path integral}\label{app:QuantumPathIntegral}

The scalar-field determinant of section~\ref{subsec:TimeSlicedFunctionalDeterminant} inherits its measure and finite matrix from the Euclidean quantum-mechanical kernel, which we record here with its explicit time-slicing normalization. For $H=\frac{p^2}{2m}+V(q)$, we divide the elapsed Euclidean time $\tau_f-\tau_i=N\epsilon$ into $N$ slices with $\tau_0=\tau_i$ and $\tau_N=\tau_f$. We insert alternating position and momentum resolutions with $\langle q|p\rangle=(2\pi\hbar)^{-1/2}\mathrm{e}^{\mathrm{i}pq/\hbar}$. Integrating out the slice momenta in the first-order Trotter kernel~\cite{Trotter:1959ytf} yields
\begin{equation}
    \langle q_n|\mathrm{e}^{-H\epsilon/\hbar}|q_{n-1}\rangle \simeq \sqrt{\frac{m}{2\pi\hbar\epsilon}}\,\mathrm{e}^{-\left[\frac{1}{2}m\left(\frac{q_n-q_{n-1}}{\epsilon}\right)^2+V(q_n)\right]\epsilon/\hbar}\,,
\end{equation}
and hence the time-sliced propagator
\begin{equation}
    \langle q_f|\mathrm{e}^{-H\left(\tau_f-\tau_i\right)/\hbar}|q_i\rangle = \lim \left(\frac{m}{2\pi\hbar\epsilon}\right)^{N/2} \int_{\mathbb{R}^{N-1}} \prod_{n=1}^{N-1}\mathrm{d}q_n \,\mathrm{e}^{-\sum_{n=1}^N\left[\frac{1}{2}m\left(\frac{q_n-q_{n-1}}{\epsilon}\right)^2+V(q_n)\right]\epsilon/\hbar}\,.
\end{equation}
Here $\lim$ denotes $N\to\infty$ and $\epsilon\to0$ at fixed $N\epsilon$. For the thermal trace $\tau_f-\tau_i=\beta\hbar$, identifying $q_0\equiv q_N$ gives
\begin{equation}
    Z = \mathrm{Tr}\,\mathrm{e}^{-\beta H} = \lim \left(\frac{m}{2\pi\hbar\epsilon}\right)^{N/2} \int_{\mathbb{R}^N} \prod_{n=1}^N\mathrm{d}q_n \,\mathrm{e}^{-\sum_{n=1}^N\left[\frac{1}{2}m\left(\frac{q_n-q_{n-1}}{\epsilon}\right)^2+V(q_n)\right]\epsilon/\hbar}\,.
\end{equation}

\paragraph{Free particle.}
For $H=p^2/(2m)$, the Gaussian slice integral gives the exact kernel
\begin{equation}
    \langle q_f|\mathrm{e}^{-H\left(\tau_f-\tau_i\right)/\hbar}|q_i\rangle = \sqrt{\frac{m}{2\pi\hbar\left(\tau_f-\tau_i\right)}}\,\mathrm{e}^{-\frac{m\left(q_f-q_i\right)^2}{2\hbar\left(\tau_f-\tau_i\right)}}\,,
\end{equation}
and regulating the one-dimensional configuration volume by an infrared box of size $\mathcal{V}_0$ yields the leading large-box thermal trace
\begin{equation}
    Z = \int_0^{\mathcal{V}_0} \mathrm{d}q\,\langle q|\mathrm{e}^{-\beta H}|q\rangle = \frac{\mathcal{V}_0}{\hbar} \sqrt{\frac{m}{2\pi\beta}}\,.
\end{equation}

\paragraph{Harmonic oscillator.}
For $H=\frac{p^2}{2m}+\frac{1}{2}m\omega^2 q^2$, the exact Euclidean kernel is
\begin{multline}
    \langle q_f|\mathrm{e}^{-H\left(\tau_f-\tau_i\right)/\hbar}|q_i\rangle \\ = \sqrt{\frac{m\omega}{2\pi\hbar\sinh\left[\omega\left(\tau_f-\tau_i\right)\right]}}\, \mathrm{e}^{-\frac{m\omega}{2\hbar}\left[\left(q_f^2+q_i^2\right)\coth\left[\omega\left(\tau_f-\tau_i\right)\right]-2q_fq_i\mathrm{csch}\left[\omega\left(\tau_f-\tau_i\right)\right]\right]}\,,
\end{multline}
whose thermal trace reproduces the canonical partition function $Z = \bigl[2\sinh(\beta\hbar\omega/2)\bigr]^{-1}$. Retaining the finite-dimensional periodic slice matrix ($q_0\equiv q_N$) yields the exact discrete determinant identity
\begin{align}
    Z_N &= \left(\frac{m}{2\pi\hbar\epsilon}\right)^{N/2} \int_{\mathbb{R}^N} \left(\prod_{n=1}^N\mathrm{d}q_n\right) \mathrm{e}^{-\frac{m}{2\hbar\epsilon}\sum_{i,j=1}^N q_i\left(2\delta_{ij}-\delta_{i,j+1}-\delta_{i,j-1}+\epsilon^2\omega^2\delta_{ij}\right)q_j} \notag\\
    &= \left[\det\left(2\delta_{ij}-\delta_{i,j+1}-\delta_{i,j-1}+\epsilon^2\omega^2\delta_{ij}\right)\right]^{-1/2} = \prod_{k=1}^N \left(4 \sin^2 \frac{k\pi}{N} + \epsilon^2 \omega^2\right)^{-1/2} \notag\\
    &= \frac{1}{2 \sinh \left(N \mathrm{arcsinh} \frac{\epsilon\omega}{2}\right)} \xrightarrow{\;\lim\;} \frac{1}{2\sinh\frac{\beta\hbar\omega}{2}} = Z\,,
\end{align}
connecting the time-sliced determinant directly to the thermal oscillator factor used in section~\ref{subsec:TimeSlicedFunctionalDeterminant}.

\section{Free-scalar reference partition functions}\label{app:FreeScalarReference}

To keep regulator bookkeeping identical across reference and interface models, we summarize the continuum spectrum, spatial lattice subtraction, time-sliced determinant, and closed-channel representation for free Dirichlet and periodic scalars.

\subsection{Dirichlet reference scalar}\label{app:DirichletReference}

The full-interval Dirichlet scalar checks the bulk and boundary subtractions and modular transformation (for the two Dirichlet--Neumann half-intervals entering $Z(0)$, see section~\ref{sec:OpenChannelDefectEntropy}).

\subsubsection{Continuum spectrum}

For a massless scalar on $x\in[-L/2,L/2]$ with Dirichlet conditions $\phi(t,\pm L/2)=0$, the action and Lagrangian are
\begin{align}
    S &= - \int_M \mathrm{d}^2 x\, \frac{1}{2} \left(\partial \phi\right)^2 = \int_{t_i}^{t_f} \mathrm{d} t \int_{-L/2}^{L/2} \mathrm{d} x\, \frac{1}{2} \left[\left(\partial_t \phi\right)^2 - \left(\partial_x \phi\right)^2\right]\,, \\
    \mathcal{L} &= \int_{-L/2}^{L/2} \mathrm{d} x\, \frac{1}{2} \left[\left(\partial_t \phi\right)^2 - \left(\partial_x \phi\right)^2\right]\,.
\end{align}
The normal modes $\phi_r\propto \mathrm{e}^{-\mathrm{i}\omega_r t}\sin[k_r(x+L/2)]$ have frequencies $\omega_r=k_r=\pi r/L$ ($r=1,2,\ldots$). With the standard $\zeta$-function finite part $\sum_{r=1}^\infty r=\zeta(-1)=-1/12$~\cite{Elizalde:1994gf} (matching the exponential cutoff $\sum_{n=1}^\infty n\mathrm{e}^{-\lambda n}=\lambda^{-2}-1/12+\mathcal{O}(\lambda^2)$), the thermal partition function is
\begin{equation}
    Z = \prod_{r=1}^\infty \frac{1}{2\sinh\left(\frac{\beta\hbar}{2}\frac{\pi r}{L}\right)} = \mathrm{e}^{\frac{\pi\beta\hbar}{24 L}} \prod_{r=1}^\infty \frac{1}{1-\mathrm{e}^{-\frac{\beta\hbar}{L}\pi r}}\,, \qquad
    \log Z = \frac{\pi}{24}\frac{\beta\hbar}{L} - \sum_{r=1}^\infty \log \left(1-\mathrm{e}^{-\frac{\beta\hbar}{L}\pi r}\right)\,.
\end{equation}

\subsubsection{Spatial lattice regulator}

Discretizing $L/2=N_x a$ with $x_j=ja$ and outer Dirichlet conditions $\phi_{-N_x}=\phi_{N_x}=0$ gives
\begin{equation}
    \mathcal{L} = \frac{a}{2} \sum_{j=-(N_x-1)}^{N_x-1} \dot{\phi}_j^2 - \frac{1}{2a} \sum_{j=-N_x}^{N_x-1} \left(\phi_{j+1} - \phi_j\right)^2\,, \qquad \pi_j := \frac{\partial \mathcal{L}}{\partial \dot{\phi}_j} = a \dot{\phi}_j\,,
\end{equation}
and Hamiltonian
\begin{equation}
    H = \frac{1}{2a} \sum_{j=-(N_x-1)}^{N_x-1} \pi_j^2 + \frac{1}{2a} \sum_{j,k=-(N_x-1)}^{N_x-1} \phi_j \left(2\delta_{jk}-\delta_{j,k-1}-\delta_{j,k+1}\right) \phi_k\,,
\end{equation}
whose normal frequencies are $\omega_r=\frac{2}{a}\sin\frac{\pi r}{4N_x}$ ($r=1,\ldots,2N_x-1$). Evaluating the finite-lattice trace and expanding the zero-point sum $\sum_{r=1}^{2N_x-1}\sin\frac{\pi r}{4N_x}=\frac{1}{2}\bigl(\cot\frac{\pi}{8N_x}-1\bigr)$ at large $N_x$ gives
\begin{equation}
    Z = \prod_{r=1}^{2N_x-1} \frac{1}{2\sinh\left(\frac{\beta\hbar}{a}\sin\frac{\pi r}{4N_x}\right)} = \mathrm{e}^{-\frac{\beta\hbar}{L} \left(\frac{8 N_x^2}{\pi} - N_x - \frac{\pi}{24} + \mathcal{O}\left(N_x^{-2}\right)\right)} \prod_{r=1}^{2N_x-1} \frac{1}{1-\mathrm{e}^{-\frac{2\beta\hbar}{a}\sin\frac{\pi r}{4N_x}}}\,.
\end{equation}
Subtracting the local counterterms reproduces the continuum finite part:
\begin{equation}
    \lim_{N_x\to\infty} \left[\log Z + \frac{\beta\hbar}{L}\left(\frac{8}{\pi} N_x^2 - N_x\right)\right] = \frac{\pi}{24}\frac{\beta\hbar}{L} - \sum_{r=1}^\infty \log \left(1-\mathrm{e}^{-\frac{\beta\hbar}{L}\pi r}\right)\,.
\end{equation}

\subsubsection{Time-sliced determinant}

With Euclidean time slicing $\tau_f-\tau_i=N_t\epsilon=\beta\hbar$ and periodicity in Euclidean time, the determinant evaluates to
\begin{multline}
    Z = \lim \frac{1}{\sqrt{\det\left[\left(2\delta_{mn}-\delta_{m,n+1}-\delta_{m,n-1}\right)\delta_{jk} + \frac{\epsilon^2}{a^2} \delta_{mn} \left(2\delta_{jk}-\delta_{j,k-1}-\delta_{j,k+1}\right)\right]}} \\ = \lim \prod_{r=1}^{2N_x-1} \prod_{k=1}^{N_t} \left[4\sin^2\frac{k\pi}{N_t} + \epsilon^2\omega_r^2\right]^{-1/2} = \lim \prod_{r=1}^{2N_x-1} \frac{1}{2\sinh\left(N_t\mathrm{arcsinh}\frac{\beta\hbar\omega_r}{2N_t}\right)}\,,
\end{multline}
where $\omega_r=\frac{2}{a}\sin\frac{\pi r}{4N_x}$. Taking the spatial continuum limit before the temporal one yields
\begin{multline}
    \lim_{N_t\to\infty} \Biggl[\lim_{N_x\to\infty} \left(\log Z + N_t\left(2N_x-1\right) \log\frac{\beta\hbar/L}{N_t/\left(2N_x\right)} + \frac{N_t}{2} \log N_x\right) \\
    + \frac{2N_t^2}{\pi\beta\hbar/L} - \frac{N_t}{2}\log\frac{N_t}{\beta\hbar/L}\Biggr]
    = \frac{\pi/6}{\beta\hbar/L} +\frac{1}{2}\log\frac{\beta\hbar/L}{2} - \sum_{m=1}^\infty \log \left(1-\mathrm{e}^{-\frac{4m\pi}{\beta\hbar/L}}\right)\,.
\end{multline}
Recall that the Dedekind eta function $\eta(\tau)=\mathrm{e}^{\pi\mathrm{i}\tau/12}\prod_{m=1}^\infty(1-\mathrm{e}^{2\pi\mathrm{i}m\tau})$ obeys the modular law $\eta(\tau)=\eta(-1/\tau)/\sqrt{-\mathrm{i}\tau}$~\cite{apostol2012modular}. Setting $\tau=\frac{\mathrm{i}}{2}\frac{\beta\hbar}{L}$ identifies this result with the modular transform of the open-channel spectrum:
\begin{equation}
    -\log\eta\left(\frac{\mathrm{i}}{2}\frac{\beta\hbar}{L}\right) = -\log \frac{\eta\left(\frac{2\mathrm{i}}{\beta\hbar/L}\right)}{\sqrt{\frac{1}{2}\frac{\beta\hbar}{L}}} = \frac{\pi/6}{\beta\hbar/L} +\frac{1}{2}\log\frac{\beta\hbar/L}{2} - \sum_{m=1}^\infty \log \left(1-\mathrm{e}^{-\frac{4m\pi}{\beta\hbar/L}}\right)\,.
\end{equation}

\subsection{Periodic reference scalar}\label{app:PeriodicReference}

The periodic reference differs structurally only by its zero mode, which must be separated before defining the oscillator determinant.

\subsubsection{Continuum spectrum}

For $x\sim x+L$ with $\phi(t,x+L)=\phi(t,x)$, the action and Lagrangian are
\begin{align}
    S &= - \int_M \mathrm{d}^2 x\, \frac{1}{2} \left(\partial \phi\right)^2 = \int_{t_i}^{t_f} \mathrm{d} t \int_0^L \mathrm{d} x\, \frac{1}{2} \left[\left(\partial_t \phi\right)^2 - \left(\partial_x \phi\right)^2\right]\,, \\
    \mathcal{L} &= \int_0^L \mathrm{d} x\, \frac{1}{2} \left[\left(\partial_t \phi\right)^2 - \left(\partial_x \phi\right)^2\right]\,.
\end{align}
Expanding in the orthonormal basis $f_0(x)=L^{-1/2}$ and $f_{r,c}(x)=\sqrt{2/L}\cos(k_r x)$, $f_{r,s}(x)=\sqrt{2/L}\sin(k_r x)$ with $\omega_r=k_r=2\pi r/L$ ($r=1,2,\ldots$) separates the Lagrangian and Hamiltonian into a free zero-mode particle and two oscillator towers:
\begin{align}
    \mathcal{L} &= \frac{1}{2}\dot q_0^2 + \sum_{r=1}^{\infty} \left[\frac{1}{2}\dot q_{r,c}^2-\frac{1}{2}\omega_r^2 q_{r,c}^2 + \frac{1}{2}\dot q_{r,s}^2 -\frac{1}{2}\omega_r^2 q_{r,s}^2\right]\,, \\
    H &= \frac{p_0^2}{2} + \sum_{r=1}^{\infty} \left[\frac{p_{r,c}^2}{2}+\frac{1}{2}\omega_r^2 q_{r,c}^2 + \frac{p_{r,s}^2}{2}+\frac{1}{2}\omega_r^2 q_{r,s}^2\right]\,.
\end{align}
The noncompact zero mode contributes the divergent factor
\begin{equation}
    Z_0 = \int_{\mathbb{R}} \mathrm{d}q_0\,\langle q_0|\mathrm{e}^{-\beta\frac{p_0^2}{2}}|q_0\rangle = \frac{\mathrm{Vol}(q_0)}{\hbar\sqrt{2\pi\beta}}\,,
\end{equation}
leaving the $\zeta$-renormalized oscillator partition function~\cite{Elizalde:1994gf}
\begin{align}
    \frac{Z}{Z_0} &= \prod_{r=1}^\infty \frac{1}{4\sinh^2\left(\frac{\pi r\beta\hbar}{L}\right)} = \mathrm{e}^{\frac{\pi}{6}\frac{\beta\hbar}{L}} \prod_{r=1}^\infty \frac{1}{\left(1-\mathrm{e}^{-\frac{2\pi r\beta\hbar}{L}}\right)^2}\,, \\
    \log\frac{Z}{Z_0} &= \frac{\pi}{6}\frac{\beta\hbar}{L} - 2 \sum_{r=1}^\infty \log\left(1-\mathrm{e}^{-\frac{2\pi r\beta\hbar}{L}}\right)\,.
\end{align}

\subsubsection{Spatial lattice regulator}

Imposing $\phi_{j+N_x}=\phi_j$ ($N_x a=L$) gives the lattice Lagrangian and Hamiltonian
\begin{align}
    \mathcal{L} &= \frac{a}{2} \sum_{j=0}^{N_x-1} \dot{\phi}_j^2 - \frac{1}{2a} \sum_{j=0}^{N_x-1} \left(\phi_{j+1}-\phi_j\right)^2\,, \qquad \pi_j := \frac{\partial \mathcal{L}}{\partial \dot{\phi}_j} = a \dot{\phi}_j\,, \\
    H &= \frac{1}{2a} \sum_{j=0}^{N_x-1} \pi_j^2 + \frac{1}{2a} \sum_{j,k=0}^{N_x-1} \phi_j \left(2\delta_{jk}-\delta_{j,k-1}-\delta_{j,k+1}\right) \phi_k\,,
\end{align}
with nonzero normal frequencies $\omega_r=\frac{2}{a}\sin\frac{\pi r}{N_x}$ ($r=1,\ldots,N_x-1$). Using $\sum_{r=1}^{N_x-1}\sin\frac{\pi r}{N_x}=\cot\frac{\pi}{2N_x}$, the oscillator partition function is
\begin{equation}
    \frac{Z}{Z_0} = \prod_{r=1}^{N_x-1} \frac{1}{2\sinh\frac{\beta\hbar\omega_r}{2}} = \mathrm{e}^{\frac{\beta\hbar}{L} \left(-\frac{2}{\pi}N_x^2+\frac{\pi}{6}+\mathcal{O}\left(N_x^{-2}\right)\right)} \prod_{r=1}^{N_x-1} \frac{1}{1-\mathrm{e}^{-\frac{2\beta\hbar}{a}\sin\frac{\pi r}{N_x}}}\,,
\end{equation}
so subtracting the bulk counterterm recovers the continuum finite part:
\begin{equation}
    \lim_{N_x\to\infty} \left[\log\frac{Z}{Z_0}+\frac{\beta\hbar}{L}\frac{2}{\pi}N_x^2\right] = \frac{\pi}{6}\frac{\beta\hbar}{L} - 2 \sum_{r=1}^\infty \log\left(1-\mathrm{e}^{-\frac{2\pi r\beta\hbar}{L}}\right)\,.
\end{equation}

\subsubsection{Time-sliced determinant}

Restricting the periodic time-sliced determinant ($N_t\epsilon=\beta\hbar$) to the nonzero spatial modes gives
\begin{equation}
    \frac{Z}{Z_0} = \lim \prod_{r=1}^{N_x-1} \prod_{k=1}^{N_t} \left[4\sin^2\frac{\pi k}{N_t} + \epsilon^2\omega_r^2\right]^{-1/2} = \lim \prod_{r=1}^{N_x-1} \frac{1}{2\sinh\left[N_t \mathrm{arcsinh}\left(\frac{\beta\hbar}{2N_t}\frac{2N_x}{L}\sin\frac{\pi r}{N_x}\right)\right]}\,.
\end{equation}
Taking $N_t\to\infty$ first reproduces the lattice spectrum with the bulk counterterm $\frac{\beta\hbar}{L}\frac{2}{\pi}N_x^2$. Reversing the order of limits gives
\begin{multline}
    \lim_{N_t\to\infty} \left[\lim_{N_x\to\infty}\left(\log\frac{Z}{Z_0}+N_t\left(N_x-1\right)\log\frac{\beta\hbar/L}{N_t/N_x}+N_t\log N_x\right) +\frac{2N_t^2}{\pi\beta\hbar/L}-N_t\log\frac{N_t}{\beta\hbar/L}\right] \\ = \frac{\pi/6}{\beta\hbar/L} + \log\frac{\beta\hbar}{L} - 2 \sum_{m=1}^\infty\log\left(1-\mathrm{e}^{-\frac{2\pi m}{\beta\hbar/L}}\right)\,,
\end{multline}
which matches the modular transformation of $-2\log\eta(\mathrm{i}\beta\hbar/L)$ under $\tau\mapsto -1/\tau$~\cite{apostol2012modular}:
\begin{equation}
    -2\log\eta\left(\mathrm{i}\frac{\beta\hbar}{L}\right) = -2\log\frac{\eta\left(\frac{\mathrm{i}}{\beta\hbar/L}\right)}{\sqrt{\frac{\beta\hbar}{L}}} = \frac{\pi/6}{\beta\hbar/L} +\log\frac{\beta\hbar}{L} - 2\sum_{m=1}^\infty \log \left(1-\mathrm{e}^{-\frac{2m\pi}{\beta\hbar/L}}\right)\,.
\end{equation}
Comparing both references with the interface determinant confirms that, in the order $\lim_{N_x\to\infty}\lim_{N_t\to\infty}$, the $N_x^2$ subtraction is bulk and the $N_x$ subtraction is boundary-local, while the periodic case shows that reversing the continuum limits induces a modular transformation even without boundaries.

\subsection{Harmonic-oscillator kernel evaluation}\label{app:HarmonicKernelEvaluation}

Discretizing space first removes the temporal regulator altogether. For the Dirichlet scalar, an orthogonal sine transform $\phi_j=\sum_{r=1}^{2N_x-1}O_{jr}Q_r$, $\pi_j=\sum_{r=1}^{2N_x-1}O_{jr}P_r$ ($O^TO=1$) turns the lattice Hamiltonian into $2N_x-1$ decoupled oscillators of mass $a$ and frequency $\omega_r=\frac{2}{a}\sin\frac{\pi r}{4N_x}$. Applying the exact oscillator trace of appendix~\ref{app:QuantumPathIntegral} to each mode immediately reproduces the spatial-lattice partition function
\begin{align}
    Z &= \prod_{r=1}^{2N_x-1}\frac{1}{2\sinh\frac{\beta\hbar\omega_r}{2}}\,, \\
    \lim_{N_x\to\infty} \left[\log Z + \frac{\beta\hbar}{L}\left(\frac{8}{\pi} N_x^2 - N_x\right)\right] &= \frac{\pi}{24}\frac{\beta\hbar}{L} - \sum_{r=1}^\infty \log \left(1-\mathrm{e}^{-\frac{\beta\hbar}{L}\pi r}\right)\,,
\end{align}
with no temporal/spatial limit-order ambiguity. The same exact-kernel evaluation applies to the periodic and interface theories.

\subsection{Closed-channel reference amplitudes}\label{app:ClosedChannelReference}

The modular-transformed reference determinants admit standard BCFT boundary-state representations~\cite{Cardy:1990jg,Cardy:2004hm} that fix the normalization convention used for the interface amplitude in section~\ref{subsec:ClosedChannelBoundaryState}. On a spatial circle of circumference $\beta\hbar$, the closed-channel Hamiltonian is
\begin{equation}
    \mathcal{H} = \frac{2\pi}{\beta\hbar} \left(L_0+\bar{L}_0-\frac{c}{12}\right) = \frac{2\pi}{\beta\hbar} \left[\frac{p^2}{2}+\sum_{n=1}^\infty n\left(N_n+\bar{N}_n\right)-\frac{1}{12}\right]\,, \qquad c=1\,.
\end{equation}

\paragraph{Dirichlet boundary.}
The Dirichlet boundary state $|D,0\rangle\rangle = |D,0\rangle\rangle_0\otimes|D\rangle\rangle_\emptyset$ has zero-mode part $|D,0\rangle\rangle_0=\mathcal{N}_0\int_{-\infty}^\infty\mathrm{d}p\,|p\rangle$ and oscillator part $|D\rangle\rangle_\emptyset=\exp\bigl(\sum_{n=1}^\infty a_n^\dagger\bar{a}_n^\dagger\bigr)|0\rangle_\emptyset$, obeying $(a_n-\bar{a}_n^\dagger)|D\rangle\rangle=(\bar{a}_n-a_n^\dagger)|D\rangle\rangle=0$. Choosing $\mathcal{N}_0=2^{-1/4}$ gives the zero-mode overlap
\begin{equation}
    Z_0 = {}_0\langle\langle D,0|\mathrm{e}^{-L\mathcal{H}_0}|D,0\rangle\rangle_0 = \mathcal{N}_0^2 \sqrt{\frac{\beta\hbar}{L}} = \sqrt{\frac{\beta\hbar}{2L}}\,,
\end{equation}
while the oscillator levels yield $Z_\emptyset = \prod_{n=1}^\infty \bigl(1-\mathrm{e}^{-4\pi nL/(\beta\hbar)}\bigr)^{-1}$. Including the Casimir factor $\mathrm{e}^{\frac{\pi/6}{\beta\hbar/L}}$, the overlap $Z=\langle\langle D,0|\mathrm{e}^{-L\mathcal{H}}|D,0\rangle\rangle$ reproduces
\begin{equation}
    \log Z = \log \left(Z_0 Z_\emptyset \mathrm{e}^{\frac{\pi/6}{\beta\hbar/L}}\right) = \frac{\pi/6}{\beta\hbar/L} +\frac{1}{2}\log\frac{\beta\hbar/L}{2} - \sum_{m=1}^\infty \log \left(1-\mathrm{e}^{-\frac{4m\pi}{\beta\hbar/L}}\right)\,.
\end{equation}

\paragraph{Periodic boundary.}
For the noncompact periodic scalar (which has no winding sectors), the open- and closed-channel zero-mode factors are $Z_0^{\mathrm{open}}=\frac{\sqrt{L}\,\mathrm{Vol}(\phi_0)}{\hbar\sqrt{2\pi\beta}}$ and $Z_0^{\mathrm{closed}}=\frac{\sqrt{\beta\hbar}\,\mathrm{Vol}(\phi_0)}{\hbar\sqrt{2\pi L/\hbar}}$, whose ratio is $Z_0^{\mathrm{closed}}/Z_0^{\mathrm{open}}=\beta\hbar/L$. Summing left- and right-moving occupation numbers independently gives $Z_\emptyset = \prod_{n=1}^\infty\bigl(1-\mathrm{e}^{-2\pi nL/(\beta\hbar)}\bigr)^{-2}$, so including the Casimir factor yields
\begin{equation}
    \log\frac{Z}{Z_0^\mathrm{open}} = \log\frac{Z_0^\mathrm{closed}Z_\emptyset\mathrm{e}^{\frac{\pi/6}{\beta\hbar/L}}}{Z_0^\mathrm{open}} = \frac{\pi/6}{\beta\hbar/L} + \log\frac{\beta\hbar}{L} -2\sum_{n=1}^\infty \log\left(1-\mathrm{e}^{-\frac{2\pi n}{\beta\hbar/L}}\right)\,.
\end{equation}

\section{Real-characteristic Siegel function}\label{app:SiegelTransformation}

Standard Siegel modular laws are often stated for rational characteristics~\cite{JTNB_2008__20_2_289_0,Eum_Koo_Shin_2016}, whereas the interface phase produces real ones. We derive the needed transformation directly from the theta representation for $a,b\in\mathbb{R}$, $(a,b)\notin\mathbb{Z}^2$, and upper-half-plane $\tau$ (with the standard square-root branch continued across that domain; in the application $0<\delta/\pi<1/2$, so the excluded integral characteristic is never reached):
\begin{align}
    g_{[a,b]}(\tau) &= \mathrm{i}\mathrm{e}^{\pi\mathrm{i}a^2\tau+\pi\mathrm{i}ab} \frac{\theta_1\left(a\tau+b|\tau\right)}{\eta(\tau)} \\
    &= \mathrm{i}\mathrm{e}^{\pi\mathrm{i}a^2\tau+\pi\mathrm{i}ab} \frac{-\mathrm{i} \mathrm{e}^{2\pi\mathrm{i}\tau/8} \mathrm{e}^{2\pi\mathrm{i}\left(a\tau+b\right)/2} \sum_{n=-\infty}^\infty (-1)^n \mathrm{e}^{2\pi\mathrm{i}\left(a\tau+b\right)n} \mathrm{e}^{2\pi\mathrm{i}\tau n\left(n+1\right)/2}}{\mathrm{e}^{2\pi\mathrm{i}\tau/24} \prod_{m=1}^\infty \left(1-\mathrm{e}^{2\pi\mathrm{i}\tau m}\right)} \\
    &= \mathrm{i}\mathrm{e}^{\pi\mathrm{i}a^2\tau+\pi\mathrm{i}ab} \frac{-\mathrm{i} \mathrm{e}^{2\pi\mathrm{i}\tau/8} \mathrm{e}^{2\pi\mathrm{i}\left(a\tau+b\right)/2} \sum_{n=-\infty}^\infty (-1)^n \left(\mathrm{e}^{2\pi\mathrm{i}\tau}\mathrm{e}^{2\pi\mathrm{i}\left(a\tau+b\right)}\right)^n \mathrm{e}^{2\pi\mathrm{i}\tau n\left(n-1\right)/2}}{\mathrm{e}^{2\pi\mathrm{i}\tau/24} \prod_{m=1}^\infty \left(1-\mathrm{e}^{2\pi\mathrm{i}\tau m}\right)}\,.
\end{align}
The Jacobi triple product in standard $q$ notation is
\begin{equation}
    \sum_{n=-\infty}^\infty (-1)^n x^n q^{n\left(n-1\right)/2} = \prod_{n=1}^\infty \left(1-xq^{n-1}\right) \left(1-x^{-1}q^n\right) \left(1-q^n\right)\,.
\end{equation}
Applied to the numerator, it cancels the Dedekind product and gives
\begin{align}
    g_{[a,b]}(\tau) &= \mathrm{e}^{\pi\mathrm{i}a^2\tau+\pi\mathrm{i}ab} \mathrm{e}^{2\pi\mathrm{i}\tau/12} \mathrm{e}^{2\pi\mathrm{i}\left(a\tau+b\right)/2} \left(1-\mathrm{e}^{-2\pi\mathrm{i}\left(a\tau+b\right)}\right) \notag\\
    &\quad\cdot \prod_{n=1}^\infty \left(1-\mathrm{e}^{2\pi\mathrm{i}\left(a\tau+b\right)} \mathrm{e}^{2\pi\mathrm{i}\tau n}\right)\left(1-\mathrm{e}^{-2\pi\mathrm{i}\left(a\tau+b\right)} \mathrm{e}^{2\pi\mathrm{i}\tau n}\right) \\
    &= -\mathrm{e}^{2\pi\mathrm{i}\tau \frac{1}{2} \left(a^2-a+\frac{1}{6}\right)} \mathrm{e}^{\pi\mathrm{i}b\left(a-1\right)} \left(1-\mathrm{e}^{2\pi\mathrm{i}\tau a}\mathrm{e}^{2\pi\mathrm{i}b}\right) \notag\\
    &\quad\cdot \prod_{n=1}^\infty \left(1-\mathrm{e}^{2\pi\mathrm{i}\tau\left(n+a\right)}\mathrm{e}^{2\pi\mathrm{i}b}\right) \left(1-\mathrm{e}^{2\pi\mathrm{i}\tau\left(n-a\right)}\mathrm{e}^{-2\pi\mathrm{i}b}\right)\,.
\end{align}
This is the usual Siegel product evaluated at real characteristics. Its modular law follows more directly before product expansion from the theta and eta transformations~\cite{rademacher2012topics,apostol2012modular}:
\begin{equation}
    \theta_1\left(\frac{z}{\tau}|-\frac{1}{\tau}\right)=-\mathrm{i}\left(-\mathrm{i}\tau\right)^{1/2} \mathrm{e}^{\pi\mathrm{i}z^2/\tau} \theta_1\left(z|\tau\right)\,.
\end{equation}
Together with the Dedekind $\eta$ transformation, this gives
\begin{multline}
    g_{[a,b]}\left(-1/\tau\right) = \mathrm{i}\mathrm{e}^{-\pi\mathrm{i}a^2/\tau+\pi\mathrm{i}ab} \frac{\theta_1\left(-a/\tau+b|-1/\tau\right)}{\eta\left(-1/\tau\right)} \\ = \mathrm{i}\mathrm{e}^{-\pi\mathrm{i}a^2/\tau+\pi\mathrm{i}ab} \frac{-\mathrm{i}\left(-\mathrm{i}\tau\right)^{1/2}\mathrm{e}^{\pi\mathrm{i}\left(b\tau-a\right)^2/\tau}\theta_1\left(b\tau-a|\tau\right)}{\left(-\mathrm{i}\tau\right)^{1/2}\eta(\tau)} \\ = \mathrm{e}^{\pi\mathrm{i}b^2\tau-\pi\mathrm{i}ab} \frac{\theta_1\left(b\tau-a|\tau\right)}{\eta(\tau)} = -\mathrm{i} g_{[b,-a]}(\tau)\,.
\end{multline}
Hence the modular identity
\begin{equation}
    -g_{[a,b]}\left(-1/\tau\right)=\mathrm{i}g_{[b,-a]}(\tau)
\end{equation}
holds for the real characteristics of the main text without a rationality assumption.

\section{Scattering amplitudes and the isospectral control}\label{app:ScatteringControl}

\subsection{Scattering amplitudes and interval quantization}

For a monochromatic wave incident from the left,
\begin{equation}
    \phi_L=\mathrm{e}^{-\mathrm{i}kt}\left(\mathrm{e}^{\mathrm{i}kx}+B\mathrm{e}^{-\mathrm{i}kx}\right)\,, \quad \phi_R=\mathrm{e}^{-\mathrm{i}kt}A\mathrm{e}^{\mathrm{i}kx}\,,
\end{equation}
the interface conditions~\eqref{eq:InterfaceConditions} give
\begin{equation}
    1-B+CA=0\,, \quad A+C\left(1+B\right)=0\,.
\end{equation}
The reflection and signed transmission amplitudes are
\begin{equation}
    r(C)=B=\frac{1-C^2}{1+C^2}\,, \quad t_L(C)=A=-\frac{2C}{1+C^2}\,.
    \label{eq:ScatteringAmplitudes}
\end{equation}
For general incoming amplitudes one obtains
\begin{equation}
    \begin{pmatrix} a_L^{\mathrm{out}} \\ a_R^{\mathrm{out}}
    \end{pmatrix} = \frac{1}{1+C^2}
    \begin{pmatrix} 1-C^2 & 2C \\
        -2C & 1-C^2
    \end{pmatrix}
    \begin{pmatrix} a_L^{\mathrm{in}} \\ a_R^{\mathrm{in}}
    \end{pmatrix}.
    \label{eq:ScatteringMatrixC}
\end{equation}
Flux conservation makes this matrix orthogonal. Introducing the signed angle $\theta$ by
\begin{equation}
    \cos\theta=\frac{1-C^2}{1+C^2}\,, \quad \sin\theta=-\frac{2C}{1+C^2}\,, \quad C=-\tan\frac{\theta}{2}\,,
\end{equation}
the scattering matrix has eigenvalues $\mathrm{e}^{\pm\mathrm{i}\theta}$.

On the finite Dirichlet interval, outer reflection returns a wave to the interface with factor $-\mathrm{e}^{\mathrm{i}kL}$. Each scattering eigenchannel therefore obeys
\begin{equation}
    -\mathrm{e}^{\mathrm{i}kL}\mathrm{e}^{\pm\mathrm{i}\theta}=1\,.
\end{equation}
Only the paired eigenphases enter the spectrum. Writing $\left|\theta\right|=\pi-2\delta$ with $\tan\delta=1/|C|$ turns the standing-wave condition into
\begin{equation}
    kL=2n\pi+2\delta \quad \text{or} \quad kL=2n\pi+2\pi-2\delta\,.
\end{equation}
This is the pair of towers in~\eqref{eq:PhaseShiftCondition}. The normal modes are the finite-box quantization of a scale-invariant scatterer with $k$-independent eigenphase.

The squared amplitudes
\begin{equation}
    \mathcal{R}(C)=\frac{\left(1-C^2\right)^2}{\left(1+C^2\right)^2}\,, \quad \mathcal{T}(C)=\frac{4C^2}{\left(1+C^2\right)^2}
\end{equation}
give the reflection and transmission probabilities. Both $C=0$ and $\left|C\right|\to\infty$ give $\mathcal{T}\to0$, with $r=+1$ and $r\to-1$, respectively. The relative reflection phase distinguishes the two spectra. The large-$\left|C\right|$ interface therefore differs from two isolated Dirichlet problems with zero defect entropy. Its phase contributes $-\log\left(2\sin\delta\right)$ to the finite part. With the normalization of section~\ref{sec:OpenChannelDefectEntropy}, this gives
\begin{equation}
    S_{\mathrm{defect}}(C)=-\log\left(\sin\delta\right)=\frac{1}{2}\log\left(1+C^2\right).
\end{equation}
Reversing the sign of $C$ interchanges the conjugate eigenphases, so the defect entropy is even. At $\left|C\right|=1$, $\mathcal{T}=1$ and $S_{\mathrm{defect}}=\frac12\log2$. At large $\left|C\right|$, transmission vanishes again, $\delta\to0$, and the defect entropy grows as $\log|C|$.

\subsection{Algebraic constraint interface}\label{app:ConstraintSpectrum}

As a control, we impose an algebraic constraint with a Lagrange multiplier. The matching conditions depend on its coupling, while the finite-interval spectrum is independent of it. On the same interval we impose Dirichlet conditions
\begin{equation}
    \phi_L\left(t,-\frac{L}{2}\right)=0\,, \quad \phi_R\left(t,\frac{L}{2}\right)=0\,,
\end{equation}
and take the real-time action
\begin{multline}
    S_{\mathrm{con}} = \int_{t_i}^{t_f}\mathrm{d}t\int_{-L/2}^{0}\mathrm{d}x \frac{1}{2}\left[\left(\partial_t\phi_L\right)^2-\left(\partial_x\phi_L\right)^2\right] + \int_{t_i}^{t_f}\mathrm{d}t\int_{0}^{L/2}\mathrm{d}x\frac{1}{2}\left[\left(\partial_t\phi_R\right)^2-\left(\partial_x\phi_R\right)^2\right] \\ +\int_{t_i}^{t_f}\mathrm{d}t\,\lambda(t)\left[\phi_L\left(t,0^-\right)-c\phi_R\left(t,0^+\right)\right]\,, \quad c\neq 0\,.
\end{multline}
Varying the multiplier gives the algebraic constraint
\begin{equation}
    \phi_L\left(t,0^-\right)=c\phi_R\left(t,0^+\right)\,.
\end{equation}
The boundary terms from varying the two bulk fields at the interface are
\begin{equation}
    \left[-\partial_x\phi_L\left(t,0^-\right)+\lambda(t)\right]\delta\phi_L\left(t,0^-\right)+\left[\partial_x\phi_R\left(t,0^+\right)-c\lambda(t)\right]\delta\phi_R\left(t,0^+\right)\,.
\end{equation}
Eliminating $\lambda$, the interface conditions become
\begin{equation}
    \phi_L\left(t,0^-\right)=c\phi_R\left(t,0^+\right)\,, \quad \partial_x\phi_R\left(t,0^+\right)=c\partial_x\phi_L\left(t,0^-\right)\,,
\end{equation}
with the bulk equations unchanged. These conditions give the diagonal matching matrix $\operatorname{diag}(c^{-1},c)$ acting on $(\phi_L,\partial_x\phi_L)^T$ in the convention of~\cite{Kim:2025tvu}.

Because the constraint term contains no time derivative, it does not contribute to the symplectic potential. On the constrained solution space one has
\begin{equation}
    \Theta_t^{\mathrm{con}}=\int_{-L/2}^{0}\mathrm{d}x\,\partial_t\phi_L\delta\phi_L+\int_{0}^{L/2}\mathrm{d}x\,\partial_t\phi_R\delta\phi_R\,,
\end{equation}
and hence
\begin{equation}
    \Omega_t^{\mathrm{con}}=\int_{-L/2}^{0}\mathrm{d}x\,\delta\partial_t\phi_L\wedge\delta\phi_L+\int_{0}^{L/2}\mathrm{d}x\,\delta\partial_t\phi_R\wedge\delta\phi_R\,.
\end{equation}
Its time derivative reduces to the interface boundary term
\begin{equation}
    \frac{\mathrm{d}}{\mathrm{d}t}\Omega_t^{\mathrm{con}}=\partial_x\delta\phi_L\left(t,0^-\right)\wedge\delta\phi_L\left(t,0^-\right)-\partial_x\delta\phi_R\left(t,0^+\right)\wedge\delta\phi_R\left(t,0^+\right)=0\,,
\end{equation}
where the last equality follows from the linearized constraint. The conserved symplectic form is the bulk form restricted to the constrained solution space.

The positive-frequency modes may be written as
\begin{equation}
    \phi_L\left(t,x\right)=A\mathrm{e}^{-\mathrm{i}kt}\sin k\left(x+\frac{L}{2}\right)\,, \quad \phi_R\left(t,x\right)=B\mathrm{e}^{-\mathrm{i}kt}\sin k\left(\frac{L}{2}-x\right)\,, \quad k>0\,.
\end{equation}
The two interface conditions give
\begin{equation}
    A\sin\frac{kL}{2}=cB\sin\frac{kL}{2}\,, \quad -B\cos\frac{kL}{2}=cA\cos\frac{kL}{2}\,.
\end{equation}
There are two branches:
\begin{equation}
    \sin\frac{kL}{2}=0:\quad k=\frac{2n\pi}{L}\,, \quad B=-cA\,, \quad n=1,2,\ldots,
\end{equation}
and
\begin{equation}
    \cos\frac{kL}{2}=0:\quad k=\frac{\left(2n+1\right)\pi}{L}\,, \quad A=cB\,, \quad n=0,1,2,\ldots.
\end{equation}
The zero-frequency solution is trivial: the most general linear profiles obeying the outer Dirichlet conditions are forced to vanish by the two interface conditions. Combining the two positive-frequency branches gives
\begin{equation}
    k_m=\frac{m\pi}{L}\,, \quad m=1,2,3,\ldots.
\end{equation}
The coupling $c$ changes the relative amplitudes and leaves the allowed frequencies fixed. The control model therefore has zero defect entropy.

\acknowledgments

We thank Zhiming Cai, Jingshu Dai, Tadashi Takayanagi, Yongjiang Xu, Ma-Ke Yuan, and Yang Zhou for helpful discussions. All authors are supported by the National Natural Science Foundation of China (NSFC) Project No.~12447101 and No.~12575079. Feiyu Deng is also supported by the National Natural Science Foundation of China (NSFC) Project No.~12547135.

\bibliographystyle{JHEP}
\bibliography{SingleInterface.bib}
\end{document}